%% file: main.tex
\newif\ifConferenceVersion
\newif\ifLLNCSVersion
\newif\ifPublisherVersion
\newif\ifFullVersion
\newif\ifAnonymous
\newif\ifDraftNotes
\ConferenceVersionfalse
\Anonymousfalse
\DraftNotesfalse

\ifdefined\forceeprint
	\ConferenceVersionfalse
\fi

\ifdefined\forceconference
	\ConferenceVersiontrue
\fi

\ifdefined\forceauthor
	\Anonymousfalse
\fi

\ifdefined\forceanonymous
	\Anonymoustrue
\fi

\ifdefined\forcenotesoff
	\DraftNotesfalse
\fi

\ifdefined\forcenoteson
	\DraftNotestrue
\fi

\ifConferenceVersion
	\LLNCSVersiontrue
	\FullVersionfalse
\else
	\LLNCSVersionfalse
	\FullVersiontrue
\fi

\ifConferenceVersion
	\documentclass[british,runningheads,envcountsect]{llncs}
\else
	\documentclass[11pt,letterpaper,british]{article}
\fi

\input{macros}

\NewExpandableDocumentCommand{\papertitle}{}{%
    Reusable-Input Two-Round MPC with Input-Succinct Communication from LWE
}

\PaperAffiliation{$\dagger$}{School of Informatics, University of Edinburgh, United Kingdom}
\PaperAuthor[$\dagger$]{Damiano Abram}{abram.damiano@protonmail.com}
\PaperAuthor[$\dagger$]{Agni Datta}{agnidatta.org@gmail.com}
\PaperAuthorExtras{Damiano Abram}{0009-0004-3916-7550}{Abram, Damiano}
\PaperAuthorExtras{Agni Datta}{0000-0002-2738-1910}{Datta, Agni}
\PaperRunningTitle{Reusable-Input Two-Round MPC from LWE}

\PaperDate{January 2027}
\PaperNotice{Full version of a paper that appears at PKC 2027}

\begin{document}

\maketitle

\input{abstract}

\ifConferenceVersion\else
	{\PrintPaperContents}
\fi

\input{sections/introduction}
\input{sections/preliminaries}
\input{sections/rsms-construction}
\input{sections/circular-lwe}
\input{sections/depth-unbounded-extension}
\input{sections/ai-disclosure}
\input{sections/acknowledgments}


\PrintPaperBibliography

\end{document}

%% file: macros.tex
\NewDocumentCommand{\PaperProvideSwitch}{O{false}m}{%
	\ifcsname if#2\endcsname
	\else
		\expandafter\newif\csname if#2\endcsname
		\csname #2#1\endcsname
	\fi
}
\PaperProvideSwitch{ConferenceVersion}
\PaperProvideSwitch{PublisherVersion}
\PaperProvideSwitch{LLNCSVersion}
\PaperProvideSwitch{CCSVersion}
\PaperProvideSwitch{SPVersion}
\PaperProvideSwitch{USENIXVersion}
\PaperProvideSwitch[true]{FullVersion}
\PaperProvideSwitch{Anonymous}
\PaperProvideSwitch{DraftNotes}
\newif\ifPaperArticle
\ifPublisherVersion\else\ifLLNCSVersion\else\PaperArticletrue\fi\fi
\newif\ifPaperFullArticle
\ifFullVersion\ifPaperArticle\PaperFullArticletrue\fi\fi

\usepackage{iftex}
\ifPDFTeX
	\DeclareUnicodeCharacter{03B5}{\ensuremath{\varepsilon}}
\fi
\usepackage[british]{babel}
\ifPaperArticle
	\usepackage{titlesec}
\fi
\PassOptionsToPackage{pagebackref,hyperfootnotes=false}{hyperref}
\usepackage[bottom]{footmisc}
\usepackage{hyperref}
\IfPackageLoadedTF{backref}{}{\usepackage[hyperpageref]{backref}}
\PassOptionsToPackage{capitalize}{cleveref}
\PassOptionsToPackage{classfont=sansbold}{tcscrypto}
\ifDraftNotes
	\PassOptionsToPackage{draft}{csmath}
	\PassOptionsToPackage{draft}{llncscrypto}
\else
	\PassOptionsToPackage{final}{csmath}
	\PassOptionsToPackage{final}{llncscrypto}
\fi

\ifPaperArticle
	\ifLuaTeX
		\PassOptionsToPackage{font=concrete}{csmath}
	\else
		\PassOptionsToPackage{font=latinmodern}{csmath}
	\fi
	\ifdefined\PaperFancyTheorems
		\PassOptionsToPackage{theorems=fancy,counters=shared,families=extended,starred=legacy}{csmath}
	\else
		\PassOptionsToPackage{compatibility=legacy-article}{csmath}
	\fi
	\usepackage[
		layout=true,
		graphics=true,
		table=true,
		caption=true,
		lists=true,
		quotes=true,
		microtype=true,
		annotations=true,
		references=true,
		index=true
	]{csmath}
	\usepackage[notoc]{tcscrypto}
\else
	\ifdefined\mathscr\else\usepackage[scr=dutchcal]{mathalpha}\fi
	\usepackage[
		mode=venue,
		font=inherit,
		theorems=inherit,
		paragraphs=inherit,
		cleveref=false,
		annotations=true,
		references=true,
		index=true
	]{csmath}
	\ifPublisherVersion
		\usepackage{amsthm}
		\usepackage[notoc,venuestyle]{tcscrypto}
	\else
		\usepackage[
			theorems=extended,
			references=both,
			proof-headings=complete,
			subfigures=true
		]{llncscrypto}
		\usepackage[notoc]{tcscrypto}
	\fi
\fi

\usepackage[
	tikz=true,
	metadata=true,
	references=both
]{csextras}
\usepackage[figures]{codelines}
\ifPaperArticle
	\usepackage[appendix=false]{csdeferproofs}
\else
	\usepackage[appendix=true]{csdeferproofs}
\fi
\ifPaperArticle\else
	\usepackage{bm,booktabs,colortbl,tabularx,adjustbox,setspace}
\fi
\usepackage{needspace}
\usepackage[most]{tcolorbox}
\ifUSENIXVersion
	\usepackage{usenix}
\fi

\ifPublisherVersion\else
	\counterwithin{equation}{section}
	\counterwithin{figure}{section}
	\counterwithin{table}{section}
\fi

\definecolor{PaperLink}{HTML}{375D8C}
\definecolor{PaperCite}{HTML}{2B6B62}
\definecolor{PaperUrl}{HTML}{6959CD}
\definecolor{PaperAccent}{HTML}{375D8C}
\definecolor{NoticeRule}{HTML}{6959CD}
\definecolor{NoticeShade}{HTML}{F0EEFA}
\definecolor{HybridChange}{HTML}{8A3F7C}
\definecolor{DiagramBase}{HTML}{8FBCBB}
\definecolor{DiagramAccent}{HTML}{5E81AC}
\definecolor{TableHeadShade}{HTML}{EBEFF4}
\definecolor{TableStripeShade}{HTML}{EEF3F2}

\ifLuaTeX
	\ifdefined
		\ifdefined\bm
			\RenewDocumentCommand{\bm}{m}{\symbfup{#1}}
		\else
			\NewDocumentCommand{\bm}{m}{\symbfup{#1}}
		\fi

		\RenewDocumentCommand{\mathbf}{m}{%
			\symbfup{#1}%
		}

		\RenewDocumentCommand{\mbf}{m}{%
			\symbfup{#1}%
		}
	\fi
\fi

\ifCCSVersion
	\makeatletter
	\renewcommand{\@proofnamefont}{\normalfont\itshape}
	\makeatother
\fi

\ifPublisherVersion
	\makeatletter
	\@ifundefined{theorem}{%
		\theoremstyle{plain}
		\newtheorem{theorem}{Theorem}[section]
		\newtheorem{corollary}[theorem]{Corollary}
		\newtheorem{lemma}[theorem]{Lemma}
		
		\theoremstyle{definition}
		\newtheorem{definition}[theorem]{Definition}
		
	}{}
	\makeatother
\fi
\ifLLNCSVersion
	\NewDeferredThm{corollaryE}{corollary}
	\NewDeferredThm{deferredcorollary}{corollary}
	\NewDeferredThm{deferredlemma}{lemma}
	\NewDeferredThm{deferredtheorem}{theorem}
	\NewDeferredThm{lemmaE}{lemma}
	\NewDeferredThm{theoremE}{theorem}
\else
	\NewDeferredThmAlias{corollaryE}{corollary}
	\NewDeferredThmAlias{deferredcorollary}{corollary}
	\NewDeferredThmAlias{deferredlemma}{lemma}
	\NewDeferredThmAlias{deferredtheorem}{theorem}
	\NewDeferredThmAlias{lemmaE}{lemma}
	\NewDeferredThmAlias{theoremE}{theorem}
\fi
\NewDeferredThmAlias{deferredlemmasketch}{lemma}
\NewDeferredThmAlias{deferredtheoremsketch}{theorem}
\NewDeferredThmAlias{lemmaEsketch}{lemma}
\NewDeferredThmAlias{theoremEsketch}{theorem}

\ifPaperArticle
	\docufont{
		definitionhdr=smallcaps,
		highlighthdr=smallcaps,
		remarkhdr=smallcaps,
		theoremhdr=smallcaps,
		definitionbody=normal,
		highlightbody=normal,
		remarkbody=normal,
		theorembody=normal
	}
	\makeatletter
	\@clubpenalty=\clubpenalty
	\makeatother
	\NewDocumentCommand{\PaperQEDSquare}{}{\blacksquare}
	\ifdefined
		\RenewDocumentCommand{\PaperQEDSquare}{}{\mdlgblksquare}
	\fi
	\AtBeginDocument{%
		\SetQEDSymbol{\textcolor{PaperAccent}{\ensuremath{\scriptstyle\PaperQEDSquare}}}%
	}
\fi

\allowdisplaybreaks

\ifPaperArticle
	\makeatletter
	\IfSocketPlugExistsT{refstepcounter/target}{hyperref}{%
		\NewSocketPlug{refstepcounter/target}{paper/titlesec}{%
			\edef\ttl@Hy@saveanchor{\noexpand\MakeLinkTarget{\@currentcounter}}%
		}%
		\NewCommandCopy{\PaperHeadingRefstep}{\ttl@Hy@refstepcounter}%
		\RenewDocumentCommand{\ttl@Hy@refstepcounter}{m}{%
			\IfSocketPlugAssignedT{refstepcounter/target}{hyperref}{%
				\AssignSocketPlug{refstepcounter/target}{paper/titlesec}%
			}%
			\PaperHeadingRefstep{#1}%
			\IfSocketPlugAssignedT{refstepcounter/target}{paper/titlesec}{%
				\AssignSocketPlug{refstepcounter/target}{hyperref}%
			}%
		}%
	}
	\makeatother
\fi

\NewDocumentCommand{\PaperHyperlinkSetup}{}{%
	\hypersetup{%
		colorlinks = true,
		bookmarksnumbered = true,
		bookmarksopen = true,
		bookmarksopenlevel = 2,
		breaklinks = true,
		linktoc = all,
		pdfdisplaydoctitle = true,
		pdflang = en-GB,
		pdfpagelayout = SinglePage,
		pdfstartview = FitH,
		allcolors = PaperLink,
		citecolor = PaperCite,
		urlcolor = PaperUrl%
	}%
}
\IfClassLoadedTF{acmart}{\AtEndPreamble{\PaperHyperlinkSetup}}{\PaperHyperlinkSetup}

\ifDraftNotes
	\usepackage{lineno}
	
	\AtBeginDocument{\linenumbers}
\fi

\NewExpandableDocumentCommand{\paperrunningtitle}{}{\papertitle}
\NewDocumentCommand{\PaperRunningTitle}{m}{%
	\RenewExpandableDocumentCommand{\paperrunningtitle}{}{#1}%
	\ifLLNCSVersion\titlerunning{#1}\fi
}

\ifPaperFullArticle
	\usepackage{appendix}
	\usepackage{epigraph}
	\usepackage{fancyhdr}
	\usepackage{footnotehyper}
	\usepackage[nottoc]{tocbibind}
	\RenewDocumentCommand{\headrulewidth}{}{%
		0pt%
	}
	\fancypagestyle{plain}{%
		\fancyhf{}\fancyfoot[C]{\normalfont\scriptsize\thepage}%
		\RenewDocumentCommand{\headrulewidth}{}{%
			0pt%
		}%
	}
\fi

\AddToHook{cmd/maketitle/after}[paper/anonymous-metadata]{%
	\ifAnonymous\hypersetup{pdfauthor={}}\fi%
}

\ExplSyntaxOn
\cs_new:Npn \paper_month_name:n #1
{
	\int_case:nn {#1}
	{
		{1} {January} {2} {February} {3} {March} {4} {April}
		{5} {May} {6} {June} {7} {July} {8} {August}
		{9} {September} {10} {October} {11} {November} {12} {December}
	}
}
\AddToHook {begindocument/end} [paper/date]
{
	\cs_set:Npn \today
	{ \paper_month_name:n {\month} ~ \int_use:N \day , ~ \int_use:N \year }
}
\ExplSyntaxOff

\NewDocumentCommand{\PaperNotice}{m}{\ifPaperFullArticle\preprint{#1}\fi}

\ExplSyntaxOn
\bool_new:N \g_paper_metadata_bool
\seq_new:N \g_paper_authors_seq
\seq_new:N \g_paper_author_names_seq
\seq_new:N \g_paper_affiliations_seq
\prop_new:N \g_paper_affiliations_prop
\prop_new:N \g_paper_affiliation_countries_prop
\prop_new:N \g_paper_email_affiliations_prop
\prop_new:N \g_paper_affiliation_numbers_prop
\tl_new:N \g_paper_date_tl
\seq_new:N \l_paper_contacts_seq
\int_new:N \l_paper_affiliation_authors_int
\tl_new:N \l_paper_names_tl
\tl_new:N \l_paper_institutes_tl
\tl_new:N \l_paper_native_ids_tl

\NewDocumentCommand{\PaperAffiliation}{O{}mm}
{
	\bool_gset_true:N \g_paper_metadata_bool
	\prop_if_in:NnTF \g_paper_affiliations_prop {#2}
	{\PackageError{paper}{Duplicate~affiliation~#2}{Use~a~unique~affiliation~identifier.}}
	{
		\seq_gput_right:Nn \g_paper_affiliations_seq {#2}
		\prop_gput:Nnn \g_paper_affiliations_prop {#2} {#3}
		\prop_gput:Nnn \g_paper_affiliation_countries_prop {#2} {#1}
		\prop_gput:Nnx \g_paper_affiliation_numbers_prop {#2}
		{\seq_count:N \g_paper_affiliations_seq}
	}
}

\NewDocumentCommand{\PaperAuthor}{O{}O{}mm}
{
	\bool_gset_true:N \g_paper_metadata_bool
	\seq_gput_right:Nn \g_paper_authors_seq {{#1}{#3}{#4}}
	\seq_gput_right:Nn \g_paper_author_names_seq {#3}
	\tl_if_blank:nF {#2}
	{
		\clist_if_in:nnF {#1} {#2}
		{\PackageError{paper}{Email~affiliation~#2~is~not~an~affiliation~of~#3}{Choose~one~of~this~author's~affiliation~identifiers.}}
		\prop_gput:Nnn \g_paper_email_affiliations_prop {#3} {#2}
	}
}

\NewDocumentCommand{\PaperDate}{m}{\bool_gset_true:N \g_paper_metadata_bool\tl_gset:Nn \g_paper_date_tl {#1}}

\tl_new:N \g_paper_publication_tl
\NewDocumentCommand{\PaperPublication}{m}{\bool_gset_true:N \g_paper_metadata_bool\tl_gset:Nn \g_paper_publication_tl {#1}}

\cs_new_protected:Npn \paper_validate_author:nnn #1#2#3
{
	\clist_map_inline:nn {#1}
	{
		\prop_if_in:NnF \g_paper_affiliations_prop {##1}
		{\PackageError{paper}{Unknown~affiliation~##1~for~#2}{Declare~it~with~PaperAffiliation.}}
	}
}

\cs_new_protected:Npn \paper_contact:nnn #1#2#3
{
	\clist_set:Nn \l_tmpa_clist {#1}
	\exp_args:NNV \clist_if_in:NnT \l_tmpa_clist \l_paper_affiliation_tl
	{\int_incr:N \l_paper_affiliation_authors_int}
	\tl_if_blank:nF {#3}
	{
		\prop_get:NnNF \g_paper_email_affiliations_prop {#2} \l_tmpa_tl
		{\tl_set:Nx \l_tmpa_tl {\clist_item:nn {#1}{1}}}
		\str_if_eq:eeT {\l_tmpa_tl} {\l_paper_affiliation_tl}
		{\seq_put_right:Nn \l_paper_contacts_seq {{#2}{#3}}}
	}
}

\cs_new_protected:Npn \paper_print_contact:nn #1#2
{
	\par
	\int_compare:nNnT {\l_paper_affiliation_authors_int} > {1} {#1:~}
	\href{mailto:#2}{\texttt{#2}}
}

\cs_new_protected:Npn \paper_print_contacts:n #1
{
	\tl_set:Nn \l_paper_affiliation_tl {#1}
	\seq_clear:N \l_paper_contacts_seq
	\int_zero:N \l_paper_affiliation_authors_int
	\seq_map_inline:Nn \g_paper_authors_seq {\paper_contact:nnn ##1}
	\seq_map_inline:Nn \l_paper_contacts_seq {\paper_print_contact:nn ##1}
}
\tl_new:N \l_paper_affiliation_tl

\cs_new_protected:Npn \paper_authblk_author:nnn #1#2#3
{
	\tl_if_blank:nTF {#1} {\author{#2}} {\author[#1]{#2}}
}

\cs_new_protected:Npn \paper_authblk_affiliation:n #1
{
	\affil[#1]{\prop_item:Nn \g_paper_affiliations_prop {#1}\paper_print_contacts:n{#1}}
}

\cs_new_protected:Npn \paper_llncs_author:nnn #1#2#3
{
	\tl_if_empty:NF \l_paper_names_tl {\tl_put_right:Nn \l_paper_names_tl {\and}}
	\tl_put_right:Nn \l_paper_names_tl {#2}
	\tl_if_blank:nF {#1}
	{
		\tl_clear:N \l_tmpa_tl
		\clist_map_inline:nn {#1}
		{
			\tl_if_empty:NF \l_tmpa_tl {\tl_put_right:Nn \l_tmpa_tl {,}}
			\tl_put_right:Nx \l_tmpa_tl
			{\prop_item:Nn \g_paper_affiliation_numbers_prop {##1}}
		}
		\tl_put_right:Nx \l_paper_names_tl
		{\exp_not:N\inst{\exp_not:V\l_tmpa_tl}}
	}
}

\cs_new_protected:Npn \paper_llncs_affiliation:n #1
{
	\tl_if_empty:NF \l_paper_institutes_tl {\tl_put_right:Nn \l_paper_institutes_tl {\and}}
	\prop_get:NnN \g_paper_affiliations_prop {#1} \l_tmpa_tl
	\tl_put_right:NV \l_paper_institutes_tl \l_tmpa_tl
	\tl_put_right:Nn \l_paper_institutes_tl {\paper_print_contacts:n{#1}}
}

\cs_new_protected:Npn \paper_acm_author:nnn #1#2#3
{
	\author{#2}
	\clist_map_inline:nn {#1}
	{\affiliation{\institution{\prop_item:Nn \g_paper_affiliations_prop {##1}}\country{\prop_item:Nn \g_paper_affiliation_countries_prop {##1}}}}
	\tl_if_blank:nF {#3} {\email{#3}}
}

\cs_new_protected:Npn \paper_venue_author:nnn #1#2#3
{
	\tl_if_empty:NF \l_paper_names_tl {\tl_put_right:Nn \l_paper_names_tl {\and}}
	\IfClassLoadedTF{IEEEtran}
	{\tl_put_right:Nn \l_paper_names_tl {\IEEEauthorblockN{#2}\IEEEauthorblockA{}}
		\clist_map_inline:nn {#1}
		{\tl_put_right:Nn \l_paper_names_tl {\IEEEauthorblockA{\prop_item:Nn \g_paper_affiliations_prop {##1}}}}
		\tl_if_blank:nF {#3} {\tl_put_right:Nn \l_paper_names_tl {\IEEEauthorblockA{\href{mailto:#3}{\texttt{#3}}}}}}
	{\tl_put_right:Nn \l_paper_names_tl {#2}
		\clist_map_inline:nn {#1}
		{\tl_put_right:Nn \l_paper_names_tl {\\{\small\normalfont\prop_item:Nn \g_paper_affiliations_prop {##1}}}}
		\tl_if_blank:nF {#3} {\tl_put_right:Nn \l_paper_names_tl {\\{\small\normalfont\href{mailto:#3}{\texttt{#3}}}}}}
}

\cs_new_protected:Npn \paper_balanced_title:n #1
{
	\large
	\skip_set:Nn \leftskip {0pt plus .5\linewidth}
	\skip_set:Nn \rightskip {0pt plus .5\linewidth}
	\skip_set:Nn \parfillskip {\c_zero_skip}
	\int_set:Nn \pretolerance {10000}
	\MakeUppercase{#1}
}

\cs_new_protected:Npn \paper_apply_metadata:
{
	\seq_map_inline:Nn \g_paper_authors_seq {\paper_validate_author:nnn ##1}
	\ifdefined\papertitle
		\ifPaperFullArticle
			\title{\paper_balanced_title:n {\papertitle}}
		\else
			\title{\papertitle}
		\fi
		\hypersetup{pdftitle={\papertitle}}
	\fi
	\tl_if_empty:NF \g_paper_publication_tl
	{
		\hypersetup{pdfsubject={\tl_use:N \g_paper_publication_tl}}
		\ifPaperArticle
			\csMathTitleDescription{\tl_use:N \g_paper_publication_tl}
		\fi
	}
	\date{\tl_use:N \g_paper_date_tl}
	\ifAnonymous
		\author{Anonymous}
		\ifLLNCSVersion\institute{}\authorrunning{Anonymous}\fi
		\hypersetup{pdfauthor={}}
	\else
		\seq_if_empty:NT \g_paper_authors_seq {\author{}}
		\seq_if_empty:NF \g_paper_authors_seq
		{
			\ifLLNCSVersion
				\seq_map_inline:Nn \g_paper_authors_seq {\paper_llncs_author:nnn ##1}
				\seq_map_function:NN \g_paper_affiliations_seq \paper_llncs_affiliation:n
				\exp_args:NV \author \l_paper_names_tl
				\exp_args:NV \institute \l_paper_institutes_tl
			\else
				\ifPublisherVersion
					\IfClassLoadedTF{acmart}
					{\seq_map_inline:Nn \g_paper_authors_seq {\paper_acm_author:nnn ##1}}
					{\seq_map_inline:Nn \g_paper_authors_seq {\paper_venue_author:nnn ##1}
						\exp_args:NV \author \l_paper_names_tl}
				\else
					\seq_if_empty:NTF \g_paper_affiliations_seq
					{
						\tl_set:Nx \l_paper_names_tl
						{\seq_use:Nnnn \g_paper_author_names_seq {~and~} {,~} {,~and~}}
						\exp_args:NV \author \l_paper_names_tl
					}
					{
						\seq_map_inline:Nn \g_paper_authors_seq {\paper_authblk_author:nnn ##1}
						\seq_map_function:NN \g_paper_affiliations_seq \paper_authblk_affiliation:n
					}
				\fi
			\fi
			\hypersetup{pdfauthor={\seq_use:Nn \g_paper_author_names_seq {~and~}}}
		}
	\fi
}
\AtEndPreamble{\bool_if:NT \g_paper_metadata_bool {\paper_apply_metadata:}}
\ExplSyntaxOff

\NewDocumentCommand{\PaperCentredSectionFormat}{}{%
	\titleformat{\section}{\normalfont\normalsize\rmfamily\scshape\centering}{}{0pt}{}%
}
\NewDocumentCommand{\PaperUnnumberedSection}{m}{%
	\section*{\texorpdfstring{\phantomsection}{}#1}%
	\addcontentsline{toc}{section}{#1}%
}
\ifPaperFullArticle
	\RenewDocumentEnvironment{abstract}{}{%
		\begin{quotation}%
		\small\ignorespaces
		\parhead{Abstract}\phantomsection
		\addcontentsline{toc}{section}{Abstract}%
	}{\end{quotation}}
	\RenewDocumentCommand{\TcsDocumentHeading}{sm}{%
		\begingroup
		\PaperCentredSectionFormat
		\PaperUnnumberedSection{#2}%
		\endgroup
	}
\fi
\NewDocumentCommand{\PaperEndMatterHeading}{mm}{%
	\PaperUnnumberedSection{#1}%
	\label{#2}%
}
\DeclareDocumentEnvironment{acknowledgements}{+b}{%
	\ifAnonymous\else
		\PaperEndMatterHeading{\acknowledgementsname}{sec:acknowledgements}#1%
	\fi
}{}
\DeclareDocumentEnvironment{aidisclosure}{}{%
	\PaperEndMatterHeading{\aidisclosurename}{sec:ai-disclosure}%
	\ignorespaces
}{}
\RenewExpandableDocumentCommand{\aidisclosurename}{}{AI Methodology}
\NewTColorBox{PaperAINotice}{}{%
	enhanced, breakable, sharp corners, boxrule=0pt, frame hidden,
	colback=NoticeShade,
	borderline west={2pt}{0pt}{NoticeRule},
	left=12pt, right=12pt, top=10pt, bottom=10pt,
	before skip=\medskipamount, after skip=\medskipamount,
}
\NewDocumentCommand{\aidisclaimer}{O{%
			We used large language models during this research and in writing this
			manuscript. In the \hyperref[sec:ai-disclosure]{\aidisclosurename}
			section, we explain how we conducted the research, how and to what
			extent we used these models, the limitations of their use, and the
			ethical considerations we took into account.}}{%
	\begin{PaperAINotice}#1\end{PaperAINotice}%
}
\RenewExpandableDocumentCommand{\acknowledgementsname}{}{Acknowledgements}
\DeclareDocumentCommand{\hybchange}{m}{\textcolor{HybridChange}{#1}}

\NewDocumentCommand{\PrintDeferredProofAppendix}{}{%
	\section{Deferred Proofs}\label{app:deferred-proofs}%
	\IfDeferredProofsActive{\printDeferredProofs}{}%
}

\NewDocumentCommand{\PaperReferencesHeading}{}{%
	\begingroup
	\PaperCentredSectionFormat
	\PaperUnnumberedSection{\refname}%
	\endgroup%
}

\NewDocumentCommand{\PrintPaperBibliography}{}{%
	\begingroup
	\clearpage
	\setstretch{1}%
	\ifPaperFullArticle
		\RenewDocumentCommand{\bibsection}{}{\PaperReferencesHeading}%
	\fi
	\bibliographystyle{alphaurl}%
	\bibliography{bib/abbrev0,bib/crypto,bib/cstheory,bib/master}%
	\clearpage
	\endgroup%
}

\NewDocumentCommand{\PrintPaperContents}{}{%
	\clearpage
	{\setcounter{tocdepth}{2}%
		\ifPaperFullArticle\PaperCentredSectionFormat\fi
		\tableofcontents}%
	\clearpage%
}

\newcounter{PaperTableRow}
\NewDocumentEnvironment{publicationtable}{O{\normalsize}}{%
	\begingroup
	#1%
	\setcounter{PaperTableRow}{0}%
	\RenewDocumentCommand{\arraystretch}{}{1.35}%
	\setlength{\tabcolsep}{6pt}%
	\setlength{\aboverulesep}{0pt}%
	\setlength{\belowrulesep}{0pt}%
}{%
	\endgroup%
}

\NewExpandableDocumentCommand{\TableAlternateRow}{}{%
	\noalign{\stepcounter{PaperTableRow}}%
	\ifnum\value{PaperTableRow}=1
		\rowcolor{TableHeadShade}%
	\else
		\ifodd\value{PaperTableRow}\else
			\rowcolor{TableStripeShade}%
		\fi
	\fi
}

\NewDocumentCommand{\TableHead}{m}{%
	\textsc{#1}%
}

\Crefname{codeline}{Line}{Lines}
\CodelinesSetup{header-color=PaperAccent}
\AtBeginEnvironment{codebox}{\footnotesize}
\AtBeginEnvironment{codelines}{\footnotesize}

\usetikzlibrary{
	arrows.meta,
	backgrounds,
	calc,
	decorations.pathreplacing,
	fit,
	matrix,
	positioning,
	shapes.geometric
}

\definecolor{tableaccent}{HTML}{36648B}
\definecolor{tableheadbackground}{HTML}{E3E9EF}
\definecolor{tablegroupbackground}{HTML}{EDF1F5}
\definecolor{tablealtbackground}{HTML}{F5F7F9}

\NewDocumentCommand{\BootMkfhe}{}{%
	\MKFHE^{\mathsf{boot}}%
}

\NewDocumentCommand{\BootMkfheDec}{}{%
	\BootMkfhe.\Dec%
}

\NewDocumentCommand{\BootMkfheEnc}{}{%
	\BootMkfhe.\Enc%
}

\NewDocumentCommand{\BootMkfheEval}{}{%
	\BootMkfhe.\Eval%
}

\NewDocumentCommand{\BootMkfheKeyGen}{}{%
	\BootMkfhe.\KeyGen%
}

\NewDocumentCommand{\BootMkfheRateEnc}{}{%
	\BootMkfhe.\funct{RateEnc}%
}

\NewDocumentCommand{\BootMkfheRep}{}{%
	\BootMkfhe.\funct{Rep}%
}

\NewDocumentCommand{\BootMkfheSetup}{}{%
	\BootMkfhe.\Setup%
}

\NewDocumentCommand{\CircularRsms}{}{%
	\RSMS^{\mathsf{circ}}%
}

\NewDocumentCommand{\CircularRsmsEncode}{}{%
	\CircularRsms.\Encode%
}

\NewDocumentCommand{\CircularRsmsEval}{}{%
	\CircularRsms.\Eval%
}

\NewDocumentCommand{\CircularRsmsReconstruct}{}{%
	\CircularRsms.\funct{Reconstruct}%
}

\NewDocumentCommand{\CircularRsmsSetup}{}{%
	\CircularRsms.\Setup%
}

\NewDocumentCommand{\JointCircularBundle}{}{%
	\mathsf{jb}%
}

\NewDocumentCommand{\JointCircularGen}{}{%
	\funct{JKeyGen}%
}

\NewDocumentCommand{\JointCircularIdeal}{}{%
	\mathsf{IdealBundle}%
}

\NewDocumentCommand{\JointCircularParams}{}{%
	\mathsf{jpp}%
}

\NewDocumentCommand{\JointCircularReal}{}{%
	\mathsf{RealBundle}%
}

\NewDocumentCommand{\JointCircularSetup}{}{%
	\funct{JSetup}%
}

\NewDocumentCommand{\ContextCount}{}{%
	Q_{\mathsf{ctx}}%
}

\NewDocumentCommand{\EvaluationContext}{mm}{%
	\theta\left(#1,#2\right)%
}

\NewDocumentCommand{\FloodOutputLength}{}{%
	\ell_{\mathsf{out,fl}}%
}

\NewDocumentCommand{\MaskOutputLength}{}{%
	\ell_{\mathsf{out,mask}}%
}

\NewDocumentCommand{\StreamInputLength}{}{%
	\ell_{\mathsf{in,str}}%
}

\NewDocumentCommand{\ChannelMessage}{mm}{%
	u_{#1,#2}%
}

\NewDocumentCommand{\LocalState}{m}{%
	\mathsf{st}_{#1}%
}

\NewDocumentCommand{\OutputMessage}{m}{%
	\mathbf{d}_{#1}%
}

\NewDocumentCommand{\PreState}{m}{%
	\mathsf{st}^{-}_{#1}%
}

\NewDocumentCommand{\PublicEncoding}{m}{%
	\mathsf{ek}_{#1}%
}

\NewDocumentCommand{\ReconstructedOutput}{}{%
	\mathbf{y}_{\mathsf{rec}}%
}

\NewDocumentCommand{\RsmsExp}{mm}{%
	\funct{Exp}^{\SmsTag,#2}_{#1}%
}

\NewDocumentCommand{\RsmsHybrid}{m}{%
	\Hyb^{\mathsf{rsms}}_{#1}%
}

\NewDocumentCommand{\LayerSampler}{}{%
	\mathsf{S}%
}

\NewDocumentCommand{\OutputLayer}{m}{%
	\mathsf{L}_{#1}%
}

\NewDocumentCommand{\OutputDim}{}{%
	m%
}

\NewDocumentCommand{\PartyCount}{}{%
	n%
}

\NewDocumentCommand{\SecretDim}{}{%
	\nu%
}

\NewDocumentCommand{\ServerDim}{}{%
	n_0%
}

\NewDocumentCommand{\ShortDim}{}{%
	k%
}

\NewDocumentCommand{\AhmacKeySim}{}{%
	\Sim_{\mathsf{mac}}%
}

\NewDocumentCommand{\EvaluatedKey}{m}{%
	\mbf{\rho}^{\mathsf{ev}}_{#1}%
}

\NewDocumentCommand{\EvaluatedTag}{m}{%
	\mbf{\tau}_{#1}%
}

\NewDocumentCommand{\InitKey}{mm}{%
	\mbf{\sfk}_{#1,#2}%
}

\NewDocumentCommand{\InitTag}{mm}{%
	\mbf{\sigma}_{#1,#2}%
}

\NewDocumentCommand{\MacEvalKey}{m}{%
	\ek^{\mathsf a}_{#1}%
}

\NewDocumentCommand{\MacEvalSim}{m}{%
	\ek^{\mathsf{sim}}_{#1}%
}

\NewDocumentCommand{\MacSecret}{m}{%
	\sk^{\mathsf a}_{#1}%
}

\NewDocumentCommand{\AhmacExpIdeal}{mm}{%
	\funct{Exp}^{\mathsf{ideal}}_{\AHMAC,#1,#2}%
}

\NewDocumentCommand{\AhmacExpReal}{m}{%
	\funct{Exp}^{\mathsf{real}}_{\AHMAC,#1}%
}

\NewDocumentCommand{\AhmacSetup}{}{%
	\AHMAC.\Setup%
}

\NewDocumentCommand{\AhmacVectorEvalKey}{}{%
	\AHMAC.\funct{EvalKey}^{\mathsf{vec}}%
}

\NewDocumentCommand{\AhmacVectorEvalTag}{}{%
	\AHMAC.\funct{EvalTag}^{\mathsf{vec}}%
}

\NewDocumentCommand{\CyclicAhmac}{}{%
	\AHMAC^{\mathsf{circ}}%
}

\NewDocumentCommand{\CyclicAhmacEvalKey}{}{%
	\CyclicAhmac.\funct{EvalKey}%
}

\NewDocumentCommand{\CyclicAhmacEvalTag}{}{%
	\CyclicAhmac.\funct{EvalTag}%
}

\NewDocumentCommand{\CyclicAhmacSetup}{}{%
	\CyclicAhmac.\Setup%
}

\NewDocumentCommand{\CyclicAhmacVectorEvalKey}{}{%
	\CyclicAhmac.\funct{EvalKey}^{\mathsf{vec}}%
}

\NewDocumentCommand{\CyclicAhmacVectorEvalTag}{}{%
	\CyclicAhmac.\funct{EvalTag}^{\mathsf{vec}}%
}

\NewDocumentCommand{\InitAuthSim}{}{%
	\Sim_{\mathsf{init,mac}}%
}

\NewDocumentCommand{\InitAuthSimSetup}{}{%
	\InitAuthSim.\Setup%
}

\NewDocumentCommand{\OteEnc}{}{%
	\OTE.\Enc%
}

\NewDocumentCommand{\OteEncSim}{}{%
	\Sim_{\mathsf E}%
}

\NewDocumentCommand{\OteHashSim}{}{%
	\Sim_{\mathsf H}%
}

\NewDocumentCommand{\OteSetup}{}{%
	\OTE.\Setup%
}

\NewDocumentCommand{\Lbl}{m}{\mathsf{#1}}

\NewDocumentCommand{\BootKey}{}{\key{bsk}}
\NewDocumentCommand{\ChallengeCiphertexts}{}{\key{CT}}
\NewDocumentCommand{\CorruptChannels}{}{\key{ch}}
\NewDocumentCommand{\TransitionData}{}{\key{tr}}

\NewDocumentCommand{\Il}{}{%
	\ell_{\mathsf{in}}%
}

\NewDocumentCommand{\Ol}{}{%
	\ell_{\mathsf{out}}%
}

\NewDocumentCommand{\SmsTag}{}{%
	\schemestyle{sms}%
}

\NewDocumentCommand{\RoundBit}{}{%
	\Round{q}{2}%
}

\NewDocumentCommand{\MkfheDec}{}{%
	\MKFHE.\Dec%
}

\NewDocumentCommand{\MkfheEnc}{}{%
	\MKFHE.\Enc%
}

\NewDocumentCommand{\MkfheEval}{}{%
	\MKFHE.\Eval%
}

\NewDocumentCommand{\MkfheExpand}{}{%
	\MKFHE.\Expand%
}

\NewDocumentCommand{\MkfheKeyGen}{}{%
	\MKFHE.\KeyGen%
}

\NewDocumentCommand{\MkfheSetup}{}{%
	\MKFHE.\Setup%
}

\NewDocumentCommand{\BootErrorBound}{}{%
	\beta_{\mathsf{boot}}%
}

\NewDocumentCommand{\CircularFloodWidth}{}{%
	B_{\mathsf{fl}}^{\mathsf{circ}}%
}

\NewDocumentCommand{\FloodSeed}{m}{%
	\sfk^{\mathsf{fl}}_{#1}%
}

\NewDocumentCommand{\FloodWidth}{}{%
	\SmsFloodBound%
}

\NewDocumentCommand{\MkfheEvalBound}{}{%
	\beta_{\mathsf{ev}}%
}

\NewDocumentCommand{\PairSeed}{mm}{%
	\sfk^{\mathsf{pair}}_{#1,#2}%
}

\NewDocumentCommand{\SmsFloodBound}{}{%
	B_{\mathsf{fl}}%
}

\NewDocumentCommand{\AhmacDepth}{}{%
	d_{\mathsf{mac}}%
}

\NewDocumentCommand{\AhmacPrfKey}{}{%
	\kk_{\mathsf{F}}%
}

\NewDocumentCommand{\JointSecret}{}{%
	\mathbf{s}_{\mathsf{joint}}%
}

\NewDocumentCommand{\OteKey}{}{%
	\mathsf{opk}%
}

\NewDocumentCommand{\FloodPrf}{}{%
	\sfF'%
}

\NewDocumentCommand{\FloodPrfEval}{}{%
	\FloodPrf.\funct{Eval}%
}

\NewDocumentCommand{\FloodPrfGen}{}{%
	\FloodPrf.\funct{Setup}%
}

\NewDocumentCommand{\FloodSet}{}{%
	\mathcal{I}_{\mathsf{fl}}%
}

\NewDocumentCommand{\MaskPrf}{}{%
	\sfF%
}

\NewDocumentCommand{\MaskPrfEval}{}{%
	\MaskPrf.\funct{Eval}%
}

\NewDocumentCommand{\MaskPrfGen}{}{%
	\MaskPrf.\funct{Setup}%
}

\NewDocumentCommand{\RateBody}{m}{%
	\mathbf{u}_{#1}%
}

\NewDocumentCommand{\RateCipher}{m}{%
	\mbf{\ct}_{#1}%
}

\NewDocumentCommand{\RateError}{}{%
	\epsilon_{\mathsf{rate}}%
}

\NewDocumentCommand{\BlockContract}{mm}{%
	\funct{Ctr}_{#1}\left(#2\right)%
}

\NewDocumentCommand{\BootRepCompile}{}{%
	\funct{BootRepCircuit}%
}

\NewDocumentCommand{\RepCircuit}{m}{%
	\mathcal{C}_{#1}%
}

\NewDocumentCommand{\RepCompile}{}{%
	\funct{RepCircuit}%
}

\NewDocumentCommand{\RepDepthConsT}{}{%
	c_{\mathsf{rep}}%
}

\NewDocumentCommand{\RepFunction}{m}{%
	\sfF_{#1}%
}

\NewDocumentCommand{\Bits}{}{%
	\funct{Bits}%
}

\NewDocumentCommand{\CenterLift}{m m}{%
	\funct{lift}_{#1}\paren{#2}%
}

\NewDocumentCommand{\DGauss}{m}{%
	\Distribution_{\ZZ,#1}%
}

\NewDocumentCommand{\LocalRoundConsT}{}{%
	c_{\mathsf{LR}}%
}

\NewDocumentCommand{\Round}{mm}{%
	\funct{Round}_{#1\to #2}%
}

\NewDocumentCommand{\RoundsCalE}{}{%
	\gamma_{\mathsf{rnd}}%
}

\NewDocumentCommand{\TruncatedGaussian}{mm}{%
	\Distribution_{\ZZ,#1,\leq #2}%
}

\NewDocumentCommand{\RsmsEncode}{}{%
	\RSMS.\Encode%
}

\NewDocumentCommand{\RsmsEval}{}{%
	\RSMS.\Eval%
}

\NewDocumentCommand{\RsmsSetup}{}{%
	\RSMS.\Setup%
}

\NewDocumentCommand{\ExpValue}{}{%
	\mathop{\mathsf{Exp}}%
}

\NewDocumentCommand{\PMod}{m}{%
	\allowbreak\mkern6mu(\mathrm{mod}\,#1)%
}

\NewDocumentCommand{\Set}{m}{%
	\left\{#1\right\}%
}

\NewDocumentCommand{\StatDistValue}{}{%
	\mathop{\Delta\mathsf{SD}}\nolimits%
}

\NewDocumentCommand{\RawShare}{m}{%
	\mbf{\alpha}_{#1}%
}

\NewDocumentCommand{\ReconOut}{m}{%
	\mathbf{y}^{\mathsf{rec}}_{#1}%
}

\NewDocumentCommand{\SmsMessage}{m}{%
	\mathbf{d}_{#1}%
}

\NewDocumentCommand{\EvaluationDepth}{}{%
	d_{\mathsf{ev}}%
}

\NewDocumentCommand{\JointCircularKeyGen}{}{%
	\funct{JointKeyGen}%
}

\NewDocumentCommand{\OwnerBundle}{m}{%
	\mathsf{jb}_{#1}%
}

\NewDocumentCommand{\StreamDepth}{}{%
	d_{\mathsf{str}}%
}

\NewDocumentCommand{\StreamKey}{o}{%
	\sfk^{\mathsf{str}}\IfValueT{#1}{_{#1}}%
}

\NewDocumentCommand{\StreamPrf}{}{%
	\sfF_{\mathsf{str}}%
}

\NewDocumentCommand{\StreamPrfEval}{}{%
	\StreamPrf.\funct{Eval}%
}

\NewDocumentCommand{\StreamPrfGen}{}{%
	\StreamPrf.\funct{Setup}%
}

\NewDocumentCommand{\BoxTextSize}{}{\fontsize{10pt}{12.5pt}\selectfont}

\newmdenv[
	innerbottommargin = 0.45\baselineskip, innerleftmargin   = 0.75em, innerrightmargin  = 0.75em, innertopmargin    = 0.45\baselineskip, linewidth         = 0.5pt, nobreak           = true, roundcorner       = 1pt, skipabove         = 0.35\baselineskip, skipbelow         = 0.35\baselineskip, font			  = \BoxTextSize ]{hybridbox}

\NewTcbTheorem[
	use counter*      = theorem, Crefname          = {Construction}{Constructions} ]{constructionbox}{Construction}{
	after skip             = 0.5\baselineskip,
	arc                    = 1pt,
	before skip            = 0.5\baselineskip,
	bottom                 = 0.45\baselineskip,
	boxrule                = 0.5pt,
	breakable,
	colback                = white,
	colframe               = black,
	coltitle               = black,
	description delimiters parenthesis,
	enhanced jigsaw,
	fonttitle              = \small\normalfont\scshape,
	left                   = 0.75em,
	outer arc              = 1pt,
	right                  = 0.75em,
	separator sign         = {},
	terminator sign none,
	top                    = 0.7\baselineskip,
	attach boxed title to top left = {
			xshift  = 0.75em,
			yshift* = -\tcboxedtitleheight/2
		},
	boxed title style = {
			arc           = 1pt,
			bottom        = 0pt,
			boxrule       = 0pt,
			colback       = white,
			colframe      = white,
			left          = 0pt,
			outer arc     = 1pt,
			right         = 0.45em,
			top           = 0pt,
		}
}{alg}

\allowdisplaybreaks

\newguymarker{damiano}{Damiano}{HotPink4}
\newguymarker{agni}{Agni}{RoyalBlue4}

\ExplSyntaxOn
\prop_new:N \g_paper_orcid_prop
\prop_new:N \g_paper_index_prop
\NewDocumentCommand{\PaperAuthorExtras}{mmm}
{
	\prop_gput:Nnn \g_paper_orcid_prop {#1} {#2}
	\prop_gput:Nnn \g_paper_index_prop {#1} {#3}
}
\cs_set_protected:Npn \paper_llncs_author:nnn #1#2#3
{
	\tl_if_empty:NF \l_paper_names_tl {\tl_put_right:Nn \l_paper_names_tl {\and}}
	\tl_put_right:Nn \l_paper_names_tl {#2}
	\tl_if_blank:nF {#1}
	{
		\tl_clear:N \l_tmpa_tl
		\clist_map_inline:nn {#1}
		{
			\tl_if_empty:NF \l_tmpa_tl {\tl_put_right:Nn \l_tmpa_tl {,}}
			\tl_put_right:Nx \l_tmpa_tl
			{\prop_item:Nn \g_paper_affiliation_numbers_prop {##1}}
		}
		\tl_put_right:Nx \l_paper_names_tl
		{\exp_not:N\inst{\exp_not:V\l_tmpa_tl}}
	}
	\prop_get:NnNT \g_paper_orcid_prop {#2} \l_tmpb_tl
	{\tl_put_right:Nx \l_paper_names_tl {\exp_not:N\orcidID{\exp_not:V\l_tmpb_tl}}}
	\prop_get:NnNT \g_paper_index_prop {#2} \l_tmpb_tl
	{\tl_put_right:Nx \l_paper_names_tl {\exp_not:N\protect\exp_not:N\index{\exp_not:V\l_tmpb_tl}}}
}
\ExplSyntaxOff

%% file: abstract.tex
\begin{abstract}
    We study reusable simultaneous-message and succinct secure computation (reusable SMS) in the multiparty setting, where one server holds a long input and each of $n$ clients holds a short input. The parties encode their inputs once and then evaluate many polynomial-size computations over the same inputs, with input communication essentially independent of the server's input length. We make two contributions.

    \subparagraph{Bounded-depth circuits.} First, assuming the hardness of Learning With Errors (LWE) with a subexponential modulus-to-noise ratio, we construct a reusable $(n+1)$-party SMS protocol for Boolean circuits of bounded depth without indistinguishability obfuscation. Its reusable input round communicates the clients' inputs essentially at rate one, up to an additive overhead polynomial in the security parameter, the circuit depth, and the number of parties, and its output communication is linear in the output length up to a polynomial factor.

    \subparagraph{Unbounded-depth circuits.} Second, under a variant of circular LWE, we remove the depth bound, so that one reusable input transcript supports polynomial-size circuits of any depth and the input communication no longer depends on the depth. Both constructions achieve static semi-honest simulation security under honestly generated keys, with public output reconstruction, and use ideal authenticated private channels only to exchange one seed per pair of parties.

    To the best of our knowledge, these are the first multiparty reusable SMS protocols with essentially optimal input-succinct communication from lattice assumptions without indistinguishability obfuscation.
\end{abstract}

%% file: sections/introduction.tex
\section{Introduction}\label{sec:introduction}
\begingroup
\emergencystretch=4em

Imagine that you are a real-world practitioner (or, perhaps, you are) and you face the following problem. You have $\PartyCount+1$ parties, each holding some input $\mathbf{x}_i$, and you would like to publicly compute some function $f$ of these values. Unfortunately, $\Party_0$'s input $\mathbf{x}_0$ is particularly large, to the point that it is infeasible to send it over a network.

The most efficient solution you can design (both in terms of communication and computation) is to delegate the computation of $f$ to $\Party_0$. In a first round, all parties reveal their inputs to $\Party_0$, who then computes $f$ and delivers the result back to everybody else. Essentially, we have a two-round protocol, with total communication
\[
	\sum_{i=1}^{\PartyCount}\abs{\mathbf{x}_i}+\PartyCount\cdot\abs{f(\mathbf{x}_0,\dots,\mathbf{x}_{\PartyCount})}
\]
and computation equal to the complexity of $f$. As an additional useful property, if later on the parties decide to evaluate a second function $g$ on the same inputs, $\Party_0$ can immediately compute the result without any further interaction. To summarise, the first round is \emph{reusable} across executions.
\begin{center}
	\textit{What if, however, all inputs are sensitive information that should be revealed neither to $\Party_0$ nor to anybody else?}
\end{center}
This scenario arises frequently in applications, and a good example is a pharmaceutical company that wants to run a complex computation, described by gigabytes of data $\mathbf{x}_0$, on the health data of a group of patients. All parties need to keep their inputs private, the patients because the data concerns their health and the company because it wants to protect its work from competitors. Ideally, interaction should also be minimal, so the protocol should run in only two rounds, and its communication should not grow with the size of the company's algorithm. Once the patients have encoded their data, the company may moreover run further analyses on it without a new input round.

This is, of course, the kind of question that secure multiparty computation ($\MultiPartyComputation$) can solve, but as a practitioner, you will soon realise that security comes at a cost (or you may already know it), because all known $\MultiPartyComputation$ constructions incur relatively large complexity overheads compared to the insecure solution we have just considered. Seeing these costs, practitioners are often tempted to give up on security.

In this work, we try to shed light on this aspect by investigating how close the complexity of an $\MultiPartyComputation$ protocol can be to that of the efficient but insecure solution, which we took as our benchmark. We study this in asymptotic terms, focusing on the semi-honest model with a dishonest majority.

\paragraph{Prior Work.}
Variants of our question have been studied for several years, and at first, research focused on simpler complexity measures, such as the number of rounds. This trend peaked in the last decade, when a series of works proved how to build semi-honest $\MultiPartyComputation$ with the best round complexity possible, namely, 2 rounds, under weaker and weaker assumptions~\cite{TCC:GGHR14,C:CleMcG15,C:GorLiuShi15,EC:MukWic16,FOCS:GarSri17,EC:BenLin18,EC:GarSri18a}. Notice that this already matches the complexity of our most efficient but insecure solution.

While this initial line of work focused its analysis on standalone executions of the $\MultiPartyComputation$ protocols, subsequent efforts investigated the round complexity when the participants evaluate multiple functions on the same inputs~\cite{EC:IKOPS11,TCC:AJJM20,TCC:BenLin20,TCC:BGMM20,EC:BJKL21}. This led to the introduction of \emph{reusable} non-interactive secure computation ($\NISC$), which consists of protocols that use one round to commit to the inputs, plus one additional round per function evaluation to reconstruct the outputs. This is the best complexity possible and, once again, it matches that of our insecure benchmark.

More recent works have started to focus on the communication complexity aspect of $\NISC$, and in 2019, D{\"o}ttling et al. introduced the notion of trapdoor hashing \cite{C:DGIMMO19}, which can be viewed as a two-party $\NISC$ where the total communication is sublinear (or even independent) in one party's input. This is essentially optimal, as sublinear communication in the input size of multiple parties is impossible at the information-theoretic level, since even the inner product of two bit strings needs communication linear in their length~\cite{FOCS:ChoGol85}. Initial constructions of this primitive were essentially restricted to linear functions of the compressed input \cite{C:DGIMMO19,C:RoySin21}; however, subsequent works expanded the class of supported operations to any efficiently computable function \cite{EC:AbrRoySch24,C:AbrMalRoy25,EC:BJSS25,EC:CouHegPu25,STOC:AbrMalRoy25}. Until recently, all these results were restricted to standalone executions in the two-party setting. The trend changed with the work of Agarwal, Jain, Srinivasan, and Wu \cite{EC:AJSW26}, which, for the first time, brought attention to the reusability of the first-round messages and the multiparty setting. They called a 2-round protocol with succinct communication in one party's input and a reusable first round a \emph{reusable simultaneous-message and succinct secure computation} (reusable $\SMS$, or $\RSMS$ for short). More formally, their work showed how to construct a 2-party reusable $\SMS$ from $\LWE$. They then generalised the notion to the multiparty setting and constructed the first $(\PartyCount+1)$-party reusable $\SMS$ from indistinguishability obfuscation ($\iO$) \cite{C:BGIRSV01,FOCS:GGHRSW13,STOC:JaiLinSah21}.

\subsection{Our Results}
In this paper, we show that $(\PartyCount+1)$-party reusable $\SMS$ protocols do not require the use of primitives as strong as $\iO$. We do so by presenting the first $(\PartyCount+1)$-party reusable $\SMS$ that supports any bounded-depth computation from the hardness of $\LWE$ with a subexponential modulus-to-noise ratio.

\begin{theorem}[Informal Version of \cref{thm:main}]
	Assume the hardness of $\LWE$ with a subexponential modulus-to-noise ratio. Then, there exists a $(\PartyCount+1)$-party $\RSMS$ that supports every polynomial-size Boolean circuit $C$ of depth at most $d$ in a polynomial tuple fixed independently of setup, where, to commit the inputs $\mathbf{x}_0,\dots,\mathbf{x}_{\PartyCount}$, the total communication is
	\[
		\sum_{i=1}^{\PartyCount}\abs{\mathbf{x}_i}+\poly(\secparam,\PartyCount,d,\log\abs{\mathbf{x}_0}),
	\]
	and, to reconstruct each output $C(\mathbf{x}_0,\dots,\mathbf{x}_{\PartyCount})$, the total communication is
	\[
		\abs{C(\mathbf{x}_0,\dots,\mathbf{x}_{\PartyCount})}\cdot\poly(\secparam,\PartyCount,d).
	\]
\end{theorem}

Observe that this almost matches the communication complexity of our insecure benchmark protocol, since we need only two rounds, the first of which is reusable. Moreover, the communication in the first round is worse only by a $\poly(\secparam,\PartyCount,d)$ \emph{additive} term (notice that a $\PartyCount\cdot\poly(\secparam)$ additive term is unavoidable, as each party needs to encrypt their input $\mathbf{x}_i$). The communication in the output reconstruction round is instead worse by a $\poly(\secparam,\PartyCount,d)$ \emph{multiplicative} term. It is worth noticing that the $\iO$-based construction of \cite{EC:AJSW26} avoids this multiplicative overhead and obtains communication exactly equal to $(\PartyCount+1)\cdot\abs{C(\mathbf{x}_0,\dots,\mathbf{x}_{\PartyCount})}$. However, as we will argue later, with the current understanding of lattice techniques, obtaining rate-1 communication in the output seems an infeasible task.

\paragraph{Asymptotic Improvements Using Circular $\LWE$.}
We improve our first result by relying on a variant of circular $\LWE$. This removes the communication dependence on the circuit depth and supports polynomial-size circuits without a setup-time depth bound.

\begin{theorem}[Informal Version of \cref{thm:circular-main}]
	Assuming the hardness of a variant of circular $\LWE$, there exists a $(\PartyCount+1)$-party $\RSMS$ that supports every polynomial-size Boolean circuit $C$ in a polynomial tuple fixed independently of setup, where, to commit the inputs $\mathbf{x}_0,\dots,\mathbf{x}_{\PartyCount}$, the total communication is
	\[
		\sum_{i=1}^{\PartyCount}\abs{\mathbf{x}_i}+\PartyCount\cdot\poly(\secparam,\log\abs{\mathbf{x}_0}),
	\]
	and, to reconstruct each output $C(\mathbf{x}_0,\dots,\mathbf{x}_{\PartyCount})$, the total communication is
	\[
		(\PartyCount+1)\cdot\abs{C(\mathbf{x}_0,\dots,\mathbf{x}_{\PartyCount})}\cdot\poly(\secparam).
	\]
\end{theorem}
Except for the $\poly(\secparam)$ multiplicative overhead in the output reconstruction round, this is essentially optimal. Both results are feasibility results, as are those of Agarwal et al., because the authenticated computation contains the entire multi-key homomorphic evaluation, which keeps the concrete cost far from practical.

\paragraph{Model.} Both protocols achieve static semi-honest simulation security under honestly generated keys, with public reconstruction of the outputs. The number of parties and the tuple of evaluated circuits are fixed before setup, and every party takes part in every evaluation, whereas the mrNISC notion of Benhamouda and Lin~\cite{TCC:BenLin20} also lets parties join later and evaluate on subsets, which we do not claim. Our protocols also use ideal authenticated private channels, though only to send one $\secparam$-bit seed per pair in the input round, so the comparison with the $\iO$-based protocol of Agarwal et al. is not exact. A non-interactive key exchange from $\LWE$ with a superpolynomial modulus-to-noise ratio~\cite{PKC:GKRS20} removes these channels, since every pair can derive its seed from published keys, and this keeps semi-honest security while adding only $\poly(\secparam)$ bits per party.

\subsection{Technical Overview}
\label{sec:technical-overview}

Our starting point is the $\LWE$-based two-party reusable simultaneous-message succinct secure computation of Agarwal et al.~\cite{EC:AJSW26}. Their construction uses a levelled fully homomorphic encryption scheme ($\FHE$), algebraic homomorphic MACs ($\AHMAC$) \`a la~\cite{C:MORS25,FOCS:IshLiLin25}, and a succinct oblivious tensor evaluation construction ($\OTE$)~\cite{EC:AbrRoySch24,STOC:AbrMalRoy25}. All of these can be built from $\LWE$!

\paragraph{Algebraic Homomorphic MACs.} We recall that an $\AHMAC$ involves two parties, an evaluator and an authenticator. During a setup phase, the authenticator samples a chain of secret keys $\mathbf{s}_0, \dots, \mathbf{s}_d\in\ZZ_q^{\SecretDim}$ and provides the evaluator with an evaluation key $\ek=(\ct_1, \dots, \ct_d)$, where $\ct_i$ consists of an encryption of $\mathbf{s}_i$ under $\mathbf{s}_{i-1}$. For any Boolean circuit $C$ of depth $d$, this primitive allows the participants to non-interactively convert an additive secret-sharing of the tensor product $\mathbf{x}\otimes \mathbf{s}_0$, where $\mathbf{x}\in\bits^\ell$ is a value known only to the evaluator, into an additive secret-sharing of $C(\mathbf{x})\otimes \mathbf{s}_d$. The name of the primitive stems from the fact that we can view the evaluator's share as a MAC on $\mathbf{x}$, whereas the authenticator's share and $\mathbf{s}_0, \dots, \mathbf{s}_d$ form the corresponding authentication key.

\paragraph{Succinct Oblivious Tensor Evaluation.} The above description of $\AHMAC$ does not specify how the parties derive the initial additive secret-sharing of $\mathbf{x}\otimes \mathbf{s}_0$. A natural way to do this is to use a succinct $\OTE$ construction~\cite{EC:AbrRoySch24,STOC:AbrMalRoy25}. This is a one-round protocol between a hasher with input $\mathbf{x}\in\ZZ_q^\ell$ and an encoder with input $\mathbf{s}\in\ZZ_q^{\SecretDim}$. The parties derive a secret-sharing of $\mathbf{x}\otimes \mathbf{s}$ without revealing information about each other's inputs. An $\OTE$ provides the additional efficiency guarantee that the total communication is independent of the dimension of $\mathbf{x}$.

\paragraph{The Two-Party $\RSMS$ of~\cite{EC:AJSW26}.} Recall that in the construction of Agarwal et al., the parties encrypt their input as follows.
\begin{itemize}
	\item Alice sends an $\OTE$ hash of $\mathbf{x}_0$ to the other party.
	\item Simultaneously, Bob runs the $\AHMAC$ setup to derive secret keys $\mathbf{s}_0, \dots, \mathbf{s}_d\in\ZZ_q^{\SecretDim}$ and an evaluation key $\ek$. Next, he computes an $\FHE$ encryption $\ct$ of his input $\mathbf{x}_1$ using $\mathbf{s}_d$ as a secret key.\footnote{In~\cite{EC:AJSW26}, the authors actually required Bob to also secret-share $\ct\otimes \mathbf{s}_0$. There is actually no need to do this.}
	      Finally, he sends $\ek$, $\ct$, and an $\OTE$ encoding of $\mathbf{s}_0$ to Alice.
\end{itemize}
To evaluate a circuit $C$, Alice and Bob first run the $\OTE$ to derive a secret-sharing of $\mathbf{x}_0\otimes \mathbf{s}_0$. Next, the parties homomorphically evaluate the circuit $C'(\mathbf{x}_0):=\FHEEval(C(\mathbf{x}_0,\cdot),\ct)$ over the $\AHMAC$, where $\ct$ is hardcoded. In this way, they obtain a secret-sharing of $\ct_{\Lbl{ev}}\otimes \mathbf{s}_d$, where $\ct_{\Lbl{ev}}$ encrypts $C(\mathbf{x}_0,\mathbf{x}_1)$ under $\mathbf{s}_d$. For the last step, the authors relied on the fact that in most levelled $\FHE$ constructions, the decryption of $\ct_{\Lbl{ev}}$ is performed in two stages. First, we compute $\mathbf{v}^\intercal\cdot(\ct_{\Lbl{ev}}\otimes \mathbf{s}_d)$ for a constant vector $\mathbf{v}$ that depends only on the $\FHE$ construction, to derive a scalar $\mu=\gamma\cdot m+e$, where $m$ is the plaintext, $\gamma$ is a scale factor, and $e$ is a noise term of magnitude $\abs{e}\leq\gamma/2$. Second, we remove the noise by rounding $\mu$. By using any such levelled $\FHE$ scheme, Alice and Bob can benefit from the linear property of the first part of decryption to locally convert the secret-sharing of $\ct_{\Lbl{ev}}\otimes \mathbf{s}_d$ into a secret-sharing of $\mu$. At last, they rely on the fact that, if $\abs{e}\ll\gamma$, they can derive a secret-sharing of $m$ from a secret-sharing of $\mu$ by locally rounding their shares~\cite{C:DHRW16}.

\subsection{Our Multiparty Reusable Protocol} Our main observation is that the blueprint of~\cite{EC:AJSW26} can be generalised to any number of parties using $\MKFHE$~\cite{STOC:LopTroVai12,EC:MukWic16} and running an instance of the two-party $\AHMAC$ for each pair $(\Party_0,\Party_i)$, where $\Party_0$ denotes the party with the long input.

To understand our ideas, we must take a closer look at the $\LWE$-based $\MKFHE$ scheme of Mukherjee and Wichs~\cite{EC:MukWic16}.

\paragraph{The Multi-Key $\FHE$ of~\cite{EC:MukWic16}.} Similarly to $\FHE$, $\MKFHE$ allows us to perform computations over encrypted inputs to obtain encryptions of the correct outputs. It also permits homomorphic evaluation when each input is encrypted under a different, independently sampled key, whereas $\FHE$ typically requires every input to use the ``same'' secret key. No individual key suffices to decrypt the output, since that would violate the privacy of inputs encrypted under the other keys. Decryption therefore requires all keys.

More formally, in the $\MKFHE$ construction of Mukherjee and Wichs, each secret key contains a distinguished vector $\mathbf{s}_i\in\ZZ_q^{\SecretDim}$. The final result of the computation is encrypted under the ``joint'' key
\[\JointSecret\cqq\begin{bmatrix}
		\mathbf{s}_1 \\
		\vdots       \\
		\mathbf{s}_{\PartyCount}
	\end{bmatrix}\in\ZZ_q^{\PartyCount\cdot\SecretDim}.\]
Moreover, a public representation procedure maps an evaluated ciphertext to a vector $\mathbf{r}$ such that $\langle\mathbf{r},\JointSecret\rangle=\gamma\cdot m+e\PMod q$ for a bounded error $e$. Decryption computes this inner product and rounds the result.

\paragraph{Our Protocol.} The parties can therefore proceed as follows.
\begin{itemize}
	\item Party $\Party_0$ sends an $\OTE$ hash of its input $\mathbf{x}_0$ to everybody else.
	\item Each other party $\Party_i$ samples an $\MKFHE$ secret key with distinguished block $\mathbf{s}_i$, and runs the $\AHMAC$ setup with $\mathbf{s}_i$ as the terminal key to obtain an input secret $\mathbf{s}_{i,0}$ and an evaluation key $\ek_i$. Finally, the party sends $\ek_i$ together with an $\OTE$ encoding of $\mathbf{s}_{i,0}$ and a rate-one hybrid encryption of its input $\mathbf{x}_i$.
\end{itemize}
To evaluate a circuit $C$, each pair $(\Party_0,\Party_i)$ locally evaluates the $\OTE$ messages to derive an additive secret-sharing of $\mathbf{x}_0\otimes\mathbf{s}_{i,0}$. Which function of $\mathbf{x}_0$ should the pair authenticate if decryption requires all the clients' secrets? Once we fix the clients' messages, the entire $\MKFHE$ evaluation is a deterministic public function of $\mathbf{x}_0$ alone. We hardcode the clients' ciphertexts and represent the bits of $\mathbf{x}_0$ by trivial noiseless ciphertexts. These ciphertexts can be noiseless because authentication, not encryption, is what hides $\mathbf{x}_0$. For output $o$, we apply the public representation procedure to the evaluated ciphertext to obtain $\mathbf{r}_o(\mathbf{x}_0)$ with $\langle\mathbf{r}_o(\mathbf{x}_0),\JointSecret\rangle=\gamma\cdot m+e\PMod q$.

As in Agarwal et al.~\cite{EC:AJSW26}, we authenticate the homomorphic evaluation as a function of $\mathbf{x}_0$ and use the linear part of decryption. Our new ingredient extends this approach to many clients by splitting the decryption inner product into terms that each pair can compute on its own. Since $\JointSecret$ stacks $\mathbf{s}_1,\dots,\mathbf{s}_{\PartyCount}$, we split $\mathbf{r}_o(\mathbf{x}_0)$ into corresponding blocks $\mathbf{r}_{o,i}(\mathbf{x}_0)$ and write the inner product as $\sum_{i=1}^{\PartyCount}\langle\mathbf{r}_{o,i}(\mathbf{x}_0),\mathbf{s}_i\rangle$. Each summand depends on the public messages, $\mathbf{x}_0$ and the secret of a single client. Thus, each pair $(\Party_0,\Party_i)$ can use the two-party $\AHMAC$ to share its summand without interacting with any other pair.

Although $\Party_0$ can compute $\mathbf{r}_{o,i}(\mathbf{x}_0)$ in the clear and $\Party_i$ holds $\mathbf{s}_i$, neither party can compute their inner product alone. To keep this value hidden from both parties, we use the $\AHMAC$ with terminal key $\mathbf{s}_i$ on the Boolean circuit for $\mathbf{x}_0\mapsto\mathbf{r}_{o,i}(\mathbf{x}_0)$. For each coordinate $b$, party $\Party_0$ obtains a tag $\mbf{\sigma}[b]=\mathbf{r}_{o,i}(\mathbf{x}_0)[b]\cdot\mathbf{s}_i+\mathbf{k}[b]$, and $\Party_i$ obtains the key $\mathbf{k}[b]$. The parties thus share all $\SecretDim^2$ entries of $\mathbf{r}_{o,i}(\mathbf{x}_0)\otimes\mathbf{s}_i$, but decryption requires only the $\SecretDim$ diagonal products $\mathbf{r}_{o,i}(\mathbf{x}_0)[b]\cdot\mathbf{s}_i[b]$. Each party therefore keeps entry $b$ of block $b$ of its share and sums over $b$, and this diagonal contraction gives the pair additive shares of $\langle\mathbf{r}_{o,i}(\mathbf{x}_0),\mathbf{s}_i\rangle$. When we sum the contracted shares over all clients, we obtain a sharing of $\mu\cqq\langle\mathbf{r}_o,\JointSecret\rangle=\gamma\cdot m+e\PMod q$, where $m=C(\mathbf{x}_0,\mathbf{x}_1,\dots,\mathbf{x}_{\PartyCount})$. Thus, the authenticated block decomposition computes the linear part of joint $\MKFHE$ decryption. The representation circuit computes modular inner products layer by layer, so we allow a logarithmic factor over the evaluation depth when setting the $\AHMAC$ depth bound at setup.

We cannot finish decryption by locally rounding the shares of $\mu$ as Agarwal et al.~\cite{EC:AJSW26} do in the two-party protocol. With two shares $a$ and $\mu-a$ for uniform $a$, the fractional parts discarded in rounding cancel up to the scaled error $e/\gamma$. The rounded shares therefore sum to $m$ unless $a$ lies within about $\abs{e}$ of a rounding boundary, which for $\gamma=q/2$ happens with probability proportional to $\abs{e}/q$. With three or more shares, even the first two shares are independent and uniform. Their independent rounding errors can add up across a rounding boundary with constant probability, even when $e=0$~\cite{C:DHRW16}. This failure of noninteractive rounding accounts for the $\poly(\secparam,d,\PartyCount)$ multiplicative overhead in output reconstruction.

We instead have each party publish a share so that anyone can sum the shares and round the result. Before publishing these shares, we must hide both the correlations due to key reuse and the dependence of $e$ on the secrets. Since we reuse the authentication keys, we do not obtain a fresh uniform sharing in each evaluation. During the reusable input round, each pair therefore privately exchanges a $\PRF$ seed. For every evaluation, the two parties apply the $\PRF$ to the evaluation context and add opposite masks to rerandomise the sharing without changing its sum. The sum still reveals $\gamma\cdot m+e$, so each party floods its share with noise of amplitude $\FloodWidth$ before broadcasting it. We require $2^{\secparam}\cdot\abs{e}<\FloodWidth$ to hide the error and $(\PartyCount+1)\cdot\FloodWidth+\abs{e}<\gamma/2$ to preserve the rounded value. Each party also derives its noise from a $\PRF$ on the evaluation context so that repeated evaluations give the same message. In our formal instantiation, we set $\gamma=q/2$, and rounding recovers $m=C(\mathbf{x}_0,\mathbf{x}_1,\dots,\mathbf{x}_{\PartyCount})$. Since each party publishes one element of $\ZZ_q$ per output bit, we pay a factor of $\log q$ in the output round compared with the rate-one output round of the $\iO$-based protocol of Agarwal et al.~\cite{EC:AJSW26}.

The input round stays short because the clients never encrypt their inputs bit by bit, which would multiply the length of each input by $\poly(\secparam)$, since a single $\MKFHE$ ciphertext already has $\poly(\secparam)$ bits. As in Agarwal et al.~\cite{EC:AJSW26}, we use standard hybrid encryption to obtain rate-one encodings. Each client $\Party_i$ samples a uniform key $k_i\in\bits^{\secparam}$ for a stream $\PRF$. It publishes $\mathbf{u}_i=\mathbf{x}_i\oplus(\PRF(k_i,b))_b$ in the clear together with $\MKFHE$ encryptions of the $\secparam$ bits of $k_i$. In the public compiler, we replace each client input wire $(i,b)$ by $\mathbf{u}_i[b]\oplus\PRF(k_i,b)$ and evaluate this expression homomorphically. If the stream $\PRF$ has depth $d_{\Lbl{str}}$, regenerating the pad and applying the final XOR adds $d_{\Lbl{str}}+1$ levels. For the compiled circuit, we bound the $\MKFHE$ noise for depth $d+d_{\Lbl{str}}+1$ and obtain an encoding of length $\abs{\mathbf{x}_i}+\secparam\cdot\poly(\secparam,d)$ for each client.

\paragraph{Why the Protocol Is Secure.} The simulator removes the dependence of the published messages on the secrets from the outside in. The adversary never sees the seed of a pair of honest parties, so once we replace these $\PRF$s by random functions, the honest messages are uniform subject only to their sum, which the output and the corrupted messages determine. This sum still contains $\gamma m+e$, and the error $e$ depends on the secrets. The floods hide it, because a uniform integer in $[-\FloodWidth,\FloodWidth)$ and its shift by $e$ are at statistical distance $\abs{e}/(2\FloodWidth)<2^{-\secparam}$. Only after this step can we simulate the tensor shares and the authentication keys, and then replace the clients' ciphertexts by encryptions of zero. The order matters because $\mathbf{s}_i$ is both the $\MKFHE$ secret and the terminal authentication key. The two flooding conditions also force $q/\abs{e}>2^{\secparam+2}(\PartyCount+1)$, a superpolynomial modulus-to-noise ratio, which is one reason why we assume $\LWE$ with a subexponential ratio.

We obtain an $(\PartyCount+1)$-party $\RSMS$ protocol in the authenticated private-channel model, with simulation security against static semi-honest corruptions under honestly generated keys. The total communication in the input round is $\sum_{i=1}^{\PartyCount}\abs{\mathbf{x}_i}+\poly(\secparam,d,\PartyCount,\log\abs{\mathbf{x}_0})$, and the public communication in the output round is $\abs{C(\mathbf{x}_0,\mathbf{x}_1,\dots,\mathbf{x}_{\PartyCount})}\cdot\poly(\secparam,d,\PartyCount)$.

\paragraph{A Circular-$\LWE$ Extension.} As in the work of Agarwal et al.~\cite{EC:AJSW26}, the circuit depth restricts the computations supported by the bounded construction and appears in its communication bound. First, the $\MKFHE$ noise grows with the depth $d$, so we must increase both the flooding margin and the modulus with $d$. Second, the levelled $\AHMAC$ uses a chain of keys $\mathbf{s}_0,\dots,\mathbf{s}_d$ with one encryption of $\mathbf{s}_\ell$ under $\mathbf{s}_{\ell-1}$ per level. We must therefore fix $d$ at setup, and the evaluation key grows with $d$. Following Agarwal et al.~\cite{EC:AJSW26}, we use circular $\LWE$ to remove both dependencies.

The levelled $\AHMAC$ needs a key transition at each AND gate because multiplying two tags introduces a quadratic term in the secret. For two wire bits $\beta_i$ and $\beta_j$ with tags $\mbf{\sigma}_i=\beta_i\cdot\mathbf{s}+\mathbf{k}_i$ and $\mbf{\sigma}_j=\beta_j\cdot\mathbf{s}+\mathbf{k}_j$, in the tensor product of the two tags the bit $\beta_i\cdot\beta_j$ multiplies the larger key $\mathbf{s}\otimes\mathbf{s}$. In the levelled scheme, we use the transition data to authenticate this bit under the next short key in the chain. We adapt the cyclic $\AHMAC$ of Agarwal et al.~\cite{EC:AJSW26} to return to the same short key $\mathbf{s}$, using each client's $\MKFHE$ block $\mathbf{s}_i$ as its key.

To return to $\mathbf{s}$ after each multiplication, each client samples a second short secret $\mathbf{u}$ and publishes transition data modulo $Q=\alpha\cdot q$ for a large public scale $\alpha$. The client publishes an $\LWE$-style encryption $\mathbf{t}$ of $-\alpha\cdot\mathbf{u}$ under $\mathbf{s}$ and an encryption $\mathbf{b}$ of $\alpha\cdot\mathbf{s}$ under $\mathbf{s}\otimes\mathbf{u}$. It also publishes two $\LWE$ matrices, one under $\mathbf{u}$ and one under $\mathbf{s}$, to cancel the cross terms. At an AND gate, we use $\mathbf{t}$ to convert the tag of $\beta_j$ into a tag under $\mathbf{u}$. We tensor this tag with the tag of $\beta_i$ and cancel the cross terms with the two matrices. The encryption $\mathbf{b}$ then converts the resulting tag of $\beta_i\cdot\beta_j$ under $\mathbf{s}\otimes\mathbf{u}$ into one under $\alpha\cdot\mathbf{s}$. Rounding from $\ZZ_Q$ to $\ZZ_q$ divides out $\alpha$ and removes the small error. With pseudorandom shifts derived from the pair's seed, all these roundings are exact except with negligible probability. Since we authenticate every wire under the same $\mathbf{s}$, we can reuse one transition record at every depth.

To keep the $\MKFHE$ noise independent of the circuit depth, we use Gentry's bootstrapping~\cite{STOC:Gentry09} after each gate. Each client $\Party_i$ also broadcasts native $\MKFHE$ encryptions of the bits of its secret block $\mathbf{s}_i$ under its own key. After all public keys are fixed, we publicly expand each ciphertext so that it encrypts the same bit under the joint key, and concatenate the expanded ciphertexts in joint-secret order. Notice that the resulting matrix is a circular $\GSW$~\cite{C:GenSahWat13} encryption of the complete joint secret, which can be used to refresh the evaluated ciphertexts. By homomorphically decrypting after each gate, we reset the noise to a bound fixed at setup and can choose the modulus independently of $d$. The depth of the representation circuit still grows with $C$, but no bound on it is fixed at setup, and the cyclic $\AHMAC$ authenticates it at any depth. As a result, neither the input nor the output communication depends on the depth $d$.

Our assumption concerns the public bundle of each client, which consists of its public key, its self-encryptions and its transition data, all derived from the same secret $\mathbf{s}$. We assume that this bundle is indistinguishable from a fresh public key published with encryptions of zero and uniform transition data, and that native encryption remains secure given the real bundle. Without the self-encryptions and the two terms involving $\alpha$, we can use plain $\LWE$ in two hybrids as in Agarwal et al.~\cite{EC:AJSW26}. We can recompute the contribution of $\mathbf{s}\otimes\mathbf{u}$ to $\mathbf{b}$ from $\mathbf{s}$ and the matrix under $\mathbf{u}$ by adding fresh flooding noise. A first application of $\LWE$ with secret $\mathbf{u}$ replaces this matrix by a uniform one, and a second application with secret $\mathbf{s}$ then replaces the remaining samples, including $\mathbf{b}$ and $\mathbf{t}$, by uniform samples.

The two scaled messages form a cycle because $\mathbf{t}$ encrypts a multiple of $\mathbf{u}$ under $\mathbf{s}$ while $\mathbf{b}$ encrypts a multiple of $\mathbf{s}$ under $\mathbf{s}\otimes\mathbf{u}$. Like the self-encryptions used in bootstrapping, both ciphertexts encrypt messages that depend on the secret keys. We leave open whether our assumption reduces to plain $\LWE$ or standard circular $\LWE$. Semantic security does not imply circular security in general~\cite{EC:GoyKopWat17}, but the designers of the known counterexamples deliberately make their schemes fail circular security. We know of no attack on the circular security of the natural lattice schemes used in bootstrapping. Our extension therefore follows the template of Gentry's bootstrapping~\cite{STOC:Gentry09} and of the unbounded-depth attribute-based encryption of Hsieh, Lin, and Luo~\cite{FOCS:HsiLinLuo23}, where plain $\LWE$ supports bounded depth and a circular variant removes the bound.

\paragraph{Organisation.} In \cref{sec:preliminaries}, we fix our notation and the lattice tools, define reusable multiparty $\SMS$, and state the definitions and guarantees of the components used in both constructions. We present the bounded-depth protocol and its complete analysis in \cref{sec:construction}. After that, we define our variant of circular $\LWE$ in \cref{sec:circular-lwe-tools} and derive from it cyclic authentication and bootstrapped multi-key encryption, and in \cref{sec:arbitrary-depth}, we use these tools to build the depth-unbounded extension and prove its guarantees.

\endgroup

%% file: sections/preliminaries.tex
\section{Preliminaries}\label{sec:preliminaries}

Both constructions combine lattice-based components whose guarantees we state in one common notation, so we fix that notation and the learning-with-errors assumption before we define reusable multiparty $\SMS$ and the components themselves.

\subsection{Notation and Probability}\label{subsec:notation}

\parhead{Notation}
We write $\lambda$ for the security parameter and $\familyparam$ for the circuit-family parameter. Security is measured against $\lambda$, while $\familyparam$ fixes the computation shape. A parameter family is admissible when $\familyparam=\familyparam(\lambda)$ is polynomially bounded, and every asymptotic statement below quantifies over all such families.

The dimensions $\ServerDim,\PartyCount,\ShortDim,\OutputDim,\SecretDim$ denote the server-input length, number of clients, client-input length, output length, and lattice secret-block dimension, respectively. Each is polynomially bounded in $\familyparam$ and hence in $\lambda$. We use $p$ for the standalone $\AHMAC$ tag modulus and $q$ for the common modulus of the $\MKFHE$, specialised $\AHMAC$, and tensor-sharing output.

We write $\negl(\lambda)$ for a negligible function of $\lambda$ and use sans-serif symbols such as $\sfq$ for generic polynomials, while the italic symbol $q$ always denotes a modulus. An event occurs with overwhelming probability when its failure probability is negligible. For a positive integer $r$, we abbreviate $[r]=\{1,\dots,r\}$. Distributional comparisons appear in brace form, and $\Hyb$ and $\ExpValue$ denote hybrids and experiments. Generic keys carry the symbol $\sfk$, while typed keys keep their usual names $\pk$, $\sk$, $\ek$, $\td$, and the $\OTE$ public key $\OteKey$.

We use lowercase boldface letters for column vectors and uppercase boldface letters for matrices, so $\mathbf{x}[i]$ is an entry of $\mathbf{x}$. Similarly, $\mathbf{M}[i,j]$ and $\mathbf{M}[:,j]$ select an entry and a column of $\mathbf{M}$. We write $\mathbf{M}^{\top}$ for the transpose, and $\vecop(\mathbf{M})$ concatenates the columns of $\mathbf{M}$ from left to right. The symbols $\mathbf{I}_r$, $\mathbf{0}_r$, $\mathbf{0}_{r\times s}$, and $\mathbf{1}_r^{\top}$ denote the identity matrix, zero vector, zero matrix, and all-one row vector of the dimensions indicated by their subscripts.

A residue in $\ZZ_q$ carries no intrinsic magnitude, so we fix a canonical integer representative before applying absolute values or norms. This convention makes every later error bound an inequality over the integers.

\begin{definition}[Centred Lift]\label{def:centered-lift}
	For every integer $q\geq2$, the centred-lift function $\CenterLift{q}{\cdot}\colon\ZZ_q\to\ZZ\cap(-q/2,q/2]$ maps each $t\in\ZZ_q$ to the unique integer satisfying $\CenterLift{q}{t}\equiv t\PMod{q}$ and $-q/2<\CenterLift{q}{t}\leq q/2$. When the argument is an integer, we first reduce it modulo $q$. We extend $\CenterLift{q}{\cdot}$ componentwise to vectors and matrices over $\ZZ_q$.
\end{definition}

\parhead{Norms and Products}
For a vector $\mathbf{x}$, we write $\norm{\mathbf{x}}_{\infty}=\max_i\abs{\mathbf{x}[i]}$, and we extend the notation to a matrix $\mathbf{M}$ columnwise, so that $\norm{\mathbf{M}}_{\infty}$ is the largest infinity norm of any column of $\mathbf{M}$, which coincides with the largest absolute entry of $\mathbf{M}$. Tensor products drive both the initialisation step and the authentication invariant. Given $\mathbf{A}=\paren{a_{i,j}}_{i\in[r],j\in[s]}\in R^{r\times s}$ and a matrix $\mathbf{B}$ over the same ring $R$, their Kronecker product $\mathbf{A}\otimes\mathbf{B}$ is
\[
	\mathbf{A} \otimes \mathbf{B}
	\cqq
	\begin{bmatrix}
		a_{1,1}\cdot\mathbf{B} & \dots  & a_{1,s}\cdot\mathbf{B} \\
		\vdots                 & \ddots & \vdots                 \\
		a_{r,1}\cdot\mathbf{B} & \dots  & a_{r,s}\cdot\mathbf{B}
	\end{bmatrix}.
\]
Each entry $a_{i,j}$ of $\mathbf{A}$ is thus replaced by the block $a_{i,j}\cdot\mathbf{B}$, so the row index of $\mathbf{A}\otimes\mathbf{B}$ splits into an outer index from $\mathbf{A}$ and an inner index from $\mathbf{B}$.

The two tensor factors enter the construction in one order and the analysis in the other, so we use the standard commutation identity. For every pair of compatible matrices $\mathbf{A}\in\ZZ_q^{n_1\times m_1}$ and $\mathbf{B}\in\ZZ_q^{n_2\times m_2}$, there are permutation matrices $\mathbf{P}_{n_1,n_2}$ and $\mathbf{P}_{m_1,m_2}$, depending only on the four dimensions, such that
\[
	\mathbf{B}\otimes\mathbf{A}
	=
	\mathbf{P}_{n_1,n_2}
	\cdot\paren{\mathbf{A}\otimes\mathbf{B}}
	\cdot
	\mathbf{P}_{m_1,m_2}^{\top}.
\]
The row permutation exchanges the pair of row indices and the column permutation the pair of column indices, so only the position of an entry changes.

\parhead{Distributions}
For distributions $\Distribution_0$ and $\Distribution_1$ over a finite or countable domain $\Omega$, their statistical distance is $\StatDistValue(\Distribution_0,\Distribution_1)\cqq\frac{1}{2}\sum_{\omega\in\Omega}\abs{\Distribution_0(\omega)-\Distribution_1(\omega)}$. For ensembles indexed by $\lambda$, the relations $\sindist$ and $\cindist$ denote statistical and computational indistinguishability. We write $\omega\sample\Distribution_0$ when $\omega$ follows $\Distribution_0$, and $\omega\sample\Omega$ when $\omega$ is uniform on the finite set $\Omega$.

Given an integer-valued ensemble $\chi=\chi(\lambda)$ and a bound $\delta=\delta(\lambda)$, we call $\chi$ $\delta$-bounded when $\Prob[\abs{x}\leq\delta(\lambda)\ConditionalBar x\sample\chi(\lambda)]=1$ for every $\lambda$. All lattice components draw noise from a low-norm distribution $\chi(\unary{\lambda})$ over $\ZZ$. For a vector sample $\mathbf{v}\sample\chi(\unary{\lambda})$, every entry is drawn independently from this distribution.

\parhead{Discrete Gaussians}
For $\rho>0$, we write $\DGauss{\rho}$ for the discrete Gaussian over $\ZZ$ with width parameter $\rho$. Our error analysis uses hard magnitude bounds, and the standard tail estimate~\cite{EC:MicPei12} implies
\begin{align*}
	\Prob[\abs{x}>\sqrt{\lambda}\cdot\rho\ConditionalBar x\sample\DGauss{\rho}]
	 & \leq 2^{-\lambda}.
\end{align*}
Drawing polynomially many scalar entries from $\DGauss{\rho}$ and applying a union bound therefore places all of them in $\left[-\sqrt{\lambda}\cdot\rho,\sqrt{\lambda}\cdot\rho\right]$ except with negligible probability, and every later appeal to a truncated Gaussian error distribution uses this step.

Rerandomising the additive output sharing calls for a smudging step based on the exact statistical distance between a bounded uniform interval and its translate, the same bound used in spooky encryption~\cite{C:DHRW16}.

\begin{lemmaE}[Bounded Uniform Shift]\label{lem:bounded-shift}
	Let $B$ be a positive integer, let $U_B$ be uniform over $[-B,B)\cap\ZZ$, and let $e\in\ZZ$ satisfy $\abs{e}\leq2B$. Then $\StatDistValue(U_B,U_B+e)=\abs{e}/(2B)$. The same expression is an upper bound after any deterministic map, including reduction modulo an integer.
\end{lemmaE}

\begin{deferproof}{lem:bounded-shift}
	We compare two uniform distributions on intervals of the same length, whose statistical distance is the fraction of points that lie in only one of the two supports. Deterministic postprocessing cannot increase that distance.

	Let $I=[-B,B)\cap\ZZ$, so that $|I|=2B$ and the two mass functions equal $1/(2B)$ on $I$ and $I+e$, respectively, and vanish elsewhere. Since $|e|\leq2B$, the intersection has size $|I\cap(I+e)|=2B-|e|$. Therefore,
	\begin{align*}
		\StatDistValue(U_B,U_B+e)
		 & =\frac12\sum_{z\in\ZZ}\left|\Pr[U_B=z]-\Pr[U_B+e=z]\right| \\
		 & =1-\frac{|I\cap(I+e)|}{2B}
		=\frac{|e|}{2B}.
	\end{align*}
	For a deterministic map $f$, every event in the range of $f$ pulls back to an event in its domain. Taking the maximum probability gap over range events can therefore only decrease the maximum, which proves $\StatDistValue(f(U_B),f(U_B+e))\leq |e|/(2B)$.
\end{deferproof}

In several proofs, we replace polynomially many instances of the same primitive, one instance at a time. We bound the security loss once for a reduction that guesses which instance to replace. When there is no instance to replace, the two endpoints coincide and the gap is zero, so we apply the lemma only for $k\geq1$.

\begin{lemmaE}[Hybrid Argument]\label{lem:hybrid-argument}
	Let $k=k(\lambda)\geq1$ be polynomially bounded, let $\Distribution_0,\dots,\Distribution_k$ be distributions, and consider a game with two branches $b\in\bits$. Suppose that a $\PPT$ algorithm $\mathcal{R}$, on input $u\in[k]$ and with access to branch $b$ of the game, outputs a sample of $\Distribution_{u-1}$ if $b=0$ and of $\Distribution_u$ if $b=1$. For a distinguisher $\advB$, let $\mathcal{R}_{\advB}$ sample $u\sample[k]$, run $\mathcal{R}(u)$ and return $\advB$'s output on the sample, and let $\mathcal{R}_{\advB}^{(b)}$ denote its run in branch $b$. Then
	\[
		\abs{\Prob[\advB(\Distribution_0)=1]-\Prob[\advB(\Distribution_k)=1]}
		=k\cdot\abs{\Prob[\mathcal{R}_{\advB}^{(0)}=1]-\Prob[\mathcal{R}_{\advB}^{(1)}=1]}.
	\]
\end{lemmaE}

\begin{deferproof}{lem:hybrid-argument}
	If we write $p_u=\Prob[\advB(\Distribution_u)=1]$, then for fixed $u$ the algorithm $\mathcal{R}_{\advB}$ returns one with probability $p_{u-1}$ in branch zero and with probability $p_u$ in branch one. We average over $u$ to obtain the telescoping sum
	\[
		\Prob[\mathcal{R}_{\advB}^{(0)}=1]-\Prob[\mathcal{R}_{\advB}^{(1)}=1]
		=\frac1k\sum_{u=1}^{k}(p_{u-1}-p_u)
		=\frac{p_0-p_k}{k}.
	\]
\end{deferproof}

If $\advB$ is $\PPT$, then so is $\mathcal{R}_{\advB}$, and the reduction's advantage $\epsilon$ in the game bounds the gap between $\Distribution_0$ and $\Distribution_k$ by $k\cdot\epsilon$. In each application, we specify $k$, the game, and the instance that $\mathcal{R}(u)$ takes from the game. The reduction itself samples all the remaining values.

\subsection{Lattice Tools and \texorpdfstring{$\LWE$}{LWE}}\label{subsec:lattice-tools}

\parhead{Gadget Notation}
For an integer $q\geq2$, the gadget row vector~\cite{EC:MicPei12} is $\mathbf{g}^{\top}\cqq\tuple{1,2,\dots,2^{\ceil{\log q}-1}}$, and $\bfG^{-1}$ denotes bit decomposition applied to a matrix $\mathbf{M}\in\ZZ_q^{r\times s}$, where each output column stacks the bit decompositions of the entries of the matching input column. These two objects are inverse to one another, in that $\paren{\mathbf{I}_r\otimes\mathbf{g}^{\top}}\cdot\bfG^{-1}(\mathbf{M})\equiv\mathbf{M}\PMod{q}$, so a low-norm preimage recombines into the original matrix under a fixed public linear map. For the $\MKFHE$ width $h$, we pad $\mathbf{I}_{\SecretDim}\otimes\mathbf{g}^{\top}$ with zero columns to width $h$ and let $\mathbf{G}_{\PartyCount}\in\ZZ_q^{\PartyCount\SecretDim\times\PartyCount h}$ be the block diagonal of $\PartyCount$ copies. When $\bfG^{-1}$ is used with $\mathbf{G}_{\PartyCount}$, we append zero coordinates to each owner block of the ordinary bit decomposition until that block has length $h$; hence $\mathbf{G}_{\PartyCount}\bfG^{-1}(\mathbf{u})=\mathbf{u}$, and padding does not change the Hamming weight. We abbreviate $\Bits(\mathbf{M})\cqq\vecop\paren{\bfG^{-1}(\mathbf{M})}$ when we need the decomposition as a single column.

\parhead{Rounding}
We fix integers $p,q\in\NN$ with $q\geq p$, and rounding from $\ZZ_q$ to $\ZZ_p$ converts an approximate linear relation into an exact one. The centred lift of \cref{def:centered-lift} defines the rounding map by
\begin{align*}
	\Round{q}{p}\colon\ZZ_q\to\ZZ_p,
	\quad &
	\Round{q}{p}(t)
	\cqq
	\floor{\frac{p}{q}\cdot\CenterLift{q}{t}+\frac{1}{2}}
	\PMod{p}.
\end{align*}
The floor together with the additive $1/2$ makes each rounding cell half-open, with its left boundary included and its right boundary excluded. Any integer lift serves equally well, since replacing the centred lift by another changes it by some multiple $j\cdot q$, which shifts the argument of the floor by $j\cdot p$ and disappears upon reduction modulo $p$. We apply $\Round{q}{p}$ componentwise to vectors and matrices without further comment. Dodis, Halevi, Rothblum, and Wichs~\cite{C:DHRW16} first used the local share-rounding argument to control perturbations in the spooky-encryption setting; Boyle, Kohl, and Scholl~\cite{EC:BoyKohSch19} separated the lattice formulation we use.

\begin{lemmaE}[Local Rounding]\label{lem:local-rounding}
	There exists a universal constant $\LocalRoundConsT>0$ such that, for every pair $p,q\in\NN$ with $q>p$ and every $e\in\ZZ$, we have
	\begin{align*}
		\Prob[
			\Round{q}{p}(t)=\Round{q}{p}(t+e)
			\ConditionalBar
			t\sample\ZZ_q
		]
		 & \geq
		1-\min\Set{
			      1,
			      \frac{\LocalRoundConsT\cdot p\cdot\abs{e}}{q}
		      },
	\end{align*}
	where we add $e$ to $t$ in $\ZZ_q$.
\end{lemmaE}

\begin{deferproof}{lem:local-rounding}
	For each of the $p$ rounding boundaries on the circle $\ZZ_q$, we count the starting residues from which a displacement by $e$ crosses that boundary, and there are at most $2|e|$ of them. Dividing the total count by $q$ gives the claim.

	Extend the rounding map periodically to the integers by
	\[
		R(z)=\floor{\frac{p}{q}z+\frac12}\PMod p.
	\]
	The identity $R(z+q)=R(z)$ shows that this extension agrees with $\Round{q}{p}$ on every residue, independently of the chosen lift. If $e=0$, the two rounded values agree surely. Suppose that $|e|\geq1$. Replacing $e$ by $-e$ only reverses the comparison, so it suffices to count failures for $e>0$.

	As $z$ runs once around $\ZZ_q$, the integer before reduction modulo $p$ changes only when the interval from $z$ to $z+e$ contains a point of the form $q(k+1/2)/p$. There are $p$ such boundary classes modulo $q$. For each boundary, at most $e+1\leq2e$ integer starting points can place the boundary in that interval. A union bound therefore gives at most $2pe$ failing residues. Since $t$ is uniform in $\ZZ_q$,
	\[
		\Pr[\Round{q}{p}(t)\neq\Round{q}{p}(t+e)]
		\leq\min\Set{1,\frac{2p|e|}{q}}.
	\]
	Thus, the statement holds with the universal choice $\LocalRoundConsT=2$.
\end{deferproof}

The bound says that a uniformly random point of $\ZZ_q$ is unlikely to sit within distance $\abs{e}$ of a cell boundary, so an arbitrary perturbation of size $\abs{e}$ almost never changes the rounded value, as required when the perturbation is an unpredictable lattice error. Beyond this probabilistic guarantee, the composition needs a deterministic identity, valid for every input, governing offsets that are exact multiples of the scaling factor.

\begin{lemmaE}[Scaled Rounding]\label{lem:exact-scaled-rounding}
	Let $Q=\RoundsCalE\cdot p$ for positive integers $\RoundsCalE$ and $p$. For every $t\in\ZZ_Q$ and every $z\in\ZZ$, we have $\Round{Q}{p}(t+\RoundsCalE\cdot z)=\Round{Q}{p}(t)+z$ in $\ZZ_p$. Moreover, if $U_Q$ is uniform over $\ZZ_Q$, then $\Round{Q}{p}(U_Q)$ is uniform over $\ZZ_p$.
\end{lemmaE}

\begin{deferproof}{lem:exact-scaled-rounding}
	Since the scale $\RoundsCalE=Q/p$ aligns every rounding cell with the additive offset, we can prove the translation identity on integer lifts. We then show uniformity by counting the cells, which all have the same size.

	For an integer lift $a$ of $t$, periodicity modulo $p$ permits us to compute with $a$ in place of the centred lift. We then have
	\begin{align*}
		\Round{Q}{p}(t+\RoundsCalE z)
		 & =\floor{\frac{p}{Q}(a+\RoundsCalE z)+\frac12}\PMod p \\
		 & =\floor{\frac{p}{Q}a+z+\frac12}\PMod p               \\
		 & =\Round{Q}{p}(t)+z\PMod p,
	\end{align*}
	where the last equality uses $z\in\ZZ$. Finally, each value in $\ZZ_p$ has exactly $\RoundsCalE$ preimages under $\Round{Q}{p}$ because $Q=\RoundsCalE p$ and the half-open rounding cells partition $\ZZ_Q$ into $p$ sets of that size. Hence, rounding a uniform element of $\ZZ_Q$ produces a uniform element of $\ZZ_p$.
\end{deferproof}

The two rounding statements play complementary roles, since local rounding absorbs a small unpredictable error into the rounding cell, whereas scaled rounding carries a prescribed modular offset untouched across a conversion between compatible moduli.

\parhead{Learning With Errors}
We use the matrix form of decisional learning with errors, with an explicit sample count~\cite{STOC:Regev05}. Let $\SecretDim=\SecretDim(\lambda)$ and $r=r(\lambda)$ be positive integers, let $q=q(\lambda)\geq2$ be a modulus, and let $\chi=\chi(\lambda)$ be an efficiently samplable low-norm distribution over $\ZZ$.

\begin{definition}[Learning with Errors]\label{def:lwe}
	We say that the $(\chi,\SecretDim,r,q)$-$\LWE$ problem is hard if
	\[
		\left\{
		(\mathbf{A},\mathbf{A}\cdot\mathbf{s}+\mathbf{e})
		\ConditionalBar
		\begin{array}{l}
			\mathbf{A}\sample\ZZ_q^{r\times\SecretDim}, \\
			\mathbf{s}\sample\ZZ_q^{\SecretDim},        \\
			\mathbf{e}\sample\chi^r
		\end{array}
		\right\}
		\cindist
		\left\{
		(\mathbf{A},\mathbf{u})
		\ConditionalBar
		\begin{array}{l}
			\mathbf{A}\sample\ZZ_q^{r\times\SecretDim}, \\
			\mathbf{u}\sample\ZZ_q^r
		\end{array}
		\right\}.
	\]
	We refer to this assumption as plain $\LWE$ when the secret is uniform over $\ZZ_q^{\SecretDim}$, the only regime our main construction needs. When $\chi$ is supported on integers of magnitude at most $B_\chi$, the quantity $q/B_\chi$ is the modulus-to-noise ratio, and for a discrete Gaussian of width $\rho$ we use $q/\rho$ instead.
\end{definition}

\subsection{Reusable Multiparty \texorpdfstring{$\SMS$}{SMS}}
\label{subsec:reusable-multiparty-sms}

We adapt the reusable $\SMS$ of Abram, Malavolta, and Roy and of Agarwal et al.~\cite{STOC:AbrMalRoy25,EC:AJSW26} to many clients. In a reusable multiparty $\SMS$ ($\RSMS$), the server $\Party_{0}$ holds a long input $\mathbf{x}_{0}\in\bits^{\ServerDim}$, and each client $\Party_{i}$ with $i\in[\PartyCount]$ holds a short input $\mathbf{x}_{i}\in\bits^{\ShortDim}$. We collect the client inputs as columns of $\mathbf{X}=(\mathbf{x}_1,\dots,\mathbf{x}_{\PartyCount})\in\bits^{\ShortDim\times\PartyCount}$.

\begin{definition}[Reusable Multiparty $\SMS$]
	\label{def:reusable-multiparty-sms}
	The circuit-family parameter $\familyparam\in\NN$ fixes dimensions $\ServerDim=\ServerDim(\familyparam)$, $\ShortDim=\ShortDim(\familyparam)$, $\PartyCount=\PartyCount(\familyparam)$, and $\OutputDim=\OutputDim(\familyparam)$ and depth bound $d=d(\familyparam)$. We require $\ServerDim,\ShortDim,\PartyCount,\OutputDim,d\geq1$ with all five functions polynomially bounded in $\familyparam$, and we require security for every admissible polynomial $\familyparam=\familyparam(\lambda)$. Let $\mathcal{C}=\{\mathcal{C}_{\familyparam}\}_{\familyparam\in\NN}$ be a Boolean circuit family over a fixed finite basis with fan-in at most two. Each $C\in\mathcal{C}_{\familyparam}$ has depth at most $d(\familyparam)$ and type
	\[
		C\colon\bits^{\ServerDim(\familyparam)}\times\bits^{\ShortDim(\familyparam)\times\PartyCount(\familyparam)}\rightarrow\bits^{\OutputDim(\familyparam)}.
	\]
	A reusable multiparty $\SMS$ scheme for $\mathcal{C}$ consists of four $\PPT$ algorithms
	\[
		\SMS\cqq(\RsmsSetup,\RsmsEncode,\RsmsEval,\RSMSReconstruct).
	\]
	They have the following syntax.
	\begin{itemize}
		\item $\crs\sample\RsmsSetup(\unary{\secparam},\unary{\familyparam})$. We sample a common reference string that fixes $\ServerDim$, $\ShortDim$, $\PartyCount$, $\OutputDim$, $d$, and a power-of-two reconstruction modulus $q\geq4$.
		\item $(\ek_i,\PreState{i},\mbf{m}_{i,>})\sample\RsmsEncode(\crs,i,\mathbf{x}_{i})$, where $\mbf{m}_{i,>}=(\ChannelMessage{i}{j})_{j>i}$. During the reusable input round, we publish $\ek_i$, retain $\PreState{i}$, and send $\ChannelMessage{i}{j}$ over an ideal authenticated private channel to $\Party_j$ for every $j>i$. We require $\mathbf{x}_{0}\in\bits^{\ServerDim(\familyparam)}$ and $\mathbf{x}_{i}\in\bits^{\ShortDim(\familyparam)}$ for every $i\in[\PartyCount]$. These channels carry one input-independent seed per pair. After simultaneous delivery, we set $\LocalState{i}\gets(\PreState{i},(\ChannelMessage{j}{i})_{j<i})$.
		\item $\SmsMessage{i}\gets\RsmsEval(\crs,(\ek_j)_{j=0}^{\PartyCount},C,i,\LocalState{i})$. For $C\in\mathcal{C}_{\familyparam}$, we compute $\SmsMessage{i}\in\ZZ_q^{\OutputDim}$.
		\item $\mathbf{y}\gets\RSMSReconstruct(\crs,(\SmsMessage{i})_{i=0}^{\PartyCount})$. We sum over $\ZZ_q$ and round componentwise with $\Round{q}{2}$ to obtain $\mathbf{y}=\Round{q}{2}(\sum_{i=0}^{\PartyCount}\SmsMessage{i})\in\bits^{\OutputDim}$.
	\end{itemize}

	We count simultaneous encoding as round one and each circuit evaluation as one simultaneous public round.

	\Needspace{12\baselineskip}
	\subparhead{Correctness} For polynomially bounded $s=s(\lambda)$ and $t=t(\lambda)$, we require a negligible function $\negl$ such that the condition below holds for every admissible $\familyparam=\familyparam(\lambda)$, every server input $\mathbf{x}_{0}\in\bits^{\ServerDim}$, all client inputs $(\mathbf{x}_{1},\dots,\mathbf{x}_{\PartyCount})\in(\bits^{\ShortDim})^{\PartyCount}$, and every circuit tuple $(C_1,\dots,C_t)\in\mathcal{C}_{\familyparam}^{t}$ with $\abs{C_j}\leq s(\lambda)$ for each $j\in[t]$. We write $\mathcal{I}=\{0,\dots,\PartyCount\}$, $\mathbf{X}=(\mathbf{x}_1,\dots,\mathbf{x}_{\PartyCount})$, $\mbf{\ek}=(\ek_i)_{i\in\mathcal{I}}$, and $\mbf{m}_{i,>}=(\ChannelMessage{i}{u})_{u>i}$. The condition is
	\begin{center}
		\adjustbox{max width=\linewidth}{$\displaystyle
				\Pr\left[
					\begin{array}{c}
						\exists j\in[t]\colon \\
						\ReconOut{j}\neq\mathbf{y}_j
					\end{array}
					\ \middle|\
					\begin{array}{l}
						\crs\sample\RsmsSetup(\unary{\lambda},\unary{\familyparam}),                  \\
						\forall i\in\mathcal{I}\colon
						(\ek_i,\PreState{i},\mbf{m}_{i,>})\sample\RsmsEncode(\crs,i,\mathbf{x}_{i}),  \\
						\forall i\in\mathcal{I}\colon
						\LocalState{i}\gets(\PreState{i},(\ChannelMessage{u}{i})_{u<i}),              \\
						\forall(i,j)\in\mathcal{I}\times[t]\colon
						\SmsMessage{i,j}\gets\RsmsEval(\crs,\mbf{\ek},C_j,i,\LocalState{i}),          \\
						\forall j\in[t]\colon
						\ReconOut{j}\gets\RSMSReconstruct(\crs,(\SmsMessage{i,j})_{i\in\mathcal{I}}), \\
						\forall j\in[t]\colon \mathbf{y}_j\gets C_j(\mathbf{x}_{0},\mathbf{X})
					\end{array}
					\right]
				\leq\negl(\lambda).
			$}
	\end{center}
	We reuse setup and encodings across all evaluations in the event $\exists j\in[t]$.

	\subparhead{Input-Hiding Security} For $\beta\in\bits$, we give the adversary only the public challenge encoding in experiment $\RsmsExp{\beta}{\advA}(\lambda)$ of~\cref{fig:sms-input-hiding-experiment}.

	\begin{figure}[!htb]
		\centering\small\codelinesresetlinenr%
		\begin{adjustbox}{max width=0.9\linewidth}
			\begin{minipage}{0.75\linewidth}
				\begin{hybridbox}
					\pctitle{\textsc{Experiment} $\RsmsExp{\beta}{\advA}(\lambda)$}
					\begin{codelines}
						\item $(\unary{\familyparam},i,\state)\gets\advA_1(\unary{\lambda})$
						\item $\crs\sample\RsmsSetup(\unary{\lambda},\unary{\familyparam})$
						\item \pcif $i\notin\{0,\dots,\PartyCount\}$
						\item \quad \pcreturn $0$
						\item $(\mathbf{x}^{0},\mathbf{x}^{1},\state)\gets\advA_2(\state,\crs)$
						\item \pcif $i=0 \land (\mathbf{x}^{0},\mathbf{x}^{1})\notin(\bits^{\ServerDim})^2$
						\item \quad \pcreturn $0$
						\item \pcif $i\in[\PartyCount] \land (\mathbf{x}^{0},\mathbf{x}^{1})\notin(\bits^{\ShortDim})^2$
						\item \quad \pcreturn $0$
						\item $(\ek_i,\PreState{i},(\ChannelMessage{i}{j})_{j>i})\sample\RsmsEncode(\crs,i,\mathbf{x}^{\beta})$
						\item $b'\gets\advA_3(\state,\ek_i)$
						\item \pcreturn $b'$
					\end{codelines}
				\end{hybridbox}
			\end{minipage}
		\end{adjustbox}
		\caption{Input hiding for reusable multiparty $\SMS$.}
		\label{fig:sms-input-hiding-experiment}
	\end{figure}

	The adversary fixes $\unary{\familyparam}$ and $i$ before seeing $\crs$ and chooses $(\mathbf{x}^{0},\mathbf{x}^{1})$ afterwards. For marginal input hiding, we require for each $\PPT$ adversary $\advA$ a negligible $\negl$ such that
	\begin{align*}
		\abs{\Pr\left[\RsmsExp{0}{\advA}(\lambda)=1\right]-\Pr\left[\RsmsExp{1}{\advA}(\lambda)=1\right]} & \leq \negl(\lambda)
	\end{align*}
	for every $\lambda\in\NN$. For selective input hiding, we require this bound only for adversaries committing to $\unary{\familyparam}$ and $(\mathbf{x}^{0},\mathbf{x}^{1})$ before seeing $\crs$.

	\subparhead{Reusable Corruption Security} As Agarwal et al.~\cite{EC:AJSW26} do, we fix circuits before setup for authentication correctness, and we write $\mathcal{I}=\{0,\dots,\PartyCount\}$ for the set of party indices. For static semi-honest security, we require a single $\PPT$ simulator $\Sim$ that makes the ensembles below computationally indistinguishable for every admissible $\familyparam=\familyparam(\lambda)$, input tuple $\mathbf{x}=(\mathbf{x}_0,\dots,\mathbf{x}_{\PartyCount})$, static corruption set $\mathcal{T}\subseteq\mathcal{I}$, polynomial tuple $(C_r)_{r\in[t]}$ fixed before setup, and polynomial-length auxiliary string $z$. Party $i$ uses a polynomial number $\ell_i$ of random bits for encoding. We collect all private messages incident to corrupted parties in $\CorruptChannels_{\mathcal{T}}=(\ChannelMessage{i}{j})_{\{i,j\}\cap\mathcal{T}\neq\varnothing}$ and set $\mathbf{y}_r=C_r(\mathbf{x}_0,\mathbf{X})$ for every $r\in[t]$.
	\[
		\begin{array}{c}
			\left\{
			\tau_{\Lbl{real}}
			\ \middle|\
			\begin{array}{l}
				\crs\sample\RsmsSetup(\unary{\lambda},\unary{\familyparam}),                               \\
				\forall i\in\mathcal{I}\colon \rho_i\sample\bits^{\ell_i},                                 \\
				\forall i\in\mathcal{I}\colon
				                       (\PublicEncoding{i},\PreState{i},(\ChannelMessage{i}{j})_{j>i})
				\gets\RsmsEncode(\crs,i,\mathbf{x}_i;\rho_i),                                              \\
				\forall i\in\mathcal{I}\colon
				\LocalState{i}\gets(\PreState{i},(\ChannelMessage{j}{i})_{j<i}),                           \\
				\forall(i,r)\in\mathcal{I}\times[t]\colon
				\OutputMessage{i,r}\gets\RsmsEval(
				                        \crs,(\PublicEncoding{u})_{u\in\mathcal{I}},C_r,i,\LocalState{i}), \\
				\tau_{\Lbl{real}}\gets
				\left(
				\begin{array}{c}
				z,\crs,(\PublicEncoding{i})_{i\in\mathcal{I}},
				(\mathbf{x}_i,\rho_i,\LocalState{i})_{i\in\mathcal{T}},                                    \\
				\CorruptChannels_{\mathcal{T}},
				(\OutputMessage{i,r})_{(i,r)\in\mathcal{I}\times[t]}
				\end{array}
				\right)
			\end{array}
			\right\}_{\lambda\in\NN}
			\\[0.5em]
			\cindist
			\\[0.5em]
			\left\{
			\tau_{\Lbl{sim}}
			\ConditionalBar
			\tau_{\Lbl{sim}}\sample
			\Sim\left(
			    \unary{\lambda},\unary{\familyparam},\mathcal{T},
			    z,(\mathbf{x}_i)_{i\in\mathcal{T}},(C_r,\mathbf{y}_r)_{r\in[t]}
			\right)
			\right\}_{\lambda\in\NN}.
		\end{array}
	\]

	\subparhead{Succinctness}
	The scheme is input succinct when some polynomial $\sfq$ bounds every honestly generated common reference string, public encoding, and private-channel transcript as follows.
	\begin{align*}
		\abs{\crs}
		 & \leq \sfq(\lambda,d,\PartyCount,\log\ServerDim),          \\
		\abs{\ek_0}
		 & \leq \sfq(\lambda,d,\PartyCount,\log\ServerDim),          \\
		\abs{\ek_i}
		 & \leq \ShortDim+\sfq(\lambda,d,\PartyCount,\log\ServerDim)
		\quad\text{for every }i\in[\PartyCount],                     \\
		\sum_{0\leq i<j\leq\PartyCount}\abs{\ChannelMessage{i}{j}}
		 & \leq \binom{\PartyCount+1}{2}\cdot\lambda.
	\end{align*}
	We bound communication, including $\abs{\ek_i}$, but impose no succinctness requirement on private trapdoors or local computation. Each evaluation communicates $\PartyCount+1$ messages in $\ZZ_q^{\OutputDim}$.
\end{definition}

\begin{definition}[Unbounded-Depth Reusable Multiparty $\SMS$]
	\label{def:depth-unbounded-rsms}
	For depth-unbounded multiparty $\SMS$, we modify \cref{def:reusable-multiparty-sms} so that $\familyparam$ fixes $\ServerDim$, $\ShortDim$, $\PartyCount$, and $\OutputDim$ without bounding depth. We require correctness and reusable-corruption security for every polynomial tuple of polynomial-size circuits of the required type fixed independently of setup. Every local evaluation runs in time polynomial in the circuit size. Setup and encoding receive no circuit and no depth parameter, and they have the same joint distribution for all supported tuples.

	We require a universal polynomial $\sfq_{\Lbl{unb}}$ such that the reusable material satisfies
	\begin{align*}
		\abs{\crs},\abs{\ek_0}
		 & \leq\sfq_{\Lbl{unb}}(\lambda,\PartyCount,\log\ServerDim),          \\
		\abs{\ek_i}
		 & \leq\ShortDim+\sfq_{\Lbl{unb}}(\lambda,\PartyCount,\log\ServerDim)
		\quad\text{for every }i\in[\PartyCount],                                 \\
		\sum_{0\leq i<j\leq\PartyCount}\abs{\ChannelMessage{i}{j}}
		 & \leq\binom{\PartyCount+1}{2}\cdot\lambda.
	\end{align*}
	Otherwise, we retain the correctness, input-hiding and simulation requirements of~\cref{def:reusable-multiparty-sms}.
\end{definition}

\begin{remark}[Comparison With Agarwal et al.]\label{rem:rsms-vs-ajsw}
	In the reusable multiparty $\SMS$ of Agarwal et al.~\cite{EC:AJSW26}, the parties XOR their one-bit messages per output bit. We instead sum one element of $\ZZ_q$ per party and output bit and round with $\Round{q}{2}$. Flooding then hides the $\LWE$ decryption noise, at the price of a factor $\log q$ in the output round compared with the rate-one output round of their $\iO$-based protocol. Apart from reconstruction and private seeds, we retain their correctness, security, and succinctness requirements.
\end{remark}

\begin{remark}[Model]\label{rem:rsms-communication-model}
	We count each broadcast once and each private message once on its link. Each pair privately shares a $\lambda$-bit seed for output randomisation, totalling $\binom{\PartyCount+1}{2}\lambda$ bits. In the depth-unbounded construction, the server--client seeds also determine cyclic-authentication shifts. As the introduction explains, a non-interactive key exchange~\cite{PKC:GKRS20} can replace these channels. We fix circuits beforehand for $\AHMAC$ correctness, which requires independence from setup randomness. Malicious and adaptive security remain open. The former requires proofs of well-formed encodings succinct in the server input, and the latter requires equivocal encodings, which committing lattice ciphertexts preclude.
\end{remark}

\subsection{Cryptographic Components}\label{subsec:primitive-interfaces}

We give each setup algorithm the public dimensions, the owner bound, the applicable depth bound and the modulus. Our notation omits parameters fixed by the common reference string or family parameter. Thus, $\MkfheSetup(\unary{\lambda},\unary d)$ uses the fixed owner bound and prescribed modulus, while $\OteSetup(\unary{\lambda})$ uses the fixed tensor dimensions and common modulus.

\subsubsection{Pseudorandom Functions}

We use $\PRF$s with $\lambda$-bit keys for output masks, error flooding and the rate-one pad. Plain $\LWE$ gives the one-way functions for HILL and GGM~\cite{GolGolMic86,HILL99}.

\begin{definition}[Pseudorandom Functions]\label{def:prf}
	We fix $\Ol$. We require that $\Ol$ be polynomially bounded. Let $\mathcal D_{\lambda}$ be either $\bits^{\Il(\lambda)}$ for a polynomially bounded function $\Il$ or $\bits^{*}$. A pseudorandom-function family $\sfF\cqq(\PRFSetup,\PRFEval)$ with domain $\mathcal D_{\lambda}$ and range $\bits^{\Ol(\lambda)}$ consists of the following two algorithms.
	\begin{itemize}
		\item $\sfk\sample\PRFSetup(\unary{\lambda})$. We sample a key $\sfk\in\bits^{\lambda}$.
		\item $y\gets\PRFEval(\sfk,x)$. We deterministically evaluate the function indexed by $\sfk$ on $x\in\mathcal D_{\lambda}$ and output $y\in\bits^{\Ol(\lambda)}$.
	\end{itemize}
	For every $\PPT$ oracle algorithm $\advA$, define
	\begin{align*}
		\mathcal D_{\lambda,\advA}^{\Lbl{real}}
		 & \cqq
		\left\{
		\advA^{\PRFEval(\sfk,\cdot)}(\unary{\lambda})
		\ConditionalBar
		\sfk\sample\PRFSetup(\unary{\lambda})
		\right\}, \\
		\mathcal D_{\lambda,\advA}^{\Lbl{ideal}}
		 & \cqq
		\left\{
		\advA^{\sfR(\cdot)}(\unary{\lambda})
		\ConditionalBar
		\sfR\colon\mathcal D_{\lambda}\to\bits^{\Ol(\lambda)}
		\text{ is sampled lazily}
		\right\}.
	\end{align*}
	We require $\{\mathcal D_{\lambda,\advA}^{\Lbl{real}}\}_{\lambda\in\NN}\cindist\{\mathcal D_{\lambda,\advA}^{\Lbl{ideal}}\}_{\lambda\in\NN}$. When $\mathcal D_{\lambda}=\bits^{*}$, we call the family variable input length. A $\PPT$ oracle algorithm makes polynomially many queries of polynomial total length, so the experiment requires no setup-time upper bound on an individual query length.
\end{definition}

For variable-length inputs, we evaluate the GGM tree at $\funct{pf}(x)=1^{\abs{x}}0x$, where the length prefix makes the encoding prefix-free. For any $\PPT$ oracle algorithm, the GGM hybrid visits only polynomially many nodes. We then expand the terminal seed to the prescribed polynomial output length while retaining a $\lambda$-bit key~\cite{GolGolMic86,HILL99}.

The mask and flooding families have domain $\bits^{*}$ and, in the bounded-depth construction, output $\MaskOutputLength=\log_2q$ and $\FloodOutputLength=\log_2(2\FloodWidth)$ bits, respectively. We interpret these strings bijectively as elements of $\ZZ_q$ and $[-\FloodWidth,\FloodWidth)\cap\ZZ$. For the stream family, we set $\StreamInputLength=\max\{1,\lceil\log_2\ShortDim\rceil\}$, encode $b\in[\ShortDim]$ as the padded binary representation of $b-1$, and use one-bit outputs. The resulting vector $(\StreamPrfEval(\StreamKey,b))_{b\in[\ShortDim]}$ has a uniform Boolean implementation of depth $\StreamDepth=\poly(\lambda)$. We sample the three keys independently in the bounded construction. By contrast, in the unbounded construction, we use prefix-free domain tags to separate the mask and cyclic branches of one pairwise family.

\subsubsection{Multi-Key Levelled Fully Homomorphic Encryption}

We use multi-key encryption for each client input so that we can pair a public representation of each output with one fixed secret block per client for almost-linear decryption. Here we adapt the syntax from L\'opez-Alt, Tromer and Vaikuntanathan and from Mukherjee and Wichs~\cite{STOC:LopTroVai12,EC:MukWic16}.

\begin{definition}[Levelled $\MKFHE$]
	\label{def:multi-key-leveled-fhe}
	Let $\lambda$ be the security parameter, let $d=d(\lambda)$ be the depth bound, let $\PartyCount=\PartyCount(\lambda)\geq1$ be the number of client owners, and let $q=q(\lambda,d)$ be the decryption modulus. A multi-key, levelled fully homomorphic encryption scheme consists of the six algorithms listed below, together with the deterministic auxiliary maps $\MKFHESecretBlock$, $\MKFHERep$, and $\MKFHETrivial$.

	\parhead{Syntax}
	The algorithms have the following syntax.
	\begin{itemize}
		\item $\pp\sample\MkfheSetup(\unary{\lambda},\unary{d})$. We sample public parameters for the security parameter $\lambda$ and depth bound $d$.
		\item $(\sk,\pk)\sample\MkfheKeyGen(\pp)$. We sample a secret key $\sk$ and its public key $\pk$.
		\item $\ct\sample\MkfheEnc(\pk,\mu)$. We encrypt a bit $\mu\in\bits$ under $\pk$ and output a fresh ciphertext $\ct$.
		\item $\ct_{\Lbl{ex}}\gets\MkfheExpand((\pk_j)_{j\in[\PartyCount]},i,\ct)$. We deterministically expand a fresh ciphertext $\ct$ under $\pk_i$ relative to the complete ordered public-key tuple.
		\item $\ct_{\Lbl{ev}}\gets\MkfheEval(\pp,C,(\ct_i)_{i\in[\ell]})$. On an expanded ciphertext tuple, we deterministically evaluate a Boolean circuit $C\colon\bits^{\ell}\to\bits$ of depth at most $d$.
		\item $\mu\gets\MkfheDec(\pp,(\sk_j)_{j\in[\PartyCount]},\ct)$. We jointly decrypt $\ct$ with the complete secret-key tuple and output a bit $\mu$.
	\end{itemize}

	\parhead{Security Notions}
	We require the following properties.

	\subparhead{Semantic Security of Encryption}
	We fix a polynomial $d=d(\lambda)$ and a stateful $\PPT$ message sampler $\advA$, and we require
	\[
		\begin{array}{c}
			\left\{
			(\pp,\pk,\ct,\state)
			\ConditionalBar
			\begin{array}{l}
				\pp\sample\MkfheSetup(\unary{\lambda},\unary{d}),                         \\
				(\sk,\pk)\sample\MkfheKeyGen(\pp),                                        \\
				(\mu_0,\mu_1,\state)\gets\advA(\unary{\lambda},\pp,\pk),                  \\
				\text{if }(\mu_0,\mu_1)\notin\bits^2\text{, set }(\mu_0,\mu_1)\gets(0,0), \\
				\ct\sample\MkfheEnc(\pk,\mu_0)
			\end{array}
			\right\}
			\\[0.5em]
			\cindist
			\\[0.5em]
			\left\{
			(\pp,\pk,\ct,\state)
			\ConditionalBar
			\begin{array}{l}
				\pp\sample\MkfheSetup(\unary{\lambda},\unary{d}),                         \\
				(\sk,\pk)\sample\MkfheKeyGen(\pp),                                        \\
				(\mu_0,\mu_1,\state)\gets\advA(\unary{\lambda},\pp,\pk),                  \\
				\text{if }(\mu_0,\mu_1)\notin\bits^2\text{, set }(\mu_0,\mu_1)\gets(0,0), \\
				\ct\sample\MkfheEnc(\pk,\mu_1)
			\end{array}
			\right\}.
		\end{array}
	\]
	The sampler may retain polynomial auxiliary information correlated with its challenge pair. We build this freedom into the notion deliberately, since the rate-one wrapper below hands the public masked body to the distinguisher while a stream-key bit is swapped.

	\subparhead{Correctness}
	We fix a message vector $\mbf{\mu}=(\mu_i)_{i\in[\ell]}\in\bits^{\ell}$, an index sequence $(I_i)_{i\in[\ell]}\in[\PartyCount]^{\ell}$ specifying the owner of each message, and a Boolean circuit $C\colon\bits^{\ell}\to\bits$ of depth at most $d$. Abbreviate $\mbf{\sk}=(\sk_j)_{j\in[\PartyCount]}$, $\mbf{\pk}=(\pk_j)_{j\in[\PartyCount]}$, and $\mbf{\ct}_{\Lbl{ex}}=(\ct_{\Lbl{ex},i})_{i\in[\ell]}$. We require a negligible function $\epsilon_{\Lbl{mk}}$ for which
	\begin{center}
		\adjustbox{max width=\linewidth}{$\displaystyle
				\Pr\left[
					\begin{array}{c}
						\forall i\in[\ell]\colon\mu_{\Lbl{ex},i}=\mu_i, \\
						\mu_{\Lbl{ev}}=C(\mbf{\mu})
					\end{array}
					\ \middle|\
					\begin{array}{l}
						\pp\sample\MkfheSetup(\unary{\lambda},\unary{d}),                                              \\
						\forall j\in[\PartyCount]\colon (\sk_j,\pk_j)\sample\MkfheKeyGen(\pp),                         \\
						\forall i\in[\ell]\colon \ct_i\sample\MkfheEnc(\pk_{I_i},\mu_i),                               \\
						\forall i\in[\ell]\colon \ct_{\Lbl{ex},i}\gets\MkfheExpand(\mbf{\pk},I_i,\ct_i),            \\
						\ct_{\Lbl{ev}}\gets\MkfheEval(\pp,C,\mbf{\ct}_{\Lbl{ex}}),                               \\
						\forall i\in[\ell]\colon \mu_{\Lbl{ex},i}\gets\MkfheDec(\pp,\mbf{\sk},\ct_{\Lbl{ex},i}), \\
						\mu_{\Lbl{ev}}\gets\MkfheDec(\pp,\mbf{\sk},\ct_{\Lbl{ev}})
					\end{array}
					\right]
				\geq1-\epsilon_{\Lbl{mk}}(\lambda).
			$}
	\end{center}
	\subparhead{Compactness}
	For some polynomial $\sfq$, each of $\abs{\pp}$, $\abs{\pk_i}$, $\abs{\ct_i}$, and $\abs{\ct_{\Lbl{ev}}}$ is at most $\sfq(\lambda,d,\PartyCount,\log q)$. The bound omits any dependence on the size of $C$ or on the number $\ell$ of inputs, which keeps both reusable public material and each evaluation round short.

	\subparhead{Public-Coin Parameter Generation}
	Unless we say otherwise, $\MkfheSetup$ is public coin, meaning that it includes its randomness in its output, so that $\pp$ may be derived from a common random string and the simulator can reproduce it without a trapdoor.

	\subparhead{Almost-Linear Decryption}
	We finally require an additive form of decryption in which the keys, rather than the ciphertext, determine the joint secret. For every public parameter string $\pp$ and every secret-key tuple $(\sk_1,\dots,\sk_{\PartyCount})$ there is a joint secret vector $\JointSecret\in\ZZ_q^u$, depending on those keys and on no ciphertext, such that every decryptable $\ct$ admits a publicly computable representation $\mathbf{r}=\MKFHERep(\pp,\ct)\in\ZZ_q^u$ with $\MkfheDec(\pp,(\sk_1,\dots,\sk_{\PartyCount}),\ct)=\Round{q}{2}(\inner{\mathbf{r}}{\JointSecret})$. The order of quantification matters, since each client commits to its block of $\JointSecret$ once in the input round and reuses it across every evaluated circuit. Decryption thus factors into a public linear projection of the ciphertext, a single inner product against the joint secret, and a rounding of the resulting residue. Only the middle stage involves secret material, and an inner product splits across the blocks of $\JointSecret$, so each party computes its own contribution locally.
\end{definition}

We use the lattice construction of Mukherjee and Wichs in the framework of L\'opez-Alt, Tromer and Vaikuntanathan~\cite{STOC:LopTroVai12,EC:MukWic16}. Only expansion and joint decryption require all public keys.

\begin{theoremE}[Static $\MKFHE$, adapted~\cite{EC:MukWic16}]
	\label{thm:mkfhe-component}
	Under the $\LWE$ assumption of \cref{def:lwe}, for every depth bound $d\geq1$ and every sufficiently large secret dimension $\SecretDim\geq\poly(\lambda,d)$, there is a static levelled $\MKFHE$ scheme for a fixed polynomial number of owners and every ciphertext width $h\geq\SecretDim\lceil\log_2q\rceil+2\lambda$ with the following properties.
	\begin{enumerate}
		\item\label{itm:mkfhe-syntax-security} The six algorithms for setup, key generation, encryption, expansion, evaluation, and joint decryption in \cref{def:multi-key-leveled-fhe} are semantically secure for polynomial ciphertext batches. Each secret key has a distinguished block $\mathbf{s}_i\in\ZZ_q^{\SecretDim}$ with final coordinate one, returned by $\MKFHESecretBlock$.
		\item\label{itm:mkfhe-expanded-invariant} An expanded encryption $\mathbf{C}^{\star}\in\ZZ_q^{\PartyCount\SecretDim\times\PartyCount h}$ of $\mu\in\bits$ satisfies
		      \[
			      \JointSecret^{\top}\mathbf{C}^{\star}
			      =\mu\cdot\JointSecret^{\top}\mathbf{G}_{\PartyCount}+\mathbf{e}^{\top}\PMod q,
		      \]
		      where $\JointSecret=(\mathbf{s}_1,\dots,\mathbf{s}_{\PartyCount})$ and $\mathbf{G}_{\PartyCount}$ is the block-diagonal padded gadget defined in \cref{subsec:lattice-tools}.
		\item\label{itm:mkfhe-source-noise} For polynomial-width Gaussian error truncated at $E=\poly(\lambda)$, an expanded fresh ciphertext has $\norm{\mathbf{e}}_{\infty}\leq(h^4+h)E$. Multiplication maps bounds $(\beta_1,\beta_2)$ to $\PartyCount h\beta_1+\beta_2$, and addition adds the bounds.
		\item\label{itm:mkfhe-public-size} The lengths of public parameters, public keys, and native ciphertexts are polynomial in $\lambda$, $d$, $\PartyCount$, and $\log q$. They are independent of the evaluated circuit size and of the number of ciphertexts in a batch.
	\end{enumerate}
	The scheme is secure for parameters satisfying $\log(q/E)=o(\SecretDim)$.
\end{theoremE}

\begin{lemmaE}[$\MKFHE$ Noise]\label{lem:mkfhe-evaluated-noise}
	Let $C'$ be a Boolean circuit of depth at most $D$ and let $\mathbf{C}^{\star}_o$ be the $\MKFHE$ ciphertext obtained for output coordinate $o$ by evaluating $C'$ in the $\NAND$ basis. Except with the correctness error of \cref{thm:mkfhe-component}, the public representation $\mathbf{r}_o=\MKFHERep(\pp,\mathbf{C}^{\star}_o)$ satisfies
	\begin{align}
		\left\langle\mathbf{r}_o,\JointSecret\right\rangle
		 & =\mu_o\cdot q/2+e_o\PMod q,
		 & |e_o|                       & \leq(h^4+h)\cdot E\cdot(\PartyCount h+1)^{3D}. \label{eq:mkfhe-linear-decryption}
	\end{align}
	More generally, if every input ciphertext has error at most $\beta$, then evaluation through a $\NAND$-basis circuit with at most $r$ multiplication layers produces error at most $\beta\cdot(\PartyCount h+1)^r$. A server bit $b\in\bits$ may be represented internally by the trivial expanded ciphertext $b\cdot\mathbf{G}_{\PartyCount}$; this ciphertext has the required dimensions, encrypts $b$ under the joint secret, and has zero error.
\end{lemmaE}

To regenerate the pad before evaluating $C$, we use the compiled depth $\EvaluationDepth=d+\StreamDepth+1$ from~\cref{itm:rate-one-circuit}. We set
\begin{align}
	\MkfheEvalBound & \cqq(h^4+h)\cdot E\cdot(\PartyCount h+1)^{3\EvaluationDepth},
	\label{eq:mkfhe-eval-bound}
\end{align}
using $D=\EvaluationDepth$ in~\cref{eq:mkfhe-linear-decryption}. At $D=d$ we would underestimate the error by $(\PartyCount h+1)^{3(\StreamDepth+1)}$, beyond the allowance in~\cref{eq:flood-width}.

\begin{deferproof}{lem:mkfhe-evaluated-noise}

	We bound the error one multiplication layer at a time and then select a single coordinate for decryption. The bound is monotone in the layer index, so we can pad shallower paths with identity gates to ensure that both operands come from the same layer. Now, we set $\beta_0=\beta$ and assume that both operands at each multiplication gate in layer $r$ have error at most $\beta_r$. By~\cref{itm:mkfhe-source-noise}, the product has error at most
	\[
		\PartyCount h\cdot\beta_r+\beta_r=(\PartyCount h+1)\cdot\beta_r.
	\]
	A $\NAND$ gate subtracts the product from the noiseless gadget ciphertext, so the error magnitude stays the same. Hence, we set $\beta_{r+1}=(\PartyCount h+1)\cdot\beta_r$. The formula $\beta_r=\beta_0\cdot(\PartyCount h+1)^r$ holds at $r=0$. For the induction step, we substitute into the recurrence to obtain
	\[
		\beta_{r+1}=(\PartyCount h+1)\cdot\beta_0\cdot(\PartyCount h+1)^r
		=\beta_0\cdot(\PartyCount h+1)^{r+1}.
	\]
	For expanded fresh client ciphertexts, we take $\beta=(h^4+h)\cdot E$ by~\cref{itm:mkfhe-source-noise}. Every Boolean gate of arity at most two has a $\NAND$ circuit of depth at most three, so we can implement a depth-$D$ circuit in the fixed fan-in-two basis with at most $3D$ multiplication layers. Thus, at $r=3D$, we obtain $\norm{\mathbf{e}_o}_{\infty}\leq(h^4+h)\cdot E\cdot(\PartyCount h+1)^{3D}$ for the error row of $\mathbf{C}^{\star}_o$ in the expanded invariant from~\cref{itm:mkfhe-expanded-invariant},
	\[
		\JointSecret^{\top}\mathbf{C}^{\star}_o
		=\mu_o\cdot\JointSecret^{\top}\mathbf{G}_{\PartyCount}+\mathbf{e}_o^{\top}\PMod q.
	\]

	For the scalar relation in~\cref{eq:mkfhe-linear-decryption}, we choose $\mathbf{u}\in\ZZ_q^{\PartyCount\SecretDim}$ with $q/2$ in the last coordinate of the last secret block and zeros elsewhere. Next, we set $\mathbf{d}=\bfG^{-1}(\mathbf{u})$, so that $\mathbf{G}_{\PartyCount}\mathbf{d}=\mathbf{u}$. Since $q$ is a power of two, $q/2$ has one nonzero bit, so $\mathbf{d}$ has Hamming weight one. We then set $\mathbf{r}_o=\mathbf{C}^{\star}_o\mathbf{d}$ and multiply the invariant on the right by $\mathbf{d}$ to obtain
	\begin{align*}
		\left\langle\mathbf{r}_o,\JointSecret\right\rangle
		 & =\JointSecret^{\top}\mathbf{C}^{\star}_o\mathbf{d}                                             \\
		 & =\mu_o\cdot\JointSecret^{\top}\mathbf{G}_{\PartyCount}\mathbf{d}+\mathbf{e}_o^{\top}\mathbf{d} \\
		 & =\mu_o\cdot\JointSecret^{\top}\mathbf{u}+\mathbf{e}_o^{\top}\mathbf{d}                         \\
		 & =\mu_o\cdot q/2+e_o\PMod q,
	\end{align*}
	with $e_o=\mathbf{e}_o^{\top}\mathbf{d}$. By~\cref{itm:mkfhe-syntax-security}, the last secret coordinate is one, so $\JointSecret^{\top}\mathbf{u}=q/2$. The vector $\mathbf{d}$ selects one entry of $\mathbf{e}_o$, so we obtain $|e_o|\leq\norm{\mathbf{e}_o}_{\infty}\leq(h^4+h)\cdot E\cdot(\PartyCount h+1)^{3D}$ as in~\cref{eq:mkfhe-linear-decryption}.

	For a server bit $b$, we set $\MKFHETrivial(b)=b\cdot\mathbf{G}_{\PartyCount}$, a matrix with the same dimensions as an expanded ciphertext, namely $\PartyCount\SecretDim\times\PartyCount h$. Since $\JointSecret^{\top}\MKFHETrivial(b)=b\cdot\JointSecret^{\top}\mathbf{G}_{\PartyCount}+\mathbf{0}^{\top}$, the matrix encrypts $b$ with zero error. We form the matrix only inside the representation circuit, so the server contributes its long input without a key pair or additional communication.
\end{deferproof}

To encode a long input compactly, we mask its $\ShortDim$ bits with a stream $\PRF$ and encrypt only the stream key.

\begin{lemmaE}[Rate-One Encoding]
	\label{lem:rate-one-mkfhe}
	Let $\MKFHE$ satisfy \cref{thm:mkfhe-component}, and fix a stream $\PRF$ as in \cref{def:prf} with one-bit outputs whose inputs are the binary representations of the coordinates $b\in[\ShortDim]$. There is an input-encoding algorithm $\MKFHERateEnc$ with the following properties.
	\begin{enumerate}
		\item\label{itm:rate-one-encoding} On input $\pk$ and $\mathbf{x}\in\bits^{\ShortDim}$, the algorithm samples $\StreamKey\sample\StreamPrfGen(\unary{\lambda})$ and sets $\mathbf{u}[b]\gets\mathbf{x}[b]\xor\StreamPrfEval(\StreamKey,b)$ for every $b\in[\ShortDim]$. It returns $\left(\mathbf{u},\mbf{\ct}^{\Lbl{k}}\right)$, where $\ct^{\Lbl{k}}_a\sample\MkfheEnc(\pk,\StreamKey[a])$ for every $a\in[\lambda]$. Thus, $\mbf{\ct}^{\Lbl{k}}$ contains exactly $\lambda$ native source ciphertexts and has type $\mathcal{CT}_{\Lbl{src}}(\pk)^{\lambda}$.
		\item\label{itm:rate-one-circuit} Once the complete ordered public-key tuple is available, we expand every encrypted stream-key bit to that tuple and evaluate the circuit obtained by replacing client-input wire $(i,b)$ with $\RateBody{i}[b]\xor\StreamPrfEval(\StreamKey[i],b)$. For a circuit of depth at most $d$, this compiled circuit has depth at most $\EvaluationDepth=d+\StreamDepth+1$ and computes the same output whenever the encrypted key bits decrypt correctly.
		\item\label{itm:rate-one-security} Consider a stateful message sampler that chooses two vectors in $\bits^{\ShortDim}$ together with polynomial auxiliary information before the stream key and encryption coins are sampled. The corresponding encodings are computationally indistinguishable even when that auxiliary information is returned to the distinguisher. More precisely, if $\epsilon_{\Lbl{mk}}^{\Lbl{ind}}$ bounds one use of semantic security in \cref{thm:mkfhe-component} and $\epsilon_{\Lbl{prf,str}}$ bounds the stream-$\PRF$ advantage, then one rate-encoding transition has loss at most $2\lambda\cdot\epsilon_{\Lbl{mk}}^{\Lbl{ind}}(\lambda)+2\cdot\epsilon_{\Lbl{prf,str}}(\lambda)$.
		\item\label{itm:rate-one-size} If a native source bit ciphertext has length $c_{\Lbl{ct}}$ bits, then the encoding has length $\ShortDim+\lambda\cdot c_{\Lbl{ct}}+\bigO(\log\ShortDim)$ bits. Expansion is deterministic local computation and contributes no broadcast bits.
	\end{enumerate}
\end{lemmaE}

\begin{deferproof}{lem:rate-one-mkfhe}
	We recover each input bit by recomputing its pad bit, and we prove privacy by hiding the key before we replace the pad. In~\cref{itm:rate-one-encoding}, each body bit is an input bit xored with a one-bit stream output, so $\mathbf{u}\in\bits^{\ShortDim}$, and we independently encrypt each bit of $\StreamKey\in\bits^\lambda$ to obtain $\mbf{\ct}^{\Lbl{k}}\in\mathcal{CT}_{\Lbl{src}}(\pk)^\lambda$.

	When the expanded key bits decrypt correctly, we recompute $y_{i,b}=\StreamPrfEval(\StreamKey[i],b)$ at every client input wire of~\cref{itm:rate-one-circuit} and obtain
	\[
		\RateBody{i}[b]\xor y_{i,b}
		=\mathbf{x}_i[b]\xor y_{i,b}\xor y_{i,b}
		=\mathbf{x}_i[b].
	\]
	Since we recover all inputs in parallel, we can compute the original output of $C$ at depth at most $\StreamDepth+1+d=\EvaluationDepth$.

	For~\cref{itm:rate-one-security}, we first hide the stream key one bit at a time by applying~\cref{lem:hybrid-argument} with $k=\lambda$ in the $\MKFHE$ semantic-security game of~\cref{def:multi-key-leveled-fhe}. At position $u$, we run the message sampler, sample $\StreamKey$, mask $\mathbf{x}^0$ and independently encrypt zero at each position before $u$ and the true key bits after $u$. We then submit $(\StreamKey[u],0)$ and insert the challenge ciphertext at $u$. With the sampler state, body and other ciphertexts as auxiliary information, we obtain adjacent hybrids in the two branches without revealing the key. Thus, the security loss from replacing all $\lambda$ ciphertexts with encryptions of zero is at most $\lambda\cdot\epsilon_{\Lbl{mk}}^{\Lbl{ind}}(\lambda)$.

	We can now generate every ciphertext without the stream key and mask $\mathbf{x}^0$ with the answers to our stream-$\PRF$ oracle queries at all $b\in[\ShortDim]$. The real oracle reproduces the stream, whereas a random function returns independent uniform bits at these distinct coordinates. This replacement costs $\epsilon_{\Lbl{prf,str}}(\lambda)$.

	For a uniform pad $\mathbf{z}$, the body is uniform even given the sampler state and zero encryptions, since translation by either input permutes $\bits^{\ShortDim}$. Thus, we may switch to $\mathbf{x}^1$ at distance zero, restore the stream under a fresh key and replace the zero encryptions with key-bit encryptions using challenges $(0,\StreamKey[u])$. By the triangle inequality, the two computational steps in each direction cost at most $2\lambda\cdot\epsilon_{\Lbl{mk}}^{\Lbl{ind}}(\lambda)+2\cdot\epsilon_{\Lbl{prf,str}}(\lambda)$ in total.

	For~\cref{itm:rate-one-size}, the body, the $\lambda$ ciphertexts and a self-delimiting length field take $\ShortDim+\lambda\cdot c_{\Lbl{ct}}+\bigO(\log\ShortDim)$ bits in total, and deterministic local expansion adds no broadcast bits.
\end{deferproof}

\subsubsection{Algebraic Homomorphic MACs}
\label{subsec:algebraic-homomorphic-macs}

To share $\Round{q}{2}(\inner{\mathbf{r}}{\JointSecret})$ without disclosing secret blocks, we use a levelled algebraic homomorphic MAC, which propagates $\mbf{\sigma}_i=x_i\cdot\mathbf{s}_{\Lbl{in}}+\mbf{\sfk}_i$ through a circuit to obtain $\mbf{\sigma}_{\sfF}=\sfF(\mathbf{x})\otimes\mathbf{s}+\mbf{\sfk}_{\sfF}$~\cite{FOCS:IshLiLin25,EC:AJSW26}. We use Agarwal et al.'s pointwise syntax with arbitrary input encoding keys and extend it linearly to vector-valued functions. Client $j$ can thus authenticate its public $\MKFHE$ block with tensor keys obtained after MAC setup. We use the common tag modulus $p=q$.

We evaluate each client's representation circuit on the initial tensor tags, so the server holds a public tag and the client holds the matching encoding key.

\begin{definition}[Levelled $\AHMAC$]
	\label{def:algebraic-homomorphic-mac}
	We adapt this syntax from the algebraic homomorphic MACs of Ishai, Li, and Lin and of Agarwal, Jain, Srinivasan, and Wu~\cite{FOCS:IshLiLin25,EC:AJSW26}. Let $\lambda$ be the security parameter, let $\SecretDim=\SecretDim(\lambda)$ be a dimension, and let $p=p(\lambda)$ be a modulus. A levelled algebraic homomorphic MAC over $\ZZ_p^{\SecretDim}$ consists of the three efficient algorithms
	\[
		\AHMAC\cqq(\AhmacSetup,\AHMACEvalKey,\AHMACEvalTag).
	\]
	The three algorithms have the following syntax.

	\begin{itemize}
		\item $(\mathbf{s}_{\Lbl{in}},\sk,\ek)\sample\AhmacSetup(\unary{\lambda},\unary{d},\mathbf{s})$. We use the depth bound $d$ and global key $\mathbf{s}\in\ZZ_p^{\SecretDim}$ to sample an input MAC key $\mathbf{s}_{\Lbl{in}}\in\ZZ_p^{\SecretDim}$, a secret key $\sk$, and a public evaluation key $\ek$.
		\item $\mbf{\sfk}_C\gets\AHMACEvalKey(\sk,\ek,C,(\mbf{\sfk}_i)_{i\in[\ell]})$. We deterministically transform the input encoding keys $(\mbf{\sfk}_i)_{i\in[\ell]}\in(\ZZ_p^{\SecretDim})^{\ell}$ for a Boolean circuit $C\colon\bits^{\ell}\to\bits$ into an output encoding key $\mbf{\sfk}_C\in\ZZ_p^{\SecretDim}$.
		\item $\mbf{\sigma}_C\gets\AHMACEvalTag(\ek,C,x,(\mbf{\sigma}_i)_{i\in[\ell]})$. We deterministically transform the input tags $(\mbf{\sigma}_i)_{i\in[\ell]}\in(\ZZ_p^{\SecretDim})^{\ell}$ for $C$ and $x\in\bits^{\ell}$ into an output tag $\mbf{\sigma}_C\in\ZZ_p^{\SecretDim}$.
	\end{itemize}

	Both $\AHMACEvalKey$ and $\AHMACEvalTag$ must be deterministic, so that two parties holding the same public data compute matching objects without coordination. We require correctness, adaptive security, and succinctness in the following senses.

	\subparhead{Correctness}
	Given polynomials $d=d(\lambda)$ and $S=S(\lambda)$, we require a negligible function $\negl$ for which the condition below holds at every security parameter $\lambda\in\NN$, for every global key $\mathbf{s}\in\ZZ_p^{\SecretDim}$, every circuit $C\colon\bits^{\ell}\to\bits$ of size at most $S(\lambda)$ and depth at most $d(\lambda)$, every input $x=(x_i)_{i\in[\ell]}\in\bits^{\ell}$, every auxiliary value $\aux$ fixed independently of the setup coins, and every efficient sampler $\funct{K}$. After setup reveals the input secret $\mathbf{s}_{\Lbl{in}}$, the sampler may generate the encoding-key tuple $\mbf{\sfk}=(\mbf{\sfk}_i)_{i\in[\ell]}\in(\ZZ_p^{\SecretDim})^{\ell}$ from $(\mathbf{s}_{\Lbl{in}},\aux)$ and fresh coins that are independent of the remaining setup coins, without receiving $\sk$ or $\ek$. This is the dependency pattern used by the tensor initialiser. Writing $\mbf{\sigma}=(\mbf{\sigma}_i)_{i\in[\ell]}$, the requirement is
	\begin{align*}
		\Pr\left[
			   \mbf{\sigma}_C=C(x)\cdot\mathbf{s}+\mbf{\sfk}_C
			   \ConditionalBar
			   \begin{array}{l}
				   \omega\sample\AhmacSetup(\unary{\lambda},\unary{d},\mathbf{s}),     \\
				   (\mathbf{s}_{\Lbl{in}},\sk,\ek)\gets\omega,                      \\
				   \mbf{\sfk}\sample\funct{K}(\mathbf{s}_{\Lbl{in}},\aux), \\
				   \forall i\in[\ell]\colon
				   \mbf{\sigma}_i\gets x_i\cdot\mathbf{s}_{\Lbl{in}}+\mbf{\sfk}_i,  \\
				   \mbf{\sfk}_C\gets\AHMACEvalKey(\sk,\ek,C,\mbf{\sfk}),               \\
				   \mbf{\sigma}_C\gets\AHMACEvalTag(\ek,C,x,\mbf{\sigma})
			   \end{array}
			   \right]
		 & \geq1-\negl(\lambda).
	\end{align*}

	\subparhead{Adaptive Security}
	Tags must reveal nothing beyond the queried inputs, which we require in simulation form. There is a $\PPT$ simulator $\Sim=(\calS_1,\calS_2)$ such that, for every stateful $\PPT$ adversary $\advA$, some negligible $\negl$ satisfies
	\begin{align*}
		\abs{
			\Pr\left[\AhmacExpReal{\advA}(\lambda)=1\right]
			-
			\Pr\left[\AhmacExpIdeal{\advA}{\Sim}(\lambda)=1\right]
		}
		 & \leq\negl(\lambda).
	\end{align*}
	\begin{figure}[!htb]
		\centering\small\codelinesresetlinenr%
		\begin{hybridbox}
			\begin{adjustbox}{max width=\linewidth}
				\begin{minipage}[t]{0.51\linewidth}
					\pctitle{$\AhmacExpReal{\advA}(\lambda)$}
					\begin{codelines}
						\item $(\unary{d},\mathbf{s},\state)\gets\advA_1(\unary{\lambda})$
						\item $(\mathbf{s}_{\Lbl{in}},\sk,\ek)\sample\AhmacSetup(\unary{\lambda},\unary{d},\mathbf{s})$
						\item \pcfor $j\in[T]$ \pcdo
						\item \quad $(x_j,\state)\gets\advA_2(\state,\ek,\mbf{\sigma}_1,\dots,\mbf{\sigma}_{j-1})$
						\item \quad $(\mbf{\sfk}_{j,1},\dots,\mbf{\sfk}_{j,\ell_j})\sample(\ZZ_p^{\SecretDim})^{\ell_j}$
						\item \quad $\mbf{\sigma}_j\gets x_j\otimes\mathbf{s}_{\Lbl{in}}+(\mbf{\sfk}_{j,1},\dots,\mbf{\sfk}_{j,\ell_j})$
						\item \pcreturn $\advA_3(\state,\mbf{\sigma}_1,\dots,\mbf{\sigma}_T)$
					\end{codelines}
				\end{minipage}

				\hfill

				\begin{minipage}[t]{0.47\linewidth}
					\pctitle{$\AhmacExpIdeal{\advA}{\Sim}(\lambda)$}
					\begin{codelines}
						\item $(\unary{d},\mathbf{s},\state)\gets\advA_1(\unary{\lambda})$
						\item $(\ek,\state_{\Sim})\sample\calS_1(\unary{\lambda},\unary{d})$
						\item \pcfor $j\in[T]$ \pcdo
						\item \quad $(x_j,\state)\gets\advA_2(\state,\ek,\mbf{\sigma}_1,\dots,\mbf{\sigma}_{j-1})$
						\item \quad $(\mbf{\sigma}_j,\state_{\Sim})\sample\calS_2(\state_{\Sim},\unary{\ell_j})$
						\item \pcreturn $\advA_3(\state,\mbf{\sigma}_1,\dots,\mbf{\sigma}_T)$
					\end{codelines}
				\end{minipage}
			\end{adjustbox}
		\end{hybridbox}
		\caption{Adaptive security experiments for a levelled algebraic homomorphic MAC. The value $T=T(\lambda)$ denotes the polynomial number of adaptive tag queries made by the adversary, and $\ell_j$ denotes the length of the query $x_j$.}
		\label{fig:ahmac-adaptive-security}
	\end{figure}

	The experiments in \cref{fig:ahmac-adaptive-security} define the two distributions, and in both of them the adversary chooses the depth bound and the global key. A tag query $x\in\bits^{\ell}$ is answered in the real experiment by sampling fresh input encoding keys and returning tags $x_i\cdot\mathbf{s}_{\Lbl{in}}+\mbf{\sfk}_i$, whereas in the ideal experiment the simulator produces the public evaluation key and the tag vectors without ever seeing the global key.

	We call $\AHMAC$ selectively secure when the same condition holds against adversaries that commit to all tag queries before seeing $\ek$.

	\subparhead{Evaluation-Key Simulation}
	Our composition never queries the tag oracle, so it needs only the public-key marginal of the preceding notion, namely that the evaluation key alone reveals nothing about the terminal key. We require a $\PPT$ simulator $\AhmacKeySim$ such that, for every terminal key $\mathbf{s}$ and every polynomial auxiliary value $\state$ generated independently of the setup coins,
	\begin{align*}
		\mathcal{D}_{\Lbl{ek}}^{\Lbl{real}}
		 & \cqq\left\{(\ek,\state)\ConditionalBar
		(\mathbf{s}_{\Lbl{in}},\sk,\ek)\sample\AhmacSetup(\unary{\lambda},\unary{d},\mathbf{s})\right\}, \\
		\mathcal{D}_{\Lbl{ek}}^{\Lbl{sim}}
		 & \cqq\left\{(\ek^{\Lbl{sim}},\state)\ConditionalBar
		\ek^{\Lbl{sim}}\sample\AhmacKeySim(\unary{\lambda},\unary{d})\right\}.
	\end{align*}
	The required relation is $\mathcal{D}_{\Lbl{ek}}^{\Lbl{real}}\cindist\mathcal{D}_{\Lbl{ek}}^{\Lbl{sim}}$. Agarwal et al.~\cite{EC:AJSW26} establish this marginal because the first stage of their simulator computes $\ek$ from the security parameter and depth bound without reading $\mathbf{s}$. Since $\state$ is independent of the setup coins, a non-uniform reduction may fix it in advance and apply the same marginal guarantee. Our composition invokes only the simulated evaluation key and never the simulated-tag oracle, so this marginal is sufficient.

	\subparhead{Succinctness}
	A universal polynomial $\sfq_{\Lbl{ek}}$ must bound, for every $\lambda,d\in\NN$ and every $\mathbf{s}\in\ZZ_p^{\SecretDim}$, the size of the evaluation key $\ek$ returned by $\AhmacSetup(\unary{\lambda},\unary{d},\mathbf{s})$ by $\sfq_{\Lbl{ek}}(\lambda,d,\SecretDim,\log p)$. This bound involves no circuit size and no input length. In \cref{thm:ahmac-component}, we fix the remaining internal parameters as polynomial functions of $(\lambda,d)$, so $\ek$ can be published in the reusable input round.

	\subparhead{Dependent Input Keys}
	The stronger dependency allowed in the correctness experiment follows pointwise for the construction of Agarwal et al.~\cite{EC:AJSW26}. Condition on the sampled input secret and on any input-key tuple computed from it. The base no-wrap experiment uses a fresh uniform shift independent of this conditioned pair, and its failure bound is uniform in the conditioned key values. The gate analysis then uses only the authentication invariant and setup-independent circuit descriptions. Averaging this conditional bound over the joint distribution of the input secret and input keys proves the required clause.
\end{definition}

\begin{remark}[Arithmetic and Vector-Valued Computations]
	\label{rem:ahmac-arithmetic}
	The construction must authenticate a decryption block living in $\ZZ_p$, so we extend the Boolean syntax by authenticating the binary expansion bit by bit and recombining, using linearity of the invariant in the output value. Let $b_p=\ceil{\log p}$ and let $C_j\colon\bits^{\ell}\to\bits$ compute the $j$-th least significant bit of $f(x)$, so that $f(x)=\sum_{j\in[b_p]}2^{j-1}\cdot C_j(x)\in\ZZ_p$. For each $j\in[b_p]$, we compute
	\begin{align*}
		\mbf{\sfk}_{C_j}
		 & \gets\AHMACEvalKey\left(\sk,\ek,C_j,(\mbf{\sfk}_1,\dots,\mbf{\sfk}_{\ell})\right),   \\
		\mbf{\sigma}_{C_j}
		 & \gets\AHMACEvalTag\left(\ek,C_j,x,(\mbf{\sigma}_1,\dots,\mbf{\sigma}_{\ell})\right).
	\end{align*}
	We then define
	\begin{align*}
		\mbf{\sfk}_f
		 & \cqq\sum_{j\in[b_p]}2^{j-1}\cdot\mbf{\sfk}_{C_j},   &
		\mbf{\sigma}_f
		 & \cqq\sum_{j\in[b_p]}2^{j-1}\cdot\mbf{\sigma}_{C_j}.
	\end{align*}
	If all $b_p$ component invariants hold, which fails with probability at most the sum of the $b_p$ individual failure probabilities, linearity of the invariant in the output bit gives
	\[
		\mbf{\sigma}_f
		=\sum_{j\in[b_p]}2^{j-1}\cdot\left(C_j(x)\cdot\mathbf{s}+\mbf{\sfk}_{C_j}\right)
		=f(x)\cdot\mathbf{s}+\mbf{\sfk}_f.
	\]
	The first equality substitutes the per-bit invariant into each summand and the second combines the resulting sums using the binary expansion of $f(x)$. Accumulated over the $b_p$ components, the failure probability is $b_p$ times a negligible quantity, hence negligible whenever $\log p$ is polynomially bounded, as it is below. The same argument applies coordinate by coordinate to functions $f\colon\bits^{\ell}\to\ZZ_p^t$. Writing $f(x)=(f_1(x),\dots,f_t(x))$, the evaluated tag and evaluated encoding key are the vertical concatenations of the componentwise tags and keys, and stacking the $t$ scalar invariants turns the relation into $\mbf{\sigma}_f=f(x)\otimes\mathbf{s}+\mbf{\sfk}_f\in\ZZ_p^{\SecretDim\cdot t}$, where the tensor product represents exactly this stacking. For polynomially bounded $t$, a union bound over the $t\cdot b_p$ Boolean output circuits keeps the correctness error negligible.
\end{remark}

\begin{theoremE}[Algebraic Homomorphic MAC, adapted~\cite{FOCS:IshLiLin25,EC:AJSW26}]
	\label{thm:ahmac-component}
	Let $\varepsilon\in(0,1)$ be a constant. Under plain $\LWE$ with modulus-to-noise ratio at most $2^{\SecretDim^{\varepsilon}}$, for every $\SecretDim\geq\poly(\lambda,d)$ and every modulus $q$ satisfying $\lambda^{\omega(1)}\leq q\leq2^{\SecretDim^{\varepsilon}}$, there is a levelled $\AHMAC$ over $\ZZ_q^{\SecretDim}$ with the following properties.
	\begin{enumerate}
		\item\label{itm:ahmac-setup} Given a depth bound and terminal key $\mathbf{s}\in\ZZ_q^{\SecretDim}$, setup returns an input secret $\mathbf{s}_0$, secret state $\sk_{\Lbl{mac}}$, and public evaluation key $\ek_{\Lbl{mac}}$.
		\item\label{itm:ahmac-external-correctness} Let $\sfF\colon\bits^{\ell}\to\ZZ_q^u$ be fixed independently of setup and have a polynomial-size supported realisation. Encoding keys may be sampled from $\mathbf{s}_0$ and independent auxiliary coins without $\sk_{\Lbl{mac}}$ or $\ek_{\Lbl{mac}}$. From $\mbf{\sigma}_a=x_a\mathbf{s}_0+\mbf{\sfk}_a$, evaluation returns
		      \[
			      \mbf{\sigma}_{\sfF}=\sfF(\mathbf{x})\otimes\mathbf{s}+\mbf{\sfk}_{\sfF}
		      \]
		      except with negligible probability $\epsilon_{\Lbl{mac}}(\lambda)$.
		\item\label{itm:ahmac-key-simulation} A $\PPT$ simulator $\AhmacKeySim$ produces an indistinguishable evaluation key without the terminal key, also under setup-independent polynomial auxiliary input.
		\item\label{itm:ahmac-succinctness} Setup and the evaluation key have size $\poly(\lambda,d,\SecretDim,\log q)$, and evaluation is polynomial in the circuit size and these parameters.
	\end{enumerate}
\end{theoremE}

When we apply~\cref{thm:ahmac-component}, we may choose any element of $\ZZ_q^{\SecretDim}$ as the terminal key~\cite{EC:AJSW26}. In the bounded-depth construction, this key is a message offset protected by an independent secret of the preceding level, while the cyclic construction reuses it as the encryption secret and therefore needs short representatives.

We use each client's $\MKFHE$ secret block as $\mathbf{s}$ to authenticate its contribution to decryption.

\subsubsection{Oblivious Tensor Evaluation}
\label{subsec:oblivious-tensor-evaluation}

We initialise the tags with reusable two-party $\SMS$ for quadratic functions, which Agarwal et al. derive from the reverse trapdoor hash of Abram, Malavolta, and Roy. By evaluating the tensor coordinates, we obtain exact additive shares of $\mathbf{x}_0\otimes\mathbf{s}_{j,0}$ with succinct communication~\cite{STOC:AbrMalRoy25,EC:AJSW26}.

With the tensor initialiser, the server and one client compute additive shares of $\mathbf{x}\otimes\mathbf{y}$ without sending the server's long input. We use the server's share as the $\AHMAC$ tag and the negative of the client's share as the encoding key.

\begin{definition}[Reusable Tensor Initialisation]
	\label{def:oblivious-tensor-evaluation}
	Let $\ServerDim=\ServerDim(\lambda)$ and $\SecretDim=\SecretDim(\lambda)$ be positive integers, let $q=q(\lambda)$ be a modulus, and let $b=b(\lambda)\geq0$ be an integer error bound. We identify $\mathbf{x}\otimes\mathbf{y}$ with the vector in $\ZZ_q^{\ServerDim\cdot\SecretDim}$ whose $a$-th consecutive block equals $\mathbf{x}[a]\cdot\mathbf{y}$ for every $a\in[\ServerDim]$. An oblivious tensor evaluation scheme over $\ZZ_q^{\ServerDim}\otimes\ZZ_q^{\SecretDim}$ consists of the efficient algorithms $\OTE\cqq(\OteSetup,\OTEHash,\OteEnc,\OTEHashEval,\OTEEncEval)$, which have the following syntax.

	\begin{itemize}
		\item $\OteKey\sample\OteSetup(\unary{\lambda})$. We sample a public $\OTE$ key $\OteKey$.
		\item $(h,\psi)\sample\OTEHash(\OteKey,\mathbf{x})$. We encode $\mathbf{x}\in\ZZ_q^{\ServerDim}$ as a public hash $h$ and retain a private hasher state $\psi$.
		\item $(E,\phi)\sample\OteEnc(\OteKey,\mathbf{y})$. We encode $\mathbf{y}\in\ZZ_q^{\SecretDim}$ as a public value $E$ and retain a private encoder state $\phi$.
		\item $\mathbf{v}\gets\OTEHashEval(\OteKey,E,\psi)$. We deterministically combine $E$ with the hasher state and output $\mathbf{v}\in\ZZ_q^{\ServerDim\cdot\SecretDim}$.
		\item $\mathbf{w}\gets\OTEEncEval(\OteKey,h,\phi)$. We deterministically combine $h$ with the encoder state and output $\mathbf{w}\in\ZZ_q^{\ServerDim\cdot\SecretDim}$.
	\end{itemize}

	Throughout the requirements below we apply $\CenterLift{q}{\cdot}$ entrywise, since the correctness condition compares magnitudes. We also adopt one convention for malformed adversarial output. Whenever a sampler returns an invalid vector, we substitute $\mathbf{0}_{\ServerDim}$ for a server input and $\mathbf{0}_{\SecretDim}$ for an encoder input while preserving the sampler's state, so that the experiments remain well defined without giving the adversary additional power.

	\subparhead{Adaptive Correctness}
	We fix an arbitrary stateful $\PPT$ adversary $\advA$, and we say that the scheme is $b$-correct when some negligible function $\epsilon_{\Lbl{ote}}$ satisfies, at every $\lambda\in\NN$,
	\begin{align*}
		\Pr\left[
			   \norm{\CenterLift{q}{\mathbf{v}+\mathbf{w}-\mathbf{x}\otimes\mathbf{y}}}_{\infty}>b
			   \ConditionalBar
			   \begin{array}{l}
				   \OteKey\sample\OteSetup(\unary{\lambda}),                   \\
				   (\mathbf{x},\mathbf{y})\gets\advA(\unary{\lambda},\OteKey), \\
				   (h,\psi)\sample\OTEHash(\OteKey,\mathbf{x}),                \\
				   (E,\phi)\sample\OteEnc(\OteKey,\mathbf{y}),                 \\
				   \mathbf{v}\gets\OTEHashEval(\OteKey,E,\psi),                \\
				   \mathbf{w}\gets\OTEEncEval(\OteKey,h,\phi)
			   \end{array}
			   \right]
		 & \leq\epsilon_{\Lbl{ote}}(\lambda).
	\end{align*}
	The hash and the encoding draw independent randomness, since noninteracting parties produce them. We call the scheme exact when it is $0$-correct, meaning that the two local outputs sum to the tensor product exactly, which our construction requires, since an approximate share would perturb the authentication invariant.

	The composition further needs correctness to hold simultaneously for polynomially many encodings against a single hash, since the server hashes once and each client encodes separately. We fix a polynomial $t=t(\lambda)$ together with a stateful $\PPT$ sampler $\advA$ that returns $(\mathbf{x},(\mathbf{y}_j)_{j\in[t]})$ after seeing $\OteKey$, and we require
	\begin{center}
		\adjustbox{max width=\linewidth}{$\displaystyle
				\Pr\left[
					\begin{array}{c}
						\exists j\in[t]\colon \\
						\norm{\CenterLift{q}{\mathbf{v}_j+\mathbf{w}_j-\mathbf{x}\otimes\mathbf{y}_j}}_{\infty}>b
					\end{array}
					\ConditionalBar
					\begin{array}{l}
						\OteKey\sample\OteSetup(\unary{\lambda}),                                 \\
						(\mathbf{x},(\mathbf{y}_j)_{j\in[t]})\gets\advA(\unary{\lambda},\OteKey), \\
						(h,\psi)\sample\OTEHash(\OteKey,\mathbf{x}),                              \\
						\forall j\in[t]\colon (E_j,\phi_j)\sample\OteEnc(\OteKey,\mathbf{y}_j),   \\
						\forall j\in[t]\colon \mathbf{v}_j\gets\OTEHashEval(\OteKey,E_j,\psi),    \\
						\forall j\in[t]\colon \mathbf{w}_j\gets\OTEEncEval(\OteKey,h,\phi_j)
					\end{array}
					\right]
				\leq t\cdot\epsilon_{\Lbl{ote}}(\lambda).
			$}
	\end{center}
	The encoding coins are mutually independent and independent of the shared hash coins. The failure events may nevertheless be correlated through the common hash. In \cref{thm:tensor-initialization}, we meet the simultaneous-correctness requirement by a union bound, which does not require independence among those events.

	\subparhead{Adaptive Hasher Privacy}
	We need hasher privacy because the hasher input is the server's long private input. The scheme is adaptively hasher private when a $\PPT$ simulator $\OteHashSim$ satisfies the condition below for every stateful $\PPT$ sampler $\advA$ and every $\PPT$ completion algorithm $\calC$. Here, the sampler may choose the hasher input after seeing $\OteKey$ and may retain, inside $\state$, the encoder states of corrupted clients, their public encodings, and arbitrary polynomial auxiliary information, so that the guarantee continues to hold under corruption. We define
	\begin{align*}
		\mathcal{D}_{\Lbl{h}}^{\Lbl{real}}
		 & \cqq\left\{
		\calC(\OteKey,h,\state)
		\ConditionalBar
		\begin{array}{l}
			\OteKey\sample\OteSetup(\unary{\lambda}),               \\
			(\mathbf{x},\state)\gets\advA(\unary{\lambda},\OteKey), \\
			(h,\psi)\sample\OTEHash(\OteKey,\mathbf{x})
		\end{array}
		\right\},      \\
		\mathcal{D}_{\Lbl{h}}^{\Lbl{sim}}
		 & \cqq\left\{
		\calC(\OteKey,h^{\Lbl{sim}},\state)
		\ConditionalBar
		\begin{array}{l}
			\OteKey\sample\OteSetup(\unary{\lambda}),               \\
			(\mathbf{x},\state)\gets\advA(\unary{\lambda},\OteKey), \\
			h^{\Lbl{sim}}\sample\OteHashSim(\unary{\lambda},\OteKey)
		\end{array}
		\right\}.
	\end{align*}
	We require $\mathcal{D}_{\Lbl{h}}^{\Lbl{real}}\cindist\mathcal{D}_{\Lbl{h}}^{\Lbl{sim}}$. Given a distinguisher $\advB$, we write $\advantage{\Lbl{ote,h}}{\advA,\calC,\advB}(\lambda)$ for the absolute difference between its acceptance probabilities in these two ensembles, and adaptive hasher privacy asks that this advantage be negligible for every triple $(\advA,\calC,\advB)$. Quantifying over $\calC$ lets the experiment absorb the complete public completion that the $\RSMS$ proof later builds around the hash.

	\subparhead{Adaptive Encoder Privacy}
	The symmetric direction protects each client's encoded secret, so we require a $\PPT$ simulator $\OteEncSim$ such that, for every stateful $\PPT$ sampler $\advA$, the two distributions below are computationally indistinguishable.
	\begin{align*}
		\mathcal{D}_{\Lbl{enc}}^{\Lbl{real}}
		 & \cqq\left\{
		(\OteKey,E,\state)
		\ConditionalBar
		\begin{array}{l}
			\OteKey\sample\OteSetup(\unary{\lambda}),               \\
			(\mathbf{y},\state)\gets\advA(\unary{\lambda},\OteKey), \\
			(E,\phi)\sample\OteEnc(\OteKey,\mathbf{y})
		\end{array}
		\right\},      \\
		\mathcal{D}_{\Lbl{enc}}^{\Lbl{sim}}
		 & \cqq\left\{
		(\OteKey,E_{\Lbl{sim}},\state)
		\ConditionalBar
		\begin{array}{l}
			\OteKey\sample\OteSetup(\unary{\lambda}),               \\
			(\mathbf{y},\state)\gets\advA(\unary{\lambda},\OteKey), \\
			E_{\Lbl{sim}}\sample\OteEncSim(\unary{\lambda},\OteKey)
		\end{array}
		\right\}.
	\end{align*}

	\subparhead{Succinctness}
	The scheme is fully succinct when some polynomial $\sfq_{\Lbl{ote}}$ bounds every honestly generated value as follows.
	\begin{align*}
		\abs{\OteKey},\abs{h}
		 & \leq \sfq_{\Lbl{ote}}(\lambda,\log\ServerDim,\log q),            \\
		\abs{E}
		 & \leq \sfq_{\Lbl{ote}}(\lambda,\SecretDim,\log\ServerDim,\log q).
	\end{align*}
	The hash is bounded by a polynomial in $\log\ServerDim$ rather than in $\ServerDim$, so the server commits to its entire long input in a message of polylogarithmic length. Private states and local outputs carry no succinctness requirement, since neither type of value is communicated.
\end{definition}

\begin{theoremE}[Tensor Initialisation, adapted~\cite{STOC:AbrMalRoy25,EC:AJSW26}]
	\label{thm:tensor-initialization}
	Assume plain $\LWE$ with a subexponential modulus-to-noise ratio. For every power-of-two modulus $q>2$ of polynomial bit length, there is a five-algorithm $\OTE$ specialisation with the following properties.
	\begin{enumerate}
		\item\label{itm:tensor-setup} Setup returns $\OteKey$; hashing $\mathbf{x}_0\in\ZZ_q^{\ServerDim}$ returns $(h_0,\psi_0)$; and independently encoding $\mathbf{s}_{j,0}\in\ZZ_q^{\SecretDim}$ returns $(E_j,\phi_j)$ for every client.
		\item\label{itm:tensor-correctness} For every $j$, the local evaluations
		      \begin{align*}
			      \mathbf{v}_j & \cqq \OTEHashEval(\OteKey,E_j,\psi_0), &
			      \mathbf{w}_j & \cqq \OTEEncEval(\OteKey,h_0,\phi_j)
		      \end{align*}
		      belong to $\ZZ_q^{\ServerDim\SecretDim}$. Except with probability at most a negligible function $\epsilon_{\Lbl{init}}(\lambda)$, they simultaneously satisfy $\mathbf{v}_j+\mathbf{w}_j=\mathbf{x}_0\otimes\mathbf{s}_{j,0}$ for every $j$. If $\mathbf{v}_j[a]$ and $\mathbf{w}_j[a]$ denote the $\SecretDim$-dimensional blocks associated with coordinate $a$, then
		      \begin{align}
			      \InitTag{j}{a}\cqq\mathbf{v}_j[a]
			       & =\mathbf{x}_0[a]\cdot\mathbf{s}_{j,0}+\InitKey{j}{a}\PMod q,
			       & \InitKey{j}{a}                                               & \cqq-\mathbf{w}_j[a]. \label{eq:tensor-initialization}
		      \end{align}
		\item\label{itm:tensor-privacy} The adaptive hasher and encoder privacy requirements of oblivious tensor evaluation in \cref{def:oblivious-tensor-evaluation} hold under polynomial auxiliary input and public postprocessing. The simulators $\OteHashSim$ and $\OteEncSim$ encode zero vectors of the required dimensions, and polynomially many encoder replacements incur negligible total loss.
		\item\label{itm:tensor-succinctness} The public key and hash have size $\poly(\lambda,\log\ServerDim,\log q)$, while each public encoding has size $\poly(\lambda,\SecretDim,\log\ServerDim,\log q)$.
	\end{enumerate}
\end{theoremE}

In~\cref{eq:tensor-initialization}, we authenticate $\mathbf{x}_0[a]$ under $\mathbf{s}_{j,0}$ with tag $\mathbf{v}_j[a]$ and encoding key $-\mathbf{w}_j[a]$. Pointwise $\AHMAC$ correctness still holds when these encoding keys depend on the input secret~\cite{EC:AJSW26}.

\begin{lemmaE}[Joint Public Simulation]
	\label{lem:joint-tensor-auth-simulation}
	We fix an honestly generated $\OteKey$. Let $\mathbf{s}$ and polynomial auxiliary data $\aux$ depend arbitrarily on $\OteKey$ but not on the coins of the two algorithms in the next sentence. If $\AhmacSetup(\unary{\lambda},\unary d,\mathbf{s})$ returns $(\mathbf{s}_0,\sk_{\Lbl{mac}},\ek_{\Lbl{mac}})$ and $\OteEnc(\OteKey,\mathbf{s}_0)$ returns $(E,\phi)$, then
	\[
		(E,\ek_{\Lbl{mac}},\aux)
		\cindist
		(E^{\Lbl{sim}},\ek_{\Lbl{mac}}^{\Lbl{sim}},\aux).
	\]
	Here, $E^{\Lbl{sim}}\sample\OteEncSim(\unary{\lambda},\OteKey)$ and $\ek_{\Lbl{mac}}^{\Lbl{sim}}\sample\AhmacKeySim(\unary{\lambda},\unary d)$. The simulator receives only $(\unary{\lambda},\unary d,\OteKey)$. The relation remains valid after polynomial-time public postprocessing and for polynomially many independent client pairs.
\end{lemmaE}

\begin{deferproof}{lem:joint-tensor-auth-simulation}
	We simulate $E$ first to make the auxiliary input independent of the evaluation-key challenger's setup coins. To pass from the real hybrid $\Hyb^{\Lbl{init,mac}}_0$ to $\Hyb^{\Lbl{init,mac}}_1$, we replace only $E$ with $E^{\Lbl{sim}}$. In the adaptive encoder-privacy game, we sample $(\mathbf{s},\aux)$ given $\OteKey$, run $\AhmacSetup$ on $\mathbf{s}$, submit $\mathbf{s}_0$ and retain $(\ek_{\Lbl{mac}},\aux)$. With a real challenge we obtain $\Hyb^{\Lbl{init,mac}}_0$, and with a simulated challenge we obtain $\Hyb^{\Lbl{init,mac}}_1$.

	Now that we have simulated the encoding, we apply~\cref{itm:ahmac-key-simulation} to replace $\ek_{\Lbl{mac}}$ with $\ek_{\Lbl{mac}}^{\Lbl{sim}}$ in $\Hyb^{\Lbl{init,mac}}_2$. Since we sample $E^{\Lbl{sim}}$ from $\OteKey$ and fresh coins alone, and $(\mathbf{s},\aux)$ is independent of the challenger's setup coins by hypothesis, we can retain $(E^{\Lbl{sim}},\aux)$ with either challenge key. The adjacent gaps equal the advantages of $\mathcal{R}_{\Lbl{enc}}$ and $\mathcal{R}_{\Lbl{mac}}$, so the triangle inequality bounds the overall gap by $\advantage{\Lbl{ote,enc}}{\mathcal{R}_{\Lbl{enc}}}(\lambda)+\advantage{\Lbl{mac,sim}}{\mathcal{R}_{\Lbl{mac}}}(\lambda)=\negl(\lambda)$.

	To simulate $N$ independent client pairs one at a time, we apply~\cref{lem:hybrid-argument} with $k=N$ in the real-or-simulated single-pair game. For position $j$, we simulate earlier pairs and sample later pairs honestly under the common $\OteKey$. We then insert the challenge and run the public polynomial-time postprocessing with fresh coins. For polynomial $N$, even $N$ times the uniform single-pair bound remains negligible.
\end{deferproof}

%% file: sections/rsms-construction.tex
\section{The \texorpdfstring{$\RSMS$}{RSMS} Construction}\label{sec:construction}

We authenticate the server input separately for each client using tensor initialisation, and with the $\AHMAC$, we authenticate the block of the $\MKFHE$ decryption representation paired with that client's secret and contract diagonally to obtain an arithmetic share. Pairwise masks then rerandomise the shares, and bounded flooding hides the decryption error without changing the rounded output.

\subsection{Block-Local Representation Functions}

For fixed $C\colon\bits^{\ServerDim}\times\bits^{\ShortDim\times\PartyCount}\to\bits^{\OutputDim}$ and the clients' rate-one encodings, we express the complete homomorphic computation as a deterministic function of the server input, which the $\AHMAC$ authenticates. For $\mathbf{x}\in\bits^{\ServerDim}$, we form internal noiseless $\MKFHE$ ciphertexts of its bits as in \cref{lem:mkfhe-evaluated-noise} without communication. We recover the client inputs from their fixed encodings, evaluate $C$, and extract the public decryption representation of $\mathbf{x}$.

Each client $j$ can contribute only the representation block paired with its secret. We write $\mathbf{r}_{o,j}(\mathbf{x})\in\ZZ_q^{\SecretDim}$ for block $j$ of the representation at output coordinate $o$ and collect these blocks into $\RepFunction{C,j}(\mathbf{x})=(\mathbf{r}_{o,j}(\mathbf{x}))_{o\in[\OutputDim]}\in\ZZ_q^{\OutputDim\SecretDim}$. As in \cref{rem:ahmac-arithmetic}, we use one $\SecretDim$-dimensional authentication block per output and representation coordinate pair. For $\mathbf{z}\in\ZZ_q^{\OutputDim\SecretDim^2}$, we write $\mathbf{z}[o,b]\in\ZZ_q^{\SecretDim}$ for the block at output $o$ and coordinate $b$. We sum entry $b$ of block $b$ over $b$ to obtain
\begin{align}
	\BlockContract{}{\mathbf{z}}[o]
	 & =
	\sum_{b=1}^{\SecretDim}\mathbf{z}[o,b][b].
	\label{eq:block-contraction}
\end{align}
With the diagonal pattern in~\cref{eq:block-contraction}, we convert the tensored authentication relation into the inner product required by almost-linear decryption, as we prove in~\cref{lem:raw-reconstruction}.

At setup we must bound the $\AHMAC$ depth of $\RepCircuit{C,j}$ before we construct it.

\begin{lemmaE}[Representation Depth]
	\label{lem:representation-depth}
	For a universal constant $\RepDepthConsT>0$, the canonical binary realisation $\RepCircuit{C,j}$ of $\RepFunction{C,j}$ is a uniform Boolean circuit of depth at most $\RepDepthConsT\cdot\EvaluationDepth\cdot\log(2+\PartyCount h)$ and size polynomial in $|C|$ and the supported parameters, where $h=\SecretDim\lceil\log_2q\rceil+2\lambda$ and $\EvaluationDepth=d+\StreamDepth+1$. In particular, its depth is $\bigO(\EvaluationDepth\cdot\log(2+\PartyCount h))$.
\end{lemmaE}

\begin{deferproof}{lem:representation-depth}
	We bound the depth of each modular inner product and count the successive products along a longest dependency chain.

	For $\ell_q=\log_2q$ and $h=\SecretDim\ell_q+2\lambda$, we represent each residue $z$ by its $\ell_q$ low-order bits and compute all $M$ products $(b\wedge z[0],\dots,b\wedge z[\ell_q-1])$ in one AND layer. Starting from $M_0=M$, we group the $M_r\geq3$ summands into disjoint triples and retain any remainder. For each triple $(x,y,z)$, we compute the bitwise xor $s$ and majority $c$ in parallel and shift $c$ by wiring~\cite{W64b}. Since $x+y+z=s+2c\PMod{2^{\ell_q}}$, each constant-depth layer preserves the sum. With $b_r=M_r\bmod3$, we obtain
	\begin{align*}
		M_{r+1}&=2\floor{M_r/3}+(M_r\bmod3),\\
		M_{r+1}-2&=\frac23(M_r-2)+\frac{b_r-2}{3}
		\leq\frac23(M_r-2)\leq(2/3)^{r+1}(M-2).
	\end{align*}
	After at most $\ceil{\log_{3/2}(\max\{1,M-2\})}$ layers, at most three summands remain, and at most two remain after one more layer. Every layer has constant depth, so this phase has depth at most $c_{\Lbl{cs}}(1+\log(2+M))$ for a universal constant $c_{\Lbl{cs}}$.

	We add the remaining words with one uniform polynomial-size parallel-prefix adder of depth at most $c_{\Lbl{add}}\log(2+\ell_q)$~\cite{JACM:LadFis80} and reduce the result modulo $2^{\ell_q}=q$ by discarding the final carry. Since the matrix dimensions give $M\leq c_0(1+\PartyCount h)$ and $\ell_q\leq h$, we bound the depth of one inner product by
	\[
		1+c_{\Lbl{cs}}(1+\log(2+M))+c_{\Lbl{add}}\log(2+\ell_q)
		\leq c_{\Lbl{ip}}\log(2+\PartyCount h),
	\]
	where the constants are independent of $C$ and all supported parameters.

	By~\cref{thm:mkfhe-component}, expansion and each Boolean gate require at most $c_{\Lbl{op}}$ modular matrix products and additions in sequence. In the rate-one circuit from~\cref{lem:rate-one-mkfhe}, which has depth at most $\EvaluationDepth$ by~\cref{itm:rate-one-circuit}, we run independent operations and all gates at each level in parallel. Thus, the depth is at most $c_{\Lbl{layer}}\EvaluationDepth\log(2+\PartyCount h)$ with $c_{\Lbl{layer}}=c_{\Lbl{op}}c_{\Lbl{ip}}$. For noiseless encryption, we multiply fixed gadget entries by server bits in one additional AND layer. Since $\EvaluationDepth\geq1$ and $\log(2+\PartyCount h)\geq1$, we include this layer in the bound by taking $\RepDepthConsT\geq c_{\Lbl{layer}}+2$.

	The sole nonzero coordinate of $\mathbf{u}$ equals $q/2=2^{\ell_q-1}$ and has a single nonzero bit, so the public selector $\mathbf{d}=\bfG^{-1}(\mathbf{u})$ has Hamming weight one. Thus, we need only wiring to select the column $\mathbf{C}^{\star}_o\cdot\mathbf{d}$, project onto block $j$ and reorder coordinates for $\RepFunction{C,j}$.

	Since each reduction layer uses $\bigO(M_r\ell_q)$ gates, we need $\bigO(M\ell_q\log(2+M))$ gates for all carry-save layers of one inner product. By~\cref{thm:mkfhe-component}, the matrix dimensions and operation counts are polynomial in $|C|$ and the parameters, so the whole circuit has polynomial size. The circuit is also uniform because a deterministic polynomial-time machine enumerates all product gates, triples, prefix networks and output wiring from $(C,\lambda,\PartyCount,\SecretDim,\ell_q)$ alone.
\end{deferproof}

\subsection{The Protocol}

We fix $\RepDepthConsT$ as in \cref{lem:representation-depth}, and among the public parameters are a power-of-two modulus $q$, the public $\MKFHE$ error bound $\MkfheEvalBound$ from \cref{lem:mkfhe-evaluated-noise}, and a flooding width defined as the power of two
\begin{align}
	\FloodWidth
	 & =
	2^{\left\lceil\log_2\max\Set{1,\MkfheEvalBound}\right\rceil+\lambda+2}.
	\label{eq:flood-width}
\end{align}
We sample each flood uniformly from the centred interval $\FloodSet=[-\FloodWidth,\FloodWidth)\cap\ZZ$. By \cref{eq:flood-width}, $\FloodWidth$ exceeds $\MkfheEvalBound$ by a factor of at least $2^{\lambda+2}$. The smudging loss is negligible since a uniform integer in $[-B,B)$ and its shift by $e$ have statistical distance $\abs{e}/(2B)$ by \cref{lem:bounded-shift}. To keep the accumulated noise within one rounding cell, we require
\begin{align}
	4\cdot\left(\MkfheEvalBound+(\PartyCount+1)\cdot\FloodWidth\right) & <q.
	\label{eq:reconstruction-margin}
\end{align}
The flooding $\PRF$ has output length $\FloodOutputLength=\log_2(2\cdot\FloodWidth)$ and the mask $\PRF$ has output length $\MaskOutputLength=\log_2q$. We read these outputs bijectively as elements of $\FloodSet$ and $\ZZ_q$, and both families accept inputs of variable length, as \cref{def:prf} allows. Let $\EvaluationContext{C}{o}\in\bits^{*}$ be the injective, prefix-free self-delimiting encoding of the ordered public-encoding tuple, the canonical description of $C$, and the output coordinate $o$. This encoding has no padding to a setup-fixed length. Determinism makes repeated evaluations reuse the same values, while injectivity makes distinct contexts distinct oracle queries and lets every party derive the same $\theta$ for pairwise cancellation.

We use $\MKFHESecretBlock$ to extract the distinguished secret block from $\sk_i$, and for every client $j$, the deterministic public compiler $\RepCompile$ constructs $\RepFunction{C,j}$ and its canonical binary realisation $\RepCircuit{C,j}$. The compiler reads only the $\MKFHE$ public keys and rate-one encodings; it does not read an $\OTE$ hash, $\OTE$ encoding, or $\AHMAC$ evaluation key.

We fix the circuit sequence before setup, and all $\MKFHE$ values are independent of the $\AHMAC$ setup coins. Thus, $\RepFunction{C,j}$ satisfies the independence hypothesis in \cref{itm:ahmac-external-correctness}.

We retain each party's private state from input preparation for all subsequent evaluations.

The family dimensions, the common secret dimension, and the modulus come from the deterministic schedule $\funct{params}(\lambda,\familyparam)$ of \cref{lem:parameter-feasibility}, which fixes them before any key is sampled.

\begin{constructionbox}[fontupper=\BoxTextSize]{Reusable $(n+1)$-Party $\RSMS$}{rsms}
	\subparhead{$\crs\sample\RsmsSetup(\unary{\lambda},\unary{\familyparam})$}
	With a common modulus and secret dimension, we compose the components without converting representations.
	\begin{itemize}
		\item We set $(\ServerDim,\ShortDim,\PartyCount,\OutputDim,d,\SecretDim,q)\gets\funct{params}(\lambda,\familyparam)$ and $\EvaluationDepth\gets d+\StreamDepth+1$.
		\item We set $h\gets\SecretDim\lceil\log_2q\rceil+2\lambda$ and $\AhmacDepth\gets\lceil\RepDepthConsT\cdot\EvaluationDepth\cdot\log(2+\PartyCount h)\rceil$, and we instantiate the $\AHMAC$, $\MKFHE$, and tensor initialiser for $(\lambda,\EvaluationDepth,\AhmacDepth,\PartyCount,\ServerDim,\SecretDim,q)$.
		\item We sample $\pp_{\Lbl{mk}}\sample\MkfheSetup(\unary{\lambda},\unary{\EvaluationDepth})$ and $\OteKey\sample\OteSetup(\unary{\lambda})$.
		\item We output $\crs\gets(\familyparam,\pp_{\Lbl{mk}},\OteKey,\ServerDim,\ShortDim,\PartyCount,\OutputDim,d,\EvaluationDepth,\SecretDim,q,\AhmacDepth,\MkfheEvalBound,\FloodWidth,\StreamPrf,\MaskPrf,\FloodPrf)$.
	\end{itemize}

	\subparhead{$(\PublicEncoding{i},\PreState{i},(\ChannelMessage{i}{j})_{j>i})\sample\RsmsEncode(\crs,i,\mathbf{x}_i)$}
	The encoding procedure for party $i$ depends on its role because only clients hold $\MKFHE$ keys.
	\begin{itemize}
		\item We read the parameters from $\crs$, check the input domain, and sample $\FloodSeed{i}\sample\FloodPrfGen(\unary{\lambda})$.
		\item If $i=0$, we sample $(h_0,\psi_0)\sample\OTEHash(\OteKey,\mathbf{x}_0)$. For every $j\in[\PartyCount]$, we independently sample $\PairSeed{0}{j}\sample\MaskPrfGen(\unary{\lambda})$ and set $\ChannelMessage{0}{j}\gets\PairSeed{0}{j}$. We output $\PublicEncoding{0}\gets h_0$ and $\PreState{0}\gets(\mathbf{x}_0,\psi_0,\FloodSeed{0},(\PairSeed{0}{j})_{j\in[\PartyCount]})$.
		\item If $i\in[\PartyCount]$, we generate its $\MKFHE$ key pair and extract the distinguished secret block by setting
		      \[
			      (\sk_i,\pk_i)\sample\MkfheKeyGen(\pp_{\Lbl{mk}})
			      \text{ and }
			      \mathbf{s}_i\gets\MKFHESecretBlock(\sk_i).
		      \]
		\item If $i\in[\PartyCount]$, we sample $(\RateBody{i},\RateCipher{i})\sample\MKFHERateEnc(\pk_i,\mathbf{x}_i)$.
		\item If $i\in[\PartyCount]$, we sample
		      \begin{align*}
			      (\mathbf{s}_{i,0},\MacSecret{i},\MacEvalKey{i})
			       & \sample\AhmacSetup(\unary{\lambda},\unary{\AhmacDepth},\mathbf{s}_i), \\
			      (E_i,\phi_i)
			       & \sample\OteEnc(\OteKey,\mathbf{s}_{i,0}).
		      \end{align*}
		      We output $\PublicEncoding{i}\gets(\pk_i,\RateBody{i},\RateCipher{i},\MacEvalKey{i},E_i)$.
		\item If $i\in[\PartyCount]$, then for every $j>i$ we independently sample $\PairSeed{i}{j}\sample\MaskPrfGen(\unary{\lambda})$ and set $\ChannelMessage{i}{j}\gets\PairSeed{i}{j}$. We retain $\PreState{i}\gets(\sk_i,\MacSecret{i},\phi_i,\FloodSeed{i},(\PairSeed{i}{j})_{j>i})$.
	\end{itemize}

	\subparhead{$\OutputMessage{i}\gets\RsmsEval(\crs,(\PublicEncoding{j})_{j=0}^{\PartyCount},C,i,\LocalState{i})$}
	\begin{itemize}
		\item We check that $i\in\{0,\dots,\PartyCount\}$ and $C\in\mathcal{C}_{\familyparam}$, read the public encodings, and compute \[
			      (\RepFunction{C,j},\RepCircuit{C,j})_{j\in[\PartyCount]}\gets\RepCompile\left(\pp_{\Lbl{mk}},(\pk_j,\RateBody{j},\RateCipher{j})_{j\in[\PartyCount]},C\right).
		      \]
		\item If $i=0$, then for every $j\in[\PartyCount]$ we compute $\mathbf{v}_j\gets\OTEHashEval(\OteKey,E_j,\psi_0)$ and
		      \[
			      \EvaluatedTag{j}
			      \gets
			      \AhmacVectorEvalTag(\MacEvalKey{j},\RepFunction{C,j},\mathbf{x}_0,(\mathbf{v}_j[a])_{a\in[\ServerDim]}).
		      \]
		      We set $\RawShare{0}\gets\sum_{j=1}^{\PartyCount}\BlockContract{}{\EvaluatedTag{j}}$.
		\item If $i\in[\PartyCount]$, we compute $\mathbf{w}_i\gets\OTEEncEval(\OteKey,h_0,\phi_i)$ and set $\InitKey{i}{a}\gets-\mathbf{w}_i[a]$ for every $a\in[\ServerDim]$. We then compute
		      \[
			      \EvaluatedKey{i}
			      \gets
			      \AhmacVectorEvalKey(\MacSecret{i},\MacEvalKey{i},\RepFunction{C,i},(\InitKey{i}{a})_{a\in[\ServerDim]})
		      \]
		      and set $\RawShare{i}\gets-\BlockContract{}{\EvaluatedKey{i}}$.
		\item For every $o\in[\OutputDim]$, we set $\theta\gets\EvaluationContext{C}{o}$ and compute
		      \[
			      \OutputMessage{i}[o]
			      \gets
			      \RawShare{i}[o]
			      +\FloodPrfEval(\FloodSeed{i},\theta)
			      +\sum_{j>i}\MaskPrfEval(\PairSeed{i}{j},\theta)
			      -\sum_{j<i}\MaskPrfEval(\PairSeed{j}{i},\theta)
			      \PMod q.
		      \]
	\end{itemize}

	\subparhead{$\ReconstructedOutput\gets\RSMSReconstruct(\crs,(\OutputMessage{i})_{i=0}^{\PartyCount})$}
	\begin{itemize}
		\item We check that $\OutputMessage{i}\in\ZZ_q^{\OutputDim}$ for every $i\in\{0,\dots,\PartyCount\}$.
		\item We output $\ReconstructedOutput\gets\RoundBit(\sum_{i=0}^{\PartyCount}\OutputMessage{i})$.
	\end{itemize}
\end{constructionbox}

Each party computes its outgoing messages before it receives any message, and after simultaneous delivery, party $i$ sets $\LocalState{i}\gets(\PreState{i},(\ChannelMessage{j}{i})_{j<i})$. We use one simultaneous input round and one simultaneous public round per circuit.

\subsection{Algebraic Reconstruction}

The reconstruction argument is purely algebraic, so we reuse it with cyclic authentication in place of the levelled $\AHMAC$ in the depth-unbounded construction.

\begin{lemmaE}[Raw Reconstruction]
	\label{lem:raw-reconstruction}
	Fix an output coordinate $o$, and suppose that for every client $j\in[\PartyCount]$ and every $b\in[\SecretDim]$ the evaluated tags and keys satisfy
	\begin{align}
		\EvaluatedTag{j}[o,b]
		 & =\mathbf{r}_{o,j}(\mathbf{x}_0)[b]\cdot\mathbf{s}_j
		+\EvaluatedKey{j}[o,b]
		\PMod q.
		\label{eq:authenticated-representation}
	\end{align}
	Let $\RawShare{0}=\sum_{j=1}^{\PartyCount}\BlockContract{}{\EvaluatedTag{j}}$ and $\RawShare{j}=-\BlockContract{}{\EvaluatedKey{j}}$ for every $j\in[\PartyCount]$, and let $\mathbf{r}_o(\mathbf{x}_0)$ and $\JointSecret$ stack the blocks $\mathbf{r}_{o,j}(\mathbf{x}_0)$ and $\mathbf{s}_j$ in client order. Then
	\begin{align}
		\sum_{i=0}^{\PartyCount}\RawShare{i}[o]
		 & =\left\langle\mathbf{r}_o(\mathbf{x}_0),\JointSecret\right\rangle
		\PMod q.
		\label{eq:raw-reconstruction}
	\end{align}
\end{lemmaE}

\begin{deferproof}{lem:raw-reconstruction}
	We take entry $b$ of block $b$ to pair each representation coordinate with the matching secret coordinate. The key terms cancel because the server and client shares have opposite signs. By~\cref{eq:block-contraction} and then by entry $b$ of~\cref{eq:authenticated-representation}, we have
	\begin{align*}
		\sum_{i=0}^{\PartyCount}\RawShare{i}[o]
		 & =\sum_{j=1}^{\PartyCount}\sum_{b=1}^{\SecretDim}
		\left(\EvaluatedTag{j}[o,b][b]-\EvaluatedKey{j}[o,b][b]\right)
		=\sum_{j=1}^{\PartyCount}\sum_{b=1}^{\SecretDim}
		\mathbf{r}_{o,j}(\mathbf{x}_0)[b]\cdot\mathbf{s}_j[b]
		\PMod q.
	\end{align*}
	We stack both vectors in the same client order with blocks of size $\SecretDim$, so the double sum is the inner product $\langle\mathbf{r}_o(\mathbf{x}_0),\JointSecret\rangle$.
\end{deferproof}

\subsection{The Output Layer}\label{subsec:output-layer}

We use the same output layer in both constructions and remove it first in both security proofs, so we prove its two properties once. For context $\theta$, party $i$ publishes
\begin{align}
	d_{i,\theta}
	 & =\alpha_{i,\theta}+\eta_{i,\theta}
	+\sum_{j>i}r_{i,j,\theta}-\sum_{j<i}r_{j,i,\theta}
	\PMod q,
	\label{eq:output-message}
\end{align}
where $\alpha_{i,\theta}$ is its raw share, $\eta_{i,\theta}$ is its flood, and $r_{i,j,\theta}$ is the mask on edge $\Set{i,j}$. For $\theta=\EvaluationContext{C_r}{o}$, the message and raw share are coordinate $o$ of $\OutputMessage{i,r}$ and $\RawShare{i,r}$, respectively. Each mask appears in two messages, once with each sign, so the masks cancel when we sum over all parties,
\begin{align}
	\sum_{i=0}^{\PartyCount}
	\left(\sum_{j>i}r_{i,j,\theta}-\sum_{j<i}r_{j,i,\theta}\right)
	 & =\sum_{0\leq i<j\leq\PartyCount}r_{i,j,\theta}-\sum_{0\leq i<j\leq\PartyCount}r_{i,j,\theta}
	=0\PMod q.
	\label{eq:mask-cancellation}
\end{align}
Restricted to a set of parties, the mask contributions of the edges inside that set are uniform subject to this zero sum.

\begin{lemmaE}[Incidence Randomisation]
	\label{lem:incidence-randomization}
	Let $H$ be a set with $|H|\geq2$. Assign an independent uniform value $r_{i,j}\sample\ZZ_q$ to every edge $\Set{i,j}$ of the complete graph on $H$, orienting the edge from the smaller index to the larger index. For $i\in H$, define $z_i=\sum_{j>i}r_{i,j}-\sum_{j<i}r_{j,i}$. Then $(z_i)_{i\in H}$ is uniform on $\mathcal{Z}_H=\Set{\mathbf{z}\in\ZZ_q^H\mid\sum_{i\in H}z_i=0}$.
\end{lemmaE}

\begin{deferproof}{lem:incidence-randomisation}
	The map $\mathbf{B}\colon\mathbf{r}\mapsto\mathbf{z}$ is linear, and its image lies in $\mathcal{Z}_H$ since the mask contributions sum to zero. To prove that every vector in $\mathcal{Z}_H$ has a preimage, we use the signs in~\cref{eq:mask-cancellation}. Given $\mathbf{z}\in\mathcal{Z}_H$, we choose a root $r\in H$, set every edge not incident to $r$ to zero and put
	\[
		r_{i,r}=\mathbf{z}[i]\quad\text{if }i<r,
		\qquad
		r_{r,i}=-\mathbf{z}[i]\quad\text{if }r<i.
	\]
	For each nonroot vertex $i$, only the edge to the root contributes, and its contribution is $\mathbf{z}[i]$ under either orientation. By the zero-sum condition, the root receives $-\sum_{i\neq r}\mathbf{z}[i]=\mathbf{z}[r]$, so $\mathbf{B}$ maps onto $\mathcal{Z}_H$. Each preimage $\mathbf{B}^{-1}(\mathbf{z})$ is a coset of $\ker(\mathbf{B})$, so a uniform $\mathbf{r}$ maps to each $\mathbf{z}\in\mathcal{Z}_H$ with probability $\abs{\ker(\mathbf{B})}/q^{\binom{|H|}{2}}$.
\end{deferproof}

We write $\calT\subseteq\mathcal{I}=\{0,\dots,\PartyCount\}$ for the set of corrupted parties and assume that its honest complement $\calH$ is nonempty. For the first honest party, we write $i^{\star}=\min\calH$. The flooding $\PRF$ has range $[-W,W)\cap\ZZ$ for a power of two $W$. For each edge $\Set{i,j}$, we choose a key for a pair $\PRF$. To compute its mask at $\theta$, we evaluate the function at the label $m(\theta)$ for a public injective map $m$. We convert the result to an element of $\ZZ_q$ through a fixed map that preserves uniformity.

An \emph{output-layer sampler} $\LayerSampler$ is a $\PPT$ algorithm with oracle access to the pair functions $F_{i,j}$ on honest--honest edges. It queries them only outside the image of $m$ and returns
\begin{itemize}
	\item a view $V$ that contains the flooding keys of the corrupted parties and the pair keys of every edge incident to a corrupted party,
	\item a set $\Theta$ of $\ContextCount$ distinct contexts with bits $(\mu_{\theta})_{\theta\in\Theta}$, and
	\item raw shares $\alpha_{i,\theta}\in\ZZ_q$ for every $i\in\mathcal{I}$ and $\theta\in\Theta$, where the raw shares of corrupted parties are functions of $V$.
\end{itemize}
In the \emph{real layer} $\OutputLayer{\Lbl{real}}$, we sample a flooding key for each honest party and a pair key for each honest--honest edge. Next, we run $\LayerSampler$ with the real pair functions as oracles and compute each message by~\cref{eq:output-message}, where $\eta_{i,\theta}$ is the value of the flooding $\PRF$ of party $i$ at $\theta$. We return $V$ with all messages.

In the \emph{affine layer} $\OutputLayer{\Lbl{aff}}$, we run $\LayerSampler$ with independent lazy random functions as oracles and compute the corrupted messages as in $\OutputLayer{\Lbl{real}}$. For the honest floods, we sample $\eta_{i,\theta}\sample[-W,W)\cap\ZZ$ for $i\in\calH$. At each $\theta$, we sample the honest messages uniformly from the affine set
\begin{align}
	\Set{(d_i)_{i\in\calH}\in\ZZ_q^{\calH}
		\mid
		\sum_{i\in\calH}d_i=\mu_{\theta}\cdot q/2+\sum_{i\in\mathcal{I}}\eta_{i,\theta}-\sum_{i\in\calT}d_{i,\theta}},
	\label{eq:honest-affine-sum}
\end{align}
where we draw $d_{i,\theta}$ uniformly for $i\in\calH\setminus\{i^{\star}\}$ and solve for $d_{i^{\star},\theta}$. Thus, we need no honest raw share in the affine layer. In both layers, we reuse the same function values for each occurrence of $\theta$, so all positions with that context in the circuit sequence carry the same message.

\begin{lemmaE}[Output Layer]
	\label{lem:output-layer}
	Let $B\geq0$ be an integer, let $W=2^{\lceil\log_2\max\{1,B\}\rceil+\lambda+2}$, and assume $4(B+(\PartyCount+1)W)<q$.
	\begin{enumerate}
		\item\label{itm:output-layer-correctness} If $\sum_{i\in\mathcal{I}}\alpha_{i,\theta}=\mu_{\theta}\cdot q/2+e_{\theta}\PMod q$ with $\abs{e_{\theta}}\leq B$ and every flood lies in $[-W,W)$, then $\RoundBit(\sum_{i\in\mathcal{I}}d_{i,\theta})=\mu_{\theta}$ for all masks.
		\item\label{itm:output-layer-simulation} Let $\mathcal{G}$ be an event determined by the coins of $\LayerSampler$ and its oracle answers, on which $\sum_{i\in\mathcal{I}}\alpha_{i,\theta}=\mu_{\theta}\cdot q/2+e_{\theta}\PMod q$ with $\abs{e_{\theta}}\leq B$ at every $\theta\in\Theta$, and suppose that $\Prob[\neg\mathcal{G}]\leq\epsilon_{\mathcal{G}}$ when the oracles of $\LayerSampler$ are independent lazy random functions. Then every $\PPT$ distinguisher $\advB$ satisfies
		      \[
			      \abs{\Prob[\advB(\OutputLayer{\Lbl{real}})=1]-\Prob[\advB(\OutputLayer{\Lbl{aff}})=1]}
			      \leq\abs{\calH}\cdot\epsilon_{\Lbl{prf,fl}}
			      +\binom{\abs{\calH}}{2}\cdot\epsilon_{\Lbl{prf,pair}}
			      +\ContextCount\cdot\frac{B}{2W}
			      +\epsilon_{\mathcal{G}},
		      \]
		      where $\epsilon_{\Lbl{prf,fl}}$ and $\epsilon_{\Lbl{prf,pair}}$ are the advantages of the flooding and pair $\PRF$ reductions in the proof, and $B/(2W)\leq2^{-\lambda-3}$.
	\end{enumerate}
\end{lemmaE}

\begin{deferproof}{lem:output-layer}
	The masks cancel, so correctness holds as long as the combined error and floods stay within one rounding cell. For simulation, we make the honest floods and honest--honest masks truly random and absorb the bounded error into one honest flood. We then derive the affine distribution by~\cref{lem:incidence-randomization}.

	\subparhead{Correctness} By~\cref{eq:mask-cancellation}, the messages sum to $\mu_{\theta}\cdot q/2+z$ with $z=e_{\theta}+\sum_{i\in\mathcal{I}}\eta_{i,\theta}$. The triangle inequality and the margin imply that $\abs{z}\leq B+(\PartyCount+1)W<q/4$. We can use any integer lift in place of the centred lift in $\RoundBit$, so we choose $\mu_{\theta}\cdot q/2+z$ and get
	\[
		\RoundBit\left(\mu_{\theta}\cdot\frac q2+z\right)
		=\floor{\mu_{\theta}+\frac{2z}{q}+\frac12}
		=\mu_{\theta}\PMod2,
	\]
	because $0<2z/q+1/2<1$.

	\subparhead{Floods} In $\OutputLayer{1}$, we start from $\OutputLayer{\Lbl{real}}$ and replace each honest party's flooding function by an independent lazy random function into $[-W,W)\cap\ZZ$. We apply~\cref{lem:hybrid-argument} with $k=\abs{\calH}$ and the $\PRF$ game of the flooding family. For $u\in[k]$, the reduction queries its oracle once per distinct context and saves the answer as the $u$th honest party's flood. It uses lazy random functions for the first $u-1$ honest parties and real keys for all later honest parties. The reduction samples everything else itself, so the total advantage is at most $\abs{\calH}\cdot\epsilon_{\Lbl{prf,fl}}$.

	\subparhead{Masks} In $\OutputLayer{2}$, we also replace each honest--honest pair function by an independent lazy random function for both the oracles of $\LayerSampler$ and the masks. We keep the real function on every edge incident to a corrupted party since its key lies in $V$. For this replacement, we apply~\cref{lem:hybrid-argument} with $k=\binom{\abs{\calH}}{2}$ and the $\PRF$ game of the pair family. At the $u$th honest--honest edge, the reduction uses lazy random functions on earlier edges and real keys on later edges. It forwards both the queries of $\LayerSampler$ on that edge and the mask queries $m(\theta)$ to its oracle and saves the answers for repeated queries. The total advantage is at most $\binom{\abs{\calH}}{2}\cdot\epsilon_{\Lbl{prf,pair}}$, and nothing changes when $\abs{\calH}=1$.

	In $\OutputLayer{2}$, the honest--honest masks are uniform, mutually independent and independent of the output of $\LayerSampler$ since $m$ is injective and $\LayerSampler$ never queries its image.

	\subparhead{Error Absorption} For each $\theta\in\Theta$, we define the error $e_{\theta}=\CenterLift{q}{\sum_{i\in\mathcal{I}}\alpha_{i,\theta}-\mu_{\theta}\cdot q/2}$ and can bound it only on $\mathcal{G}$. No reduction can test $\mathcal{G}$ because the event depends on secret material. For this reason, we set $\bar e_{\theta}=e_{\theta}$ on $\mathcal{G}$ and $\bar e_{\theta}=0$ elsewhere, so that $\abs{\bar e_{\theta}}\leq B$ in every execution. In $\OutputLayer{3}$, we replace $\eta_{i^{\star},\theta}$ by $\eta_{i^{\star},\theta}-\bar e_{\theta}$ in the message of $i^{\star}$ at every $\theta$.

	We change one context at a time and condition on every value except the honest flood $\eta_{i^{\star},\theta}$. This fixes the shift $\bar e_{\theta}$ since $\mathcal{G}$ and the raw shares depend only on the coins and oracle answers of $\LayerSampler$. The flood $\eta_{i^{\star},\theta}$ remains uniform on $[-W,W)$. Given the conditioned values, the output is a deterministic function of this flood. Thus, we apply~\cref{lem:bounded-shift} with half-width $W$ and a shift of absolute value $\abs{\bar e_{\theta}}\leq B\leq2W$ to bound each step by $B/(2W)$ and obtain $\StatDistValue(\OutputLayer{2},\OutputLayer{3})\leq\ContextCount\cdot B/(2W)$. By the definition of $W$, we have $W\geq2^{\lambda+2}\max\{1,B\}$ and hence $B/(2W)\leq2^{-\lambda-3}$.

	\subparhead{Affine Resampling} We fix $\theta$ and condition on the output of $\LayerSampler$ and its oracle answers, on all floods, and on the masks of edges incident to a corrupted party, leaving the honest--honest masks unconditioned. On $\mathcal{G}$, mask cancellation and the shift give
	\[
		\sum_{i\in\mathcal{I}}d_{i,\theta}
		=\mu_{\theta}\cdot\frac q2+e_{\theta}+\sum_{i\in\mathcal{I}}\eta_{i,\theta}-e_{\theta}
		=\mu_{\theta}\cdot\frac q2+\sum_{i\in\mathcal{I}}\eta_{i,\theta}
		\PMod q,
	\]
	so the honest messages lie in the set in~\cref{eq:honest-affine-sum}. We write their vector as the sum of a fixed offset (raw shares, shifted floods and boundary masks) and the honest--honest mask contributions. If $\abs{\calH}=1$, these contributions vanish and the sum determines the single honest message. For $\abs{\calH}\geq2$, we know by~\cref{lem:incidence-randomization} that the contribution vector is uniform on $\mathcal{Z}_{\calH}$, so the honest messages are uniform on the set in~\cref{eq:honest-affine-sum}.

	Distinct contexts use disjoint random-function values, so the conditional distributions are independent across contexts and agree with those in $\OutputLayer{\Lbl{aff}}$, where the honest floods are also uniform. Thus, the layers agree on $\mathcal{G}$. Since the oracles of $\LayerSampler$ are random functions in $\OutputLayer{3}$, we obtain $\StatDistValue(\OutputLayer{3},\OutputLayer{\Lbl{aff}})\leq\Prob[\neg\mathcal{G}]\leq\epsilon_{\mathcal{G}}$. We conclude by adding the four bounds.
\end{deferproof}

\subsection{Correctness and Static Semi-Honest Security}

With the output layer in hand, we reduce correctness to component correctness and security to simulation of the tensor, authentication and encryption values.

\begin{theoremE}[Correctness]
	\label{thm:rsms-correctness}
	The protocol in \cref{alg:rsms} is correct for polynomially many circuits fixed before setup, except with negligible probability.
\end{theoremE}

\begin{deferproof}{thm:rsms-correctness}
	Once the component relations hold, reconstruction is exact, so we count only tensor, authentication and homomorphic encryption failures.

	Let $\mathcal{F}_{\Lbl{init}}$ be the event that a tensor relation in~\cref{eq:tensor-initialization} fails, which occurs with probability at most $\epsilon_{\Lbl{init}}(\lambda)$ by~\cref{thm:tensor-initialization}. For circuit $r\in[t]$, let $\mathcal{F}_{\Lbl{mac},r,j}$ be the event that any of client $j$'s $\OutputDim\SecretDim$ authentication coordinates fails. We bound its probability by $\epsilon_{\Lbl{mac}}(\lambda)$ for the whole vector using the arithmetic form of~\cref{thm:ahmac-component} in~\cref{rem:ahmac-arithmetic}. Let $\mathcal{F}_{\Lbl{mk},r,o}$ denote failure of~\cref{eq:mkfhe-linear-decryption} at output $o$, with probability at most $\epsilon_{\Lbl{mk}}(\lambda)$ by~\cref{thm:mkfhe-component}.

	If none of these events occurs, the tensor shares have the form $\mathbf{x}_0[a]\cdot\mathbf{s}_{j,0}+\InitKey{j}{a}$ required for $\AHMAC$ correctness. Thus, we obtain~\cref{eq:authenticated-representation} by vector evaluation, and by~\cref{lem:raw-reconstruction,eq:mkfhe-linear-decryption} we have
	\[
		\sum_{i=0}^{\PartyCount}\RawShare{i}[o]
		=\mu_o\cdot q/2+e_o\PMod q,
		\qquad
		\abs{e_o}\leq\MkfheEvalBound,
	\]
	with $\mu_o=C_o(\mathbf{x}_0,\dots,\mathbf{x}_{\PartyCount})$. Every flood lies in $\FloodSet$, and by~\cref{eq:flood-width,eq:reconstruction-margin} we meet the parameter hypotheses of~\cref{lem:output-layer} with $B=\MkfheEvalBound$. Thus, by~\cref{itm:output-layer-correctness}, we recover $\mu_o$. By a union bound over $t$ circuits, the failure probability is at most
	\[
		\epsilon_{\Lbl{corr}}(\lambda)
		\cqq\epsilon_{\Lbl{init}}(\lambda)
		+t\PartyCount\cdot\epsilon_{\Lbl{mac}}(\lambda)
		+t\OutputDim\cdot\epsilon_{\Lbl{mk}}(\lambda)
		=\negl(\lambda).
	\]
	The tensor event covers every client and server coordinate, and each vector-valued $\AHMAC$ event covers all $\OutputDim\SecretDim$ arithmetic coordinates. Repeated circuits reuse the same $\PRF$ values, so the union covers the whole execution.
\end{deferproof}

\begin{theoremE}[Static Security]
	\label{thm:rsms-security}
	Assume plain $\LWE$ with a subexponential modulus-to-noise ratio. The protocol in \cref{alg:rsms} has the following properties for honestly generated keys and every polynomial circuit tuple fixed independently of setup.
	\begin{enumerate}
		\item\label{itm:rsms-security-simulation} It satisfies the static semi-honest simulation requirement in \cref{def:reusable-multiparty-sms}.
		\item\label{itm:rsms-security-input-hiding} It satisfies the marginal input-hiding experiment in \cref{fig:sms-input-hiding-experiment}, adaptively in the challenge inputs and selectively in the challenge index and family parameter.
	\end{enumerate}
\end{theoremE}

\begin{deferproof}{thm:rsms-security}
	We first remove the output layer by~\cref{lem:output-layer} so that no honest message uses an honest raw share. Only then can we simulate the honest tensor and authentication values, followed by the honest rate-one encodings. We need this order because $\mathbf{s}_j$ is both the $\MKFHE$ secret block of client $j$ and the terminal key of its $\AHMAC$, and $E_j$ encodes the input secret $\mathbf{s}_{j,0}$ that $\AHMAC$ setup derives from $\mathbf{s}_j$.

	\subparhead{Simulation} Let $\calT$ be the static corruption set and $\calH=\mathcal{I}\setminus\calT$ the set of honest parties. If $\calH$ is empty, the simulator receives every input and reproduces the execution, so we assume that $\calH\neq\emptyset$. We write $\Theta$ for the set of distinct contexts $\EvaluationContext{C_r}{o}$ and set $\ContextCount=\abs{\Theta}$. For $\theta=\EvaluationContext{C_r}{o}$, let $\mu_{\theta}=C_r(\mathbf{x}_0,\dots,\mathbf{x}_{\PartyCount})[o]$. In each hybrid in~\cref{fig:rsms-hybrids}, we derive $\Theta$ from that hybrid's public encodings, recompute every deterministic evaluation after each encoding change and return the transcript of~\cref{def:reusable-multiparty-sms}.

	\begin{figure}[!hbt]
		\centering
		\begin{hybridbox}
			\subparhead{$\RsmsHybrid{0}$} We run the real experiment of \cref{def:reusable-multiparty-sms} with the construction in \cref{alg:rsms}.

			\subparhead{$\RsmsHybrid{1}$} At every $\theta\in\Theta$, we sample \hybchange{the honest floods uniformly from $\FloodSet$ and the honest messages uniformly from the affine set \cref{eq:honest-affine-sum}}. All other values follow $\RsmsHybrid{0}$.

			\subparhead{$\RsmsHybrid{2}$} If the server is honest, we replace its hash by \hybchange{$h_0^{\Lbl{sim}}\sample\OteHashSim(\unary{\lambda},\OteKey)$}. For every honest client $j$, we replace $(E_j,\MacEvalKey{j})$ by \hybchange{$(E_j^{\Lbl{sim}},\MacEvalSim{j})\sample\InitAuthSimSetup(\unary{\lambda},\unary{\AhmacDepth},\OteKey)$}. All other values follow $\RsmsHybrid{1}$.

			\subparhead{$\RsmsHybrid{3}$} For every honest client $j$, we replace its rate-one encoding by \hybchange{$(\RateBody{j}^{0},\RateCipher{j}^{0})\sample\MKFHERateEnc(\pk_j,\mathbf{0}^{\ShortDim})$}. All other values follow $\RsmsHybrid{2}$.
		\end{hybridbox}
		\caption{Hybrids for the bounded-depth $\RSMS$ security proof.}
		\label{fig:rsms-hybrids}
	\end{figure}

	\begin{claim}
		\label{clm:rsms-transitions}
		The hybrids in \cref{fig:rsms-hybrids} satisfy the following.
		\begin{enumerate}
			\item\label{itm:rsms-step-output} $\RsmsHybrid{0}$ and $\RsmsHybrid{1}$ differ by at most $\epsilon_{\Lbl{corr}}(\lambda)+\abs{\calH}\cdot\epsilon_{\Lbl{prf,fl}}(\lambda)+\binom{\abs{\calH}}{2}\cdot\epsilon_{\Lbl{prf,pair}}(\lambda)+\ContextCount\cdot\MkfheEvalBound/(2\FloodWidth)$.
			\item\label{itm:rsms-step-tensor} $\RsmsHybrid{1}$ and $\RsmsHybrid{2}$ differ by at most $\epsilon_{\Lbl{init,mac}}(\lambda)=\epsilon_{\Lbl{ote,h}}(\lambda)+\abs{\calH\cap[\PartyCount]}\cdot\epsilon_{\Lbl{pair}}(\lambda)$.
			\item\label{itm:rsms-step-encoding} $\RsmsHybrid{2}$ and $\RsmsHybrid{3}$ differ by at most $\abs{\calH\cap[\PartyCount]}\cdot\RateError(\lambda)$, where $\RateError(\lambda)=2\lambda\cdot\epsilon_{\Lbl{mk}}^{\Lbl{ind}}(\lambda)+2\cdot\epsilon_{\Lbl{prf,str}}(\lambda)$.
			\item\label{itm:rsms-step-ideal} $\RsmsHybrid{3}$ is the output of a $\PPT$ simulator that receives only the corrupted inputs and the prescribed outputs.
		\end{enumerate}
	\end{claim}

	\begin{proof}
		We prove the items in order. In each step, the reduction computes everything outside the replaced values itself, so every gap is the advantage against a single earlier lemma.

		\subparhead{Output Layer} We apply~\cref{lem:output-layer} with $B=\MkfheEvalBound$, $W=\FloodWidth$, the mask $\PRF$ as the pair family and $m$ as the identity on contexts. The sampler $\LayerSampler$ runs setup and computes every encoding except for the honest flooding keys and honest--honest seeds. For every circuit, it computes the tensor shares, the $\AHMAC$ values and the raw shares $\alpha_{i,\theta}=\RawShare{i,r}[o]$. It returns the transcript without output messages as $V$, together with $\Theta$ and $(\mu_{\theta})_{\theta\in\Theta}$. The sampler makes no oracle queries. Each corrupted party computes its raw share from its local state and the public encodings, so the share is a function of $V$.

		We meet the parameter hypotheses by~\cref{eq:flood-width,eq:reconstruction-margin} and take $\mathcal{G}$ to be the event $\mathcal{G}_{\Lbl{corr}}$ that tensor initialisation and all $\AHMAC$ and $\MKFHE$ evaluations of the prescribed circuits succeed. The coins of $\LayerSampler$ determine this event. On this event, the relation in~\cref{itm:output-layer-correctness} holds by the proof of~\cref{thm:rsms-correctness}. By the union bound there, we can take $\epsilon_{\mathcal{G}}=\epsilon_{\Lbl{corr}}(\lambda)$, which is negligible. The real layer corresponds to $\RsmsHybrid{0}$ and the affine layer to $\RsmsHybrid{1}$.

		\subparhead{Tensor and Authentication Values} In $\RsmsHybrid{1}$, no message uses an honest raw share, so the honest private $\OTE$ states and $\AHMAC$ secrets appear in the view only through $h_0$, $E_j$ and $\MacEvalKey{j}$. We replace each client's $E_j$ and $\MacEvalKey{j}$ together. A corrupted server evaluates the public $\AHMAC$ key on tags derived from $E_j$, so both objects appear in the view and share the hidden input secret.

		If the server is honest, we replace $h_0$ by $h_0^{\Lbl{sim}}$ with advantage at most $\epsilon_{\Lbl{ote,h}}(\lambda)$ by adaptive hasher privacy in~\cref{itm:tensor-privacy}. The input sampler generates every other value and retains the corrupted states, client encodings, visible channel messages, input and circuit tuples, and the coins of the affine sampler. We complete both branches with the same polynomial-time computation. If the server is corrupted, this step changes nothing.

		To replace the pairs of the honest clients, we apply \cref{lem:hybrid-argument} with $k=\abs{\calH\cap[\PartyCount]}$ and the game of \cref{lem:joint-tensor-auth-simulation}. We let $\epsilon_{\Lbl{pair}}$ bound the advantage of each reduction to this game in our proof, namely the resulting reduction and the two reductions for input hiding below. For $u\in[k]$, the reduction embeds the challenge pair as $(E_{j_u},\MacEvalKey{j_u})$ for the $u$th honest client $j_u$. It simulates the pairs of earlier honest clients and generates later pairs honestly. The key of client $j_u$, its rate-one encoding, its boundary seeds and the rest of the transcript form auxiliary data independent of the challenge coins, as required by \cref{lem:joint-tensor-auth-simulation}. As public postprocessing, a corrupted server computes its hasher share from the challenge $E_{j_u}$ and $\psi_0$ and evaluates tags with the challenge key.

		\subparhead{Rate-One Encodings} In $\RsmsHybrid{2}$, the secret key of an honest client affects only its rate-one encoding. Indeed, in $\RsmsHybrid{2}$ we simulate its $\OTE$ and $\AHMAC$ values, and no message uses its raw share. We apply~\cref{lem:hybrid-argument} with $k=\abs{\calH\cap[\PartyCount]}$ and the rate-one game of~\cref{itm:rate-one-security}. For $u\in[k]$, the reduction receives the public key of the $u$th honest client $j_u$, submits $(\mathbf{x}_{j_u},\mathbf{0}^{\ShortDim})$ and inserts the returned encoding. It encodes zero for earlier honest clients and the true inputs for later ones. The reduction generates every other key itself and keeps the corrupted secret keys.

		For every key, the reduction uses the same public matrix from the semantic-security setup, and expansion, stream recovery, evaluation and representation extraction are deterministic functions of public values. The remaining computation is thus public postprocessing, and by~\cref{lem:rate-one-mkfhe} the reduction has advantage at most $\RateError(\lambda)$.

		\subparhead{Simulator} The simulator runs $\RsmsHybrid{3}$ using only its inputs, starting with a sample of $\crs$ as in setup. It runs $\RsmsEncode$ on each corrupted input with fresh random coins. For each honest client, the simulator generates an $\MKFHE$ key pair, keeps only the public key, publishes an encoding of $\mathbf{0}^{\ShortDim}$ and samples $(E_j^{\Lbl{sim}},\MacEvalSim{j})$. If the server is honest, the simulator publishes $h_0^{\Lbl{sim}}$.

		On an edge $i<j$ with $i$ corrupted, the seed is a function of the random coins of $i$. The simulator sends this seed to $j$ if $j$ is corrupted. If $i$ is honest and $j$ is corrupted, the simulator samples a fresh seed and sends it to $j$. Seeds on honest--honest edges stay outside the view.

		The simulator evaluates the flooding functions with the corrupted keys, draws the honest floods from $\FloodSet$ and computes every corrupted message from the corrupted state and public encodings. It then samples the honest messages from the set in~\cref{eq:honest-affine-sum} using the prescribed output $\mu_{\theta}=\mathbf{y}_r[o]$. All loops take polynomial time, and each instruction matches the corresponding instruction in $\RsmsHybrid{3}$.
	\end{proof}

	By the triangle inequality over the four items of \cref{clm:rsms-transitions}, every $\PPT$ distinguisher has advantage at most
	\[
		\epsilon_{\Lbl{corr}}(\lambda)
		+\abs{\calH}\cdot\epsilon_{\Lbl{prf,fl}}(\lambda)
		+\binom{\abs{\calH}}{2}\cdot\epsilon_{\Lbl{prf,pair}}(\lambda)
		+\ContextCount\cdot\frac{\MkfheEvalBound}{2\FloodWidth}
		+\epsilon_{\Lbl{init,mac}}(\lambda)
		+\abs{\calH\cap[\PartyCount]}\cdot\RateError(\lambda)
	\]
	between the real and simulated transcripts. Each computational term is negligible even after multiplication by its polynomial factor. In addition, $\MkfheEvalBound/(2\FloodWidth)\leq2^{-\lambda-3}$ by~\cref{lem:output-layer}, so the sum is negligible and we obtain~\cref{itm:rsms-security-simulation}.

	\subparhead{Input Hiding} Marginal input hiding concerns a single encoding and does not follow formally from transcript simulation, so we prove~\cref{itm:rsms-security-input-hiding} directly. For the server, the challenge encoding is the hash $h_0$. We use the adversary and its state as the adaptive input sampler for hasher privacy in~\cref{thm:tensor-initialization}. This sampler may choose its input after receiving $\OteKey$. We treat the remaining computation as a polynomial-time completion and replace each challenge hash by a simulated one, so the gap is at most $2\epsilon_{\Lbl{ote,h}}(\lambda)$.

	When the challenge index is a client $i\in[\PartyCount]$, we use three transitions. First, we replace $(E_i,\MacEvalKey{i})$ jointly by the output of $\InitAuthSimSetup$, with the $\MKFHE$ key and the rate-one encoding as auxiliary input to~\cref{lem:joint-tensor-auth-simulation}. This step comes first because the next reduction samples the simulated pair without the challenge secret key. Next, we exchange the rate-one encoding of $\mathbf{x}^0_i$ for one of $\mathbf{x}^1_i$ by~\cref{lem:rate-one-mkfhe}. Finally, we run the first transition backwards and restore a real pair from a fresh input secret. Together, the three transitions give a gap of at most $2\epsilon_{\Lbl{pair}}(\lambda)+\RateError(\lambda)$. This bound and the server bound are both negligible, so we obtain~\cref{itm:rsms-security-input-hiding} at every challenge index.
\end{deferproof}

\subsection{Parameters and Communication}

\begin{lemmaE}[Parameters]
	\label{lem:parameter-feasibility}
	The component parameters can be selected with the following properties.
	\begin{enumerate}
		\item\label{itm:parameters-margin} The flooding width and common modulus satisfy \cref{eq:flood-width,eq:reconstruction-margin}.
		\item\label{itm:parameters-components} The $\AHMAC$ and $\MKFHE$ dimension and modulus hypotheses hold simultaneously.
		\item\label{itm:parameters-bit-length} Every lattice modulus has polynomial bit length, and every invoked $\LWE$ instance has a subexponential modulus-to-noise ratio in its corresponding secret dimension.
	\end{enumerate}
\end{lemmaE}

\begin{deferproof}{lem:parameter-feasibility}
	We choose the modulus bit length and secret dimension as powers of one parameter to avoid a circular dependence between the noise bound and the modulus.

	\subparhead{Common Modulus} We set $z=\lambda+\EvaluationDepth+\PartyCount+2\geq2$ and take $\varepsilon\in(0,1)$ from~\cref{thm:ahmac-component} and the maximum degree $c_{\Lbl{dim}}$ of the dimension polynomials from~\cref{thm:ahmac-component,thm:mkfhe-component}. Next, we choose an integer $c_q\geq3$ and then an integer $c_s>1/\varepsilon$ with $c_qc_s>2c_{\Lbl{dim}}$. With these exponents, we set $\ell_q=z^{c_q}$, $q=2^{\ell_q}$ and $\SecretDim=\ell_q^{c_s}$. We truncate a polynomial number of discrete Gaussian $\LWE$ errors of polynomial width as in~\cref{subsec:notation}. By the Gaussian tail estimate and a union bound, the statistical distance is negligible and we obtain the error bound $E\leq z^{c_E}$ for a fixed $c_E$. We set $h=\SecretDim\ell_q+2\lambda$, $a=(c_s+1)c_q+2$ and $K=8a+c_E+17$. From $\lambda\leq z\leq\ell_q$, $\PartyCount+1\leq z$ and~\cref{eq:mkfhe-eval-bound} at the compiled depth $\EvaluationDepth$, we obtain
	\begin{align*}
		h+1&\leq\ell_q^{c_s+1}+2\ell_q+1\leq4\ell_q^{c_s+1},\\
		\log_2(h+1)&\leq2+(c_s+1)c_q\log_2z\leq a\log_2z,\\
		\log_2(E+1)&\leq(c_E+1)\log_2z,\qquad \log_2(\PartyCount+1)\leq2\log_2z,\\
		\log_2\MkfheEvalBound
		&=\log_2(h^4+h)+\log_2E+3\EvaluationDepth\log_2(\PartyCount h+1)\\
		&\leq5\log_2(h+1)+\log_2(E+1)\\
		&\quad+3\EvaluationDepth\left(\log_2(\PartyCount+1)+\log_2(h+1)\right)\\
		&\leq(8a+c_E+8)z\log_2z.
	\end{align*}
	Since $z^{c_q-1}/(K\log_2z)$ tends to infinity, for all sufficiently large $\lambda$ we have
	\[
		\lambda+\lceil\log_2(\PartyCount+1)\rceil+\log_2\max\Set{1,\MkfheEvalBound}+6
		\leq Kz\log_2z<\ell_q.
	\]
	Next, we apply~\cref{eq:flood-width} and the inequality $x\leq2^{\lceil\log_2x\rceil}<2x$ for $x>0$ to obtain
	\[
		2^{\lambda+2}\max\Set{1,\MkfheEvalBound}
		\leq\FloodWidth<2^{\lambda+3}\max\Set{1,\MkfheEvalBound}.
	\]
	Together, these bounds establish~\cref{eq:reconstruction-margin} for~\cref{itm:parameters-margin} since
	\begin{align*}
		\MkfheEvalBound&<4\left(\MkfheEvalBound+(\PartyCount+1)\FloodWidth\right)\\
		&<2^{\log_2\max\{1,\MkfheEvalBound\}+\lambda+\log_2(\PartyCount+1)+6}
		<2^{\ell_q}=q.
	\end{align*}

	\subparhead{Component Parameters} For~\cref{itm:parameters-components}, we apply~\cref{lem:representation-depth} with $\EvaluationDepth,\PartyCount\leq z$ and the bound on $\log_2(h+1)$. For fixed constants $c_{\Lbl{rep}},c'_{\Lbl{rep}}$, we obtain
	\[
		\AhmacDepth\leq c_{\Lbl{rep}}\EvaluationDepth\log_2(2+\PartyCount h)
		\leq c'_{\Lbl{rep}}z\log_2z.
	\]
	Thus, for some fixed $c_{\Lbl{bd}}$, we bound both dimension polynomials in $\lambda$ and $\AhmacDepth$ from~\cref{thm:ahmac-component,thm:mkfhe-component} by
	\[
		c_{\Lbl{bd}}(z\log_2z)^{c_{\Lbl{dim}}}\leq z^{c_qc_s}=\SecretDim
	\]
	for sufficiently large $\lambda$, since $c_qc_s>2c_{\Lbl{dim}}$. Since $1\leq E<q$ for sufficiently large $\lambda$ and $c_s>1$, we meet the $\MKFHE$ requirement
	\[
		0<\frac{\log_2(q/E)}{\SecretDim}
		\leq\frac{\log_2q}{\SecretDim}
		=\frac{\ell_q}{\ell_q^{c_s}}=\ell_q^{1-c_s}=o(1).
	\]
	For the $\AHMAC$, we have $\log_2q=\ell_q\leq\ell_q^{c_s\varepsilon}=\SecretDim^{\varepsilon}$ since $c_s\varepsilon>1$. Thus, $q\leq2^{\SecretDim^{\varepsilon}}$, and the lower bound is $q=2^{z^{c_q}}\geq\lambda^{\omega(1)}$. We take the internal lattice parameters from~\cref{thm:ahmac-component} and hardwire larger valid parameters for the finitely many exceptions without changing the asymptotic bounds. For~\cref{itm:parameters-bit-length}, these bounds cover both components' $\LWE$ instances. Since $q$ is a power of two of polynomial bit length, we can apply~\cref{thm:tensor-initialization} at the same output modulus under the same subexponential-ratio $\LWE$ assumption.
\end{deferproof}

\begin{theoremE}[Communication]
	\label{thm:communication}
	The protocol has the following round and communication bounds.
	\begin{enumerate}
		\item\label{itm:communication-rounds} It uses one reusable input round and one simultaneous public-message round for each evaluated circuit.
		\item\label{itm:communication-encodings} There are universal polynomials $\sfq_{\Lbl{crs}}$, $\sfq_0$, and $\sfq_{\Lbl{cl}}$ that bound the reusable public material. They satisfy
		      \begin{align*}
			      \abs{\crs}
			       & \leq\sfq_{\Lbl{crs}}(\lambda,d,\PartyCount,\log\ServerDim),         \\
			      \abs{\PublicEncoding{0}}
			       & \leq\sfq_0(\lambda,d,\PartyCount,\log\ServerDim),                      \\
			      \abs{\PublicEncoding{j}}
			       & \leq\ShortDim+\sfq_{\Lbl{cl}}(\lambda,d,\PartyCount,\log\ServerDim)
			      \quad\text{for every }j\in[\PartyCount].
		      \end{align*}
		\item\label{itm:communication-total} There is a universal polynomial $\sfq_{\Lbl{in}}$ such that the complete input round communicates at most
		      \begin{align}
			      \sum_{j=1}^{\PartyCount}\abs{\mathbf{x}_j}
			      +\sfq_{\Lbl{in}}(\lambda,\PartyCount,d,\log\ServerDim)
			      +\binom{\PartyCount+1}{2}\lambda \label{eq:input-communication}
		      \end{align}
		      bits, including the common reference string, public encodings, and private seed messages. Each evaluation communicates exactly $(\PartyCount+1)\OutputDim\lceil\log_2q\rceil=\OutputDim\cdot\poly(\lambda,\PartyCount,d)$ public bits.
	\end{enumerate}
\end{theoremE}

\begin{deferproof}{thm:communication}
	We check which messages each party needs before it can send its own and count the bits in each round.

	\subparhead{Rounds} In~\cref{alg:rsms}, party $i$ derives all public values and outgoing seeds from $(\crs,i,\mathbf{x}_i)$ and fresh local coins without reading any message from the same round. For each public circuit, $\RsmsEval$ needs only the circuit description, the reusable public encodings, the retained state and the incoming seeds from the input round. It needs no output message. Thus, all parties can send simultaneously in each round, and we reconstruct publicly once all output messages arrive, as in~\cref{itm:communication-rounds}.

	\subparhead{Encoding Sizes} We bound the component parameters and public keys in the common reference string by~\cref{thm:ahmac-component,thm:mkfhe-component,thm:tensor-initialization}. By~\cref{lem:parameter-feasibility}, $\log q$ and $\AhmacDepth$ are polynomial in $(\lambda,\PartyCount,d)$ independently of $\ShortDim,\ServerDim,\OutputDim$. The server publishes one $\OTE$ hash of size $\poly(\lambda,\log\ServerDim,\log q)$ by~\cref{thm:tensor-initialization}. Client $j$ publishes one $\MKFHE$ public key, one depth-$\AhmacDepth$ $\AHMAC$ evaluation key, one succinct $\OTE$ encoding and one rate-one encoding of length $\ShortDim+\poly(\lambda,\PartyCount,d)$ by~\cref{lem:rate-one-mkfhe}. Only the rate-one length depends on $\ShortDim$ with coefficient one. We substitute the bounds on $\log q$ and $\AhmacDepth$ into the component size polynomials to obtain the universal polynomials in~\cref{itm:communication-encodings}.

	\subparhead{Total} For~\cref{itm:communication-total}, we sum over $\PartyCount$ clients and the server to obtain $\sum_{j=1}^{\PartyCount}\abs{\mathbf{x}_j}$ bits plus polynomial overhead. Each of the $\binom{\PartyCount+1}{2}$ private edges carries one $\lambda$-bit seed, so we obtain~\cref{eq:input-communication}. For each circuit, every one of the $\PartyCount+1$ parties publishes $\OutputDim$ residues in $\ZZ_q$ at $\lceil\log_2q\rceil$ bits each. This amounts to $(\PartyCount+1)\OutputDim\lceil\log_2q\rceil$ bits in total without further input communication.
\end{deferproof}

With the parameters of \cref{lem:parameter-feasibility}, we now combine correctness, security, and communication in the authenticated-private-channel model.

\begin{theoremE}[Reusable Multiparty $\SMS$]
	\label{thm:main}
	Assume the hardness of plain $\LWE$ with a subexponential modulus-to-noise ratio. For every admissible parameter family with $\PartyCount\geq1$ and polynomially bounded input lengths, output length, and depth bound $d\geq1$, there is a reusable $(\PartyCount+1)$-party $\SMS$ with public reconstruction in the ideal authenticated-private-channel model. The protocol has the following properties.
	\begin{enumerate}
		\item\label{itm:main-correctness} The protocol correctly reconstructs the outputs of polynomially many circuits fixed independently of the setup, except with negligible probability.
		\item\label{itm:main-security} For the same fixed circuit tuple, the protocol is simulation secure against every static semi-honest corruption set under honestly generated keys.
		\item\label{itm:main-input-hiding} Every reusable public encoding is marginally input hiding, adaptively in the challenge inputs and selectively in the challenge index and family parameter.
		\item\label{itm:main-communication} The reusable input round communicates $\sum_{j=1}^{\PartyCount}\abs{\mathbf{x}_j}+\poly(\lambda,\PartyCount,d,\log\abs{\mathbf{x}_0})$ bits, and each output-reconstruction round communicates $\abs{C(\mathbf{x}_0,\dots,\mathbf{x}_{\PartyCount})}\cdot\poly(\lambda,\PartyCount,d)$ bits. More precisely, the respective costs are the quantity in \cref{eq:input-communication} and exactly $(\PartyCount+1)\abs{C(\mathbf{x}_0,\dots,\mathbf{x}_{\PartyCount})}\lceil\log_2q\rceil$ bits.
		\item\label{itm:main-parameters} Under the stated $\LWE$ assumption, we can jointly choose all lattice parameters with polynomial bit length.
	\end{enumerate}
\end{theoremE}

\begin{deferproof}{thm:main}
	We instantiate \cref{alg:rsms} with the tensor initialiser of \cref{thm:tensor-initialization}, the external-key $\AHMAC$ of \cref{thm:ahmac-component} and the almost-linear $\MKFHE$ of \cref{thm:mkfhe-component}. We use the parameters of \cref{lem:parameter-feasibility} and match the component results to the five items.

	All three theorems assume plain $\LWE$ with a subexponential modulus-to-noise ratio and accept the chosen power-of-two modulus. By~\cref{lem:parameter-feasibility}, the parameters meet the dimension, noise and bit-length hypotheses and satisfy~\cref{eq:flood-width,eq:reconstruction-margin}. The $\PRF$ families need no further assumption because $\LWE$ implies one-way functions and hence pseudorandom functions. Thus, we obtain~\cref{itm:main-parameters} and deduce~\cref{itm:main-correctness} from~\cref{thm:rsms-correctness}. We fix the circuit tuple independently of setup because the circuits affect correctness through the authentication component.

	For transcript simulation and marginal input hiding, we obtain~\cref{itm:main-security,itm:main-input-hiding} from~\cref{itm:rsms-security-simulation,itm:rsms-security-input-hiding} of~\cref{thm:rsms-security}, respectively. The simulated transcript includes every private message incident to a corrupted party, so it contains the complete view in~\cref{def:reusable-multiparty-sms}.

	For~\cref{itm:main-communication}, we count one reusable input round and one public round for each circuit by~\cref{thm:communication}. The input round costs the number of bits in~\cref{eq:input-communication}, and each public round costs $(\PartyCount+1)\OutputDim\lceil\log_2q\rceil$ bits. We substitute $\ServerDim=\abs{\mathbf{x}_0}$ and $\OutputDim=\abs{C(\mathbf{x}_0,\dots,\mathbf{x}_{\PartyCount})}$. The seed term $\binom{\PartyCount+1}{2}\lambda$ is polynomial in $(\lambda,\PartyCount)$, and $\log q=\poly(\lambda,\PartyCount,d)$ by~\cref{lem:parameter-feasibility}, so both costs have the stated form.
\end{deferproof}

%% file: sections/circular-lwe.tex
\section{Our Variant of Circular \texorpdfstring{$\LWE$}{LWE}}\label{sec:circular-lwe-tools}

In the depth-unbounded construction, we sample two public objects jointly for each client and define the circular-$\LWE$ experiment on this pair. Native self-encryptions of the client's multi-key decryption block support bootstrapping after public expansion. The cyclic transition data let the $\AHMAC$ reuse the same short secret at every level.

\subsection{Our Circular Assumption}\label{sec:circular-assumption}

For a width $\rho>0$ and a bound $B\geq0$, let $\TruncatedGaussian{\rho}{B}$ denote the discrete Gaussian $\DGauss{\rho}$ conditioned on $[-B,B]\cap\ZZ$. For vectors and matrices, we apply this distribution to each entry separately. For each admissible owner bound $\PartyCount=\PartyCount(\lambda)$, the algorithm $\JointCircularSetup(\unary\lambda,\unary\PartyCount)$ fixes the tuple
\begin{align*}
	\JointCircularParams
	\cqq( & \pp,q,Q,\alpha,\SecretDim,h,E,\rho_s,\rho_u,\rho_t,\rho_\chi,\rho_{\widetilde\chi},B_s,B_u,           \\
	      & B_t,B_\chi,B_{\widetilde\chi},D_{\Lbl{aug}},R_{\Lbl{aug}},\BootErrorBound,\CircularFloodWidth).
\end{align*}
Here, $q$ and $Q=\alpha q$ are powers of two, and $h$ is the native ciphertext width. The parameter $E$ bounds every native encryption-error coordinate. For the fixed augmented-decryption circuit, $D_{\Lbl{aug}}$ and $R_{\Lbl{aug}}$ denote its depth and number of multiplication layers, respectively. We fix the tuple before sampling any owner bundle, and each integer has bit length $\poly(\lambda,\PartyCount)$ and thus $\poly(\lambda)$ for every admissible owner family.

For the augmented circuit fixed at setup, we instantiate a static levelled $\MKFHE$ and require its public expansion, joint-ciphertext invariant, and error recurrence to satisfy the properties in~\cref{itm:mkfhe-expanded-invariant,itm:mkfhe-source-noise} for width $h$, error bound $E$, and at most $R_{\Lbl{aug}}$ multiplication layers.

The native key sampler $\JointCircularGen$ specified by $\JointCircularParams$ first draws $\mathbf{s}^{-}\sample\TruncatedGaussian{\rho_s}{B_s}^{\SecretDim-1}$, then sets $\mathbf{s}=(\mathbf{s}^{-},1)$, and outputs $(\sk,\pk,\mathbf{s})$. In this output, $(\sk,\pk)$ is a valid native $\MKFHE$ key pair with decryption block $\mathbf{s}$. For each coordinate of $\mathbf{s}$, we use the same integer representative in $\ZZ_q$ and $\ZZ_Q$. With this sampler, we instantiate the native ciphertext and expansion syntax of Mukherjee--Wichs and Brakerski--Perlman~\cite{C:BraPer16,EC:MukWic16}.

\parhead{Native Circular Material}
We sample $(\sk,\pk,\mathbf{s})\sample\JointCircularGen(\JointCircularParams)$, put $L_{\Lbl{sk}}=\SecretDim\lceil\log_2q\rceil$, and define the native bootstrapping batch as
\begin{align}
	\BootKey_{\mathbf{s}}
	 & \cqq
	\left(
	\ct_a^{\Lbl{sk}}\sample\MkfheEnc\left(\pk,\Bits(\mathbf{s})[a]\right)
	\right)_{a\in[L_{\Lbl{sk}}]}.
	\label{eq:native-self-encryption}
\end{align}
We call each $\ct_a^{\Lbl{sk}}$ ``native'' when it contains every component required for expansion. In the Mukherjee--Wichs scheme, the source ciphertext is a masked pair containing a $\GSW$ matrix~\cite{C:GenSahWat13} and encryptions of the bits of its encryption randomness~\cite{C:BraPer16,EC:MukWic16}. A plain $\GSW$ matrix therefore has the wrong input type.

\parhead{Cyclic Transition Material}
We independently sample
\begin{align*}
	\mathbf{u}             & \sample\TruncatedGaussian{\rho_u}{B_u}^{\SecretDim},                               &
	\mathbf{A}_{\Lbl{a}} & \sample\ZZ_Q^{\SecretDim^2\times\SecretDim},                                       &
	\mathbf{A}_{\Lbl{t}} & \sample\ZZ_Q^{\SecretDim\times\SecretDim},                                           \\
	\mathbf{E}_{\Lbl{L}},\mathbf{E}_{\Lbl{R}}
	\,                     & \sample\TruncatedGaussian{\rho_\chi}{B_\chi}^{\SecretDim\times\SecretDim},         &
	\mathbf{e}_{\Lbl{b}} & \sample\TruncatedGaussian{\rho_{\widetilde\chi}}{B_{\widetilde\chi}}^{\SecretDim}, &
	\mathbf{e}_{\Lbl{t}} & \sample\TruncatedGaussian{\rho_t}{B_t}^{\SecretDim}.
\end{align*}
We embed $\mathbf{u}$ in $\ZZ_Q^{\SecretDim}$ and define
\begin{align}
	\mathbf{B}_{\Lbl{L}}
	 & =(\mathbf{I}_{\SecretDim}\otimes\mathbf{u}^{\top})\mathbf{A}_{\Lbl{a}}+\mathbf{E}_{\Lbl{L}},
	 &
	\mathbf{B}_{\Lbl{R}}
	 & =(\mathbf{s}^{\top}\otimes\mathbf{I}_{\SecretDim})\mathbf{A}_{\Lbl{a}}+\mathbf{E}_{\Lbl{R}}, \nonumber \\
	\mathbf{b}^{\top}
	 & =(\mathbf{s}^{\top}\otimes\mathbf{u}^{\top})\mathbf{A}_{\Lbl{a}}
	+\alpha\mathbf{s}^{\top}+\mathbf{e}_{\Lbl{b}}^{\top},
	 &
	\mathbf{t}^{\top}
	 & =\mathbf{s}^{\top}\mathbf{A}_{\Lbl{t}}+\mathbf{e}_{\Lbl{t}}^{\top}-\alpha\mathbf{u}^{\top}
	\PMod Q.
	\label{eq:cyclic-refresh-record}
\end{align}
We sample $\widehat{\mbf{\sfk}}\sample\ZZ_q^{\SecretDim}$, set $\widehat{\mbf{\sigma}}=\mathbf{s}+\widehat{\mbf{\sfk}}\PMod q$, and define
\[
	\TransitionData_{\mathbf{s}}\cqq(\mathbf{A}_{\Lbl{a}},\mathbf{A}_{\Lbl{t}},\mathbf{B}_{\Lbl{L}},\mathbf{B}_{\Lbl{R}},\mathbf{b},\mathbf{t},\widehat{\mbf{\sigma}}).
\]

The real sampler $\JointCircularReal(\JointCircularParams)$ returns the public owner bundle
\begin{align*}
	\JointCircularBundle
	 & =\left(\pk,\BootKey_{\mathbf{s}},\TransitionData_{\mathbf{s}}\right)
\end{align*}
together with the retained state $(\sk,\mathbf{s},\mathbf{u},\widehat{\mbf{\sfk}})$. Conditioned on the common multi-key setup matrix in $\JointCircularParams$, different owners use independent coins. The ideal sampler $\JointCircularIdeal(\JointCircularParams)$ first draws $(\sk^{\Lbl{sim}},\pk^{\Lbl{sim}},\mathbf{s}^{\Lbl{sim}})\sample\JointCircularGen(\JointCircularParams)$ and sets
\[
	\BootKey^{\Lbl{sim}}
	=\left(\ct_a^{0}\sample\MkfheEnc(\pk^{\Lbl{sim}},0)\right)_{a\in[L_{\Lbl{sk}}]}.
\]
It discards $(\sk^{\Lbl{sim}},\mathbf{s}^{\Lbl{sim}})$ and samples $\mathbf{A}_{\Lbl{a}},\mathbf{A}_{\Lbl{t}},\mathbf{B}_{\Lbl{L}},\mathbf{B}_{\Lbl{R}},\mathbf{b},\mathbf{t}$ and $\widehat{\mbf{\sigma}}$ independently and uniformly from their respective matrix or vector spaces. We then set
\begin{align*}
	\TransitionData^{\Lbl{sim}}
	 & =\left(\mathbf{A}_{\Lbl{a}},\mathbf{A}_{\Lbl{t}},\mathbf{B}_{\Lbl{L}},\mathbf{B}_{\Lbl{R}},\mathbf{b},\mathbf{t},\widehat{\mbf{\sigma}}\right), &
	\JointCircularBundle^{\Lbl{sim}}
	 & =\left(\pk^{\Lbl{sim}},\BootKey^{\Lbl{sim}},\TransitionData^{\Lbl{sim}}\right),
\end{align*}
and $\JointCircularIdeal$ returns $\JointCircularBundle^{\Lbl{sim}}$. Thus, the ideal native projection contains an honestly distributed public key and native encryptions of zero.

For the correctness margins, we define $B_{\Lbl{mul}}=B_{\widetilde\chi}+\SecretDim qB_\chi$ and $\beta_{\Lbl{sk}}=(h^4+h)E$ and take
\begin{align}
	\BootErrorBound
	 & =\beta_{\Lbl{sk}}(\PartyCount h+1)^{R_{\Lbl{aug}}},   &
	\CircularFloodWidth
	 & =2^{\lceil\log_2\max\{1,\BootErrorBound\}\rceil+\lambda+2}.
	\label{eq:joint-setup-margins}
\end{align}
We call the parameter family admissible only if $1\leq B_s<q/2$, $B_u<q/2$, $B_t\geq2^\lambda B_s$, and $B_{\widetilde\chi}\geq2^\lambda\SecretDim B_sB_\chi$, and if each of
\[
	\frac{\SecretDim\max\{B_s,B_u\}}q,
	\quad
	\frac{\SecretDim\LocalRoundConsT B_t}{\alpha},
	\quad
	\frac{\SecretDim\LocalRoundConsT B_{\Lbl{mul}}}{\alpha}
\]
is negligible, $\BootErrorBound<q/4$, and $4(\BootErrorBound+(\PartyCount+1)\CircularFloodWidth)<q$. After setup, we keep both moduli and all error distributions fixed.

\begin{definition}[Circular-$\LWE$ Variant]\label{def:joint-circular-lwe}
	We say that the parameter family satisfies our circular-$\LWE$ variant if the following two conditions hold.
	\begin{enumerate}
		\item\label{itm:jctlwe-bundle} We define the real and ideal bundle ensembles by
		      \begin{align*}
			      \mathcal D_{\Lbl{jct}}^{\Lbl{real}}
			       & \cqq\left\{
			      (\JointCircularParams,\JointCircularBundle)
			      \ConditionalBar
			      \begin{array}{l}
				      \JointCircularParams\sample\JointCircularSetup(\unary\lambda,\unary\PartyCount), \\
				      (\JointCircularBundle,\StateVar_{\Lbl{own}})
				      \sample\JointCircularReal(\JointCircularParams)
			      \end{array}
			      \right\}_{\lambda\in\NN}, \\
			      \mathcal D_{\Lbl{jct}}^{\Lbl{ideal}}
			       & \cqq\left\{
			      (\JointCircularParams,\JointCircularBundle^{\Lbl{sim}})
			      \ConditionalBar
			      \begin{array}{l}
				      \JointCircularParams\sample\JointCircularSetup(\unary\lambda,\unary\PartyCount), \\
				      \JointCircularBundle^{\Lbl{sim}}
				      \sample\JointCircularIdeal(\JointCircularParams)
			      \end{array}
			      \right\}_{\lambda\in\NN}.
		      \end{align*}
		      We require $\mathcal D_{\Lbl{jct}}^{\Lbl{real}}\cindist\mathcal D_{\Lbl{jct}}^{\Lbl{ideal}}$.
		\item\label{itm:jctlwe-encryption} Native encryption remains semantically secure in the presence of the complete real public bundle. More precisely, let $\calM$ be a stateful nonuniform $\PPT$ sampler that, after receiving $(\JointCircularParams,\JointCircularBundle)$, returns equal-length bit batches $(\mbf{\mu}_0,\mbf{\mu}_1)$ and a state $\StateVar$. We set $L=\abs{\mbf{\mu}_0}=\abs{\mbf{\mu}_1}$. For each $b\in\bits$, sample
		      \begin{align*}
			      \JointCircularParams
			       & \sample\JointCircularSetup(\unary\lambda,\unary\PartyCount), \\
			      (\JointCircularBundle,\StateVar_{\Lbl{own}})
			       & \sample\JointCircularReal(\JointCircularParams),             \\
			      (\mbf{\mu}_0,\mbf{\mu}_1,\StateVar)
			       & \gets\calM(\JointCircularParams,\JointCircularBundle),       \\
			      \ChallengeCiphertexts^{(b)}
			       & \sample\left(\MkfheEnc(\pk,\mbf{\mu}_b[a])\right)_{a\in[L]}.
		      \end{align*}
		      We let $\mathcal D_{\Lbl{enc},b}^{\calM}$ denote the ensemble
		      \[
			      \left\{
			      (\JointCircularParams,\JointCircularBundle,\ChallengeCiphertexts^{(b)},\StateVar)
			      \right\}_{\lambda\in\NN}.
		      \]
		      We require
		      \[
			      \mathcal D_{\Lbl{enc},0}^{\calM}\cindist
			      \mathcal D_{\Lbl{enc},1}^{\calM}.
		      \]
		      We apply native encryption independently to every batch coordinate. The sampler never receives $\StateVar_{\Lbl{own}}$, so its returned state may depend on the public bundle but has no additional dependence on the retained owner state.
	\end{enumerate}
	Both clauses remain valid when the distinguisher receives independently generated public bundles for polynomially many other owners and the complete secret states of a fixed set of corrupted owners, if the challenge owner is not in that corrupted set. For every prescribed polynomial $r$, we assume that an admissible family is available in which $q/\max\{1,\BootErrorBound\}>2^{r(\lambda)}$ while every component of $\JointCircularParams$ retains polynomial bit length after increasing $\SecretDim$ polynomially.
\end{definition}

This experiment makes one simple adjustment to the usual circular-security experiment used in multi-key bootstrapping~\cite{STOC:Gentry09,C:BraPer16,EC:MukWic16}. Since the construction derives both the native self-encryptions and the cyclic transition matrices from the same secret, the experiment samples and replaces them together. The admissibility inequalities above ensure the correctness of cyclic evaluation, smudging, bootstrapping, and flooding.

If we omit $\BootKey_{\mathbf{s}}$ and both terms involving $\alpha$, we can prove pseudorandomness of the transition data from plain $\LWE$ in two hybrids.
As in the construction of Agarwal et al.~\cite{EC:AJSW26}, we use the identity
\[
	(\mathbf{s}^{\top}\otimes\mathbf{u}^{\top})\mathbf{A}_{\Lbl{a}}
	=\mathbf{s}^{\top}(\mathbf{I}_{\SecretDim}\otimes\mathbf{u}^{\top})\mathbf{A}_{\Lbl{a}}
	=\mathbf{s}^{\top}(\mathbf{B}_{\Lbl{L}}-\mathbf{E}_{\Lbl{L}}).
\]
The entries of $\mathbf{s}^{\top}\mathbf{E}_{\Lbl{L}}$ are at most $\SecretDim B_sB_\chi$ in absolute value, and since $B_{\widetilde\chi}\geq2^\lambda\SecretDim B_sB_\chi$, the error $\mathbf{e}_{\Lbl{b}}$ floods this term.
We can then compute $\mathbf{b}$ from $\mathbf{B}_{\Lbl{L}}$ and $\mathbf{s}$ with fresh noise, without using $\mathbf{u}$.
A first application of $\LWE$ with secret $\mathbf{u}$ replaces $\mathbf{B}_{\Lbl{L}}$ by a uniform matrix, and a second application with secret $\mathbf{s}$ then replaces $\mathbf{B}_{\Lbl{R}}$, $\mathbf{b}$ and $\mathbf{t}$ by uniform samples.
The two terms involving $\alpha$ introduce a cycle in the dependence between the secrets.
In $\mathbf{t}$ we encrypt $-\alpha\mathbf{u}$ under $\mathbf{s}$, whereas in $\mathbf{b}$ we encrypt $\alpha\mathbf{s}$ under a secret derived from both $\mathbf{s}$ and $\mathbf{u}$.
The batch $\BootKey_{\mathbf{s}}$ also contains a circular encryption of $\mathbf{s}$ of the kind used in bootstrapping.
We know of no reduction to plain or standard circular $\LWE$ and leave this question open.

Gentry~\cite{STOC:Gentry09} built homomorphic encryption for bounded depth and removed the depth bound by bootstrapping, which assumes circular security, and Hsieh, Lin, and Luo~\cite{FOCS:HsiLinLuo23} took the same route for attribute-based encryption from lattices.
Semantic security does not imply circular security in general~\cite{EC:GoyKopWat17}, but the known counterexamples are deliberately constructed to violate circular security.
We know of no attack on the circular security of the natural lattice encryption schemes used in bootstrapping.

\begin{lemma}[Circular Encodings]\label{lem:circular-semantic-security}
	Under \cref{itm:jctlwe-encryption}, polynomial batches of native ciphertexts remain semantically secure besides a real owner bundle. Moreover, the rate-one wrapper of \cref{lem:rate-one-mkfhe} remains secure beside that bundle. If one native bit-encryption transition has loss at most $\epsilon_{\Lbl{circ,enc}}(\lambda)$, then one rate-encoding transition has loss at most
	\[
		\epsilon_{\Lbl{rate}}^{\Lbl{circ}}(\lambda)
		=2\lambda\epsilon_{\Lbl{circ,enc}}(\lambda)
		+2\epsilon_{\Lbl{prf,str}}(\lambda).
	\]
\end{lemma}

\begin{proof}
	In the proof of \cref{lem:rate-one-mkfhe}, we use semantic security only to replace the encrypted stream-key bits and treat the masked body and all remaining values as auxiliary input. By \cref{itm:jctlwe-encryption}, the same guarantee holds when the complete owner bundle is included in the auxiliary input.

	We first replace the $\lambda$ encrypted bits of the stream key by encryptions of zero, one coordinate at a time. This costs at most $\lambda\epsilon_{\Lbl{circ,enc}}(\lambda)$. We then replace the stream $\PRF$ by a uniform pad at cost $\epsilon_{\Lbl{prf,str}}(\lambda)$, translate that pad by the xor of the two challenge inputs without changing its distribution, and reverse the two transitions around the second input. Adding the two ciphertext segments and two $\PRF$ segments gives the claimed bound. Applying the same circular-encryption clause directly gives the ordinary batch statement.
\end{proof}

\begin{theorem}[Owner Replacement]\label{thm:bundle-replacement}
	Pair the real owner bundle $\JointCircularBundle$ with a rate-one encoding of an arbitrary client input, and pair the ideal bundle $\JointCircularBundle^{\Lbl{sim}}$ with a rate-one encoding of the all-zero input. Under \cref{def:joint-circular-lwe}, the two pairs are computationally indistinguishable with loss at most
	\[
		\epsilon_{\Lbl{owner}}(\lambda)
		=\epsilon_{\Lbl{rate}}^{\Lbl{circ}}(\lambda)+\epsilon_{\Lbl{jct}}(\lambda),
	\]
	where $\epsilon_{\Lbl{jct}}$ bounds \cref{itm:jctlwe-bundle}.
\end{theorem}

\begin{proof}
	We use two transitions whose order keeps every secret-dependent value next to the real bundle that generated it. The first transition erases the input, after which the remaining zero encoding can be regenerated from either public-key component.

	We first apply \cref{lem:circular-semantic-security} while the bundle is real, replacing the client's rate-one encoding with an encoding of zero. The zero encoding is public randomised postprocessing of the public-key component, so \cref{itm:jctlwe-bundle} then replaces the complete real bundle with its ideal counterpart while applying the same postprocessing in both branches. The triangle inequality adds the two claimed losses.
\end{proof}

\begin{lemma}[Multiple-Owner Replacement]\label{lem:joint-circular-product-extension}
	Suppose that $H$ honest owners are generated independently conditioned on common public parameters, while a static adversary receives every corrupted owner's retained secret state. Replacing the $H$ pairs consisting of an honest owner bundle and its rate-one encoding one at a time changes the joint distribution by at most $H\epsilon_{\Lbl{owner}}(\lambda)$.
\end{lemma}

\begin{proof}
	We apply~\cref{lem:hybrid-argument} with $k=H$ in the game of~\cref{thm:bundle-replacement}, replacing one honest owner's bundle and rate-one encoding at a time. At position $u$, we embed the challenge for the $u$-th honest owner. For the other honest owners, we use the challenge's common setup with replacement pairs before $u$ and real pairs after it. From the same setup, we generate each corrupted owner honestly and retain its secret state. The averaged reduction is a probabilistic polynomial-time adversary in this game, so its advantage is at most $\epsilon_{\Lbl{owner}}(\lambda)$. Thus, the bound $H\epsilon_{\Lbl{owner}}(\lambda)$ is negligible for polynomially bounded $H$.
\end{proof}

The algorithm $\JointCircularKeyGen(\JointCircularParams)$ runs $\JointCircularReal$, uses $\mathbf{s}$ as the distinguished $\MKFHE$ decryption block, sets $\msk=\widehat{\mbf{\sfk}}$, and returns $(\sk,\mathbf{s},\msk,\JointCircularBundle)$ with $\JointCircularBundle=(\pk,\BootKey_{\mathbf{s}},\TransitionData_{\mathbf{s}})$. In the protocol, owner $i$ assigns these four outputs the corresponding owner-indexed names. We replace this complete public tuple with one indivisible owner bundle in every security hybrid.

Intuitively, adding the same random shift to two residues preserves their small integer difference unless one shifted value crosses the boundary of the centred interval. We bound this wraparound probability below.

\begin{lemma}[Shared Random Shift]\label{lem:cyclic-shared-shift}
	Let $q\geq2$, let $\mathbf{a},\mathbf{b}\in\ZZ_q^v$, and let $\mathbf{d}\in\ZZ^v$ satisfy $\mathbf{a}=\mathbf{b}+\mathbf{d}\PMod q$ and $\norm{\mathbf{d}}_{\infty}<q/2$. If $\mathbf{z}\sample\ZZ_q^v$, then
	\[
		\Prob\left[
			\CenterLift{q}{\mathbf{a}+\mathbf{z}}
			=\CenterLift{q}{\mathbf{b}+\mathbf{z}}+\mathbf{d}
			\right]
		\geq1-\frac{v\norm{\mathbf{d}}_{\infty}}{q}.
	\]
\end{lemma}

\begin{proof}
	Adding the shared shift makes the centred representative of the right-hand residue uniform. The required integer equality can fail only when adding one coordinate of $\mathbf{d}$ crosses the boundary of the centred interval.

	For a fixed coordinate $c\in[v]$, we write $d=\mathbf{d}[c]$, and if $d\geq0$, failure requires $\CenterLift{q}{\mathbf{b}[c]+\mathbf{z}[c]}$ to lie among the final $d$ integers of the centred interval. If $d<0$, failure requires it to lie among the first $-d$ integers. The coordinate failure probability is therefore at most $\abs d/q\leq\norm{\mathbf{d}}_{\infty}/q$. A union bound over the $v$ coordinates gives the claimed probability.
\end{proof}

\subsection{Cyclic Algebraic Authentication}

We adapt the levelled authentication scheme of Agarwal, Jain, Srinivasan and Wu~\cite{EC:AJSW26} by using $\mathbf{s}$ as every output secret and reusing the transition data in~\cref{eq:cyclic-refresh-record}. The server and client derive random shifts from the cyclic branch of the variable-input master pair $\PRF$ in~\cref{alg:circular-rsms}. They derive the output-share mask from the same master function at the disjoint label $\langle\Lbl{mask},\theta\rangle$. We omit the shared seed from the public evaluation key and fix the circuit tuple and all input relations independently of the seed, as selective-circuit security for reusable $\SMS$ requires.

Let $B_s,B_u,B_t,B_{\chi},B_{\widetilde\chi}$ be hard bounds satisfying
\begin{align}
	\norm{\mathbf{s}}_{\infty}             & \leq B_s,                &
	\norm{\mathbf{u}}_{\infty}             & \leq B_u,                &
	\norm{\mathbf{e}_{\Lbl{t}}}_{\infty} & \leq B_t, \nonumber        \\
	\norm{\mathbf{E}_{\Lbl{L}}}_{\infty},\norm{\mathbf{E}_{\Lbl{R}}}_{\infty}
	                                       & \leq B_{\chi},           &
	\norm{\mathbf{e}_{\Lbl{b}}}_{\infty} & \leq B_{\widetilde\chi}.
	\label{eq:cyclic-hard-bounds}
\end{align}
	Recall that $B_{\Lbl{mul}}=B_{\widetilde\chi}+\SecretDim qB_{\chi}$. For admissible parameters, $B_s,B_u<q/2$ and each ratio in
\begin{align}
	 & \frac{\SecretDim\max\{B_s,B_u\}}{q},
	\quad
	\frac{\SecretDim\LocalRoundConsT B_t}{\alpha},
	\quad
	\frac{\SecretDim\LocalRoundConsT B_{\Lbl{mul}}}{\alpha}
	\label{eq:cyclic-parameter-ratios}
\end{align}
is negligible.

\begin{constructionbox}[fontupper=\BoxTextSize]{Cyclic Algebraic Homomorphic MAC}{cyclic-ahmac}
	\subparhead{$(\sk_{\Lbl{a}},\ek_{\Lbl{a}})\gets\CyclicAhmacSetup(\JointCircularBundle,\StateVar_{\Lbl{own}})$}
	We read $\TransitionData_{\mathbf{s}}$, retain $\widehat{\mbf{\sfk}}$ as $\sk_{\Lbl{a}}$, and publish $\ek_{\Lbl{a}}\gets(\mathbf{A}_{\Lbl{a}},\mathbf{A}_{\Lbl{t}},\mathbf{B}_{\Lbl{L}},\mathbf{B}_{\Lbl{R}},\mathbf{b},\mathbf{t},\widehat{\mbf{\sigma}})$.

	\subparhead{$\mbf{\sfk}_C\gets\CyclicAhmacEvalKey(\AhmacPrfKey,\sk_{\Lbl{a}},\ek_{\Lbl{a}},C,(\overline{\mbf{\sfk}}_i)_{i\in[\ell]})$}
	We compile $C$ to the $\AND$ and $\NOT$ basis and process its wires in a canonical topological order. For a wire $v$ and branch $c\in\{0,1\}$, let $\mbf{\delta}_{v,c}=\sfF_{\AhmacPrfKey}^{\Lbl{cyc}}(\langle C,v,c\rangle)\in\ZZ_Q^{\SecretDim}$, where $\langle C,v,c\rangle\in\bits^{*}$ is an injective prefix-free self-delimiting encoding of the circuit, wire, and branch. A vector invocation incorporates its outer function and coordinate indices into the circuit description.
	\begin{itemize}
		\item For an input wire $v$, set $\mbf{\sfk}_v=\overline{\mbf{\sfk}}_v+\Round{Q}{q}(\mbf{\delta}_{v,1})$.
		\item For $v=\neg i$, set $\mbf{\sfk}_v=\widehat{\mbf{\sfk}}-\mbf{\sfk}_i+\Round{Q}{q}(\mbf{\delta}_{v,1})$.
		\item For $v=i\wedge j$, compute
		      \begin{align*}
			      \mbf{\rho}_{j,v}^{\top}
			       & =\Round{Q}{q}\left((\mbf{\sfk}_j^{\mathbb Z})^{\top}\mathbf{A}_{\Lbl{t}}+\mbf{\delta}_{v,0}^{\top}\right),                                               \\
			      \mbf{\sfk}_v^{\top}
			       & =\Round{Q}{q}\left(((\mbf{\sfk}_i^{\mathbb Z})^{\top}\otimes(\mbf{\rho}_{j,v}^{\mathbb Z})^{\top})\mathbf{A}_{\Lbl{a}}+\mbf{\delta}_{v,1}^{\top}\right).
		      \end{align*}
	\end{itemize}
	We output the key of the output wire.

	\subparhead{$\mbf{\sigma}_C\gets\CyclicAhmacEvalTag(\AhmacPrfKey,\ek_{\Lbl{a}},C,\mathbf{x},(\overline{\mbf{\sigma}}_i)_{i\in[\ell]})$}
	We compute every wire value $\beta_v$ and use the same labels and shifts as key evaluation.
	\begin{itemize}
		\item For an input wire $v$, set $\mbf{\sigma}_v=\overline{\mbf{\sigma}}_v+\Round{Q}{q}(\mbf{\delta}_{v,1})$.
		\item For $v=\neg i$, set $\mbf{\sigma}_v=\widehat{\mbf{\sigma}}-\mbf{\sigma}_i+\Round{Q}{q}(\mbf{\delta}_{v,1})$.
		\item For $v=i\wedge j$, compute
		      \begin{align*}
			      \mbf{\tau}_{j,v}^{\top}
			       & =\Round{Q}{q}\left((\mbf{\sigma}_j^{\mathbb Z})^{\top}\mathbf{A}_{\Lbl{t}}-\beta_j\mathbf{t}^{\top}+\mbf{\delta}_{v,0}^{\top}\right), \\
			      \mathbf{z}_v^{\top}
			       & =((\mbf{\sigma}_i^{\mathbb Z})^{\top}\otimes(\mbf{\tau}_{j,v}^{\mathbb Z})^{\top})\mathbf{A}_{\Lbl{a}}
			      -\beta_j(\mbf{\sigma}_i^{\mathbb Z})^{\top}\mathbf{B}_{\Lbl{L}}                                                                          \\
			       & \quad-\beta_i(\mbf{\tau}_{j,v}^{\mathbb Z})^{\top}\mathbf{B}_{\Lbl{R}}
			      +\beta_i\beta_j\mathbf{b}^{\top},                                                                                                          \\
			      \mbf{\sigma}_v
			       & =\Round{Q}{q}(\mathbf{z}_v+\mbf{\delta}_{v,1}).
		      \end{align*}
	\end{itemize}
	We output the tag of the output wire.
\end{constructionbox}

\begin{theorem}[Cyclic $\AHMAC$]\label{thm:cyclic-ahmac}
	Under the hard bounds in \cref{eq:cyclic-hard-bounds} and parameter margins in \cref{eq:cyclic-parameter-ratios}, the construction in \cref{alg:cyclic-ahmac} has the following properties.
	\begin{enumerate}
		\item\label{itm:cyclic-ahmac-correctness} Let a polynomial tuple of circuits and input relations be fixed independently of the shared shift seed. Whenever $\overline{\mbf{\sigma}}_i=\mathbf{x}[i]\mathbf{s}+\overline{\mbf{\sfk}}_i\PMod q$ at every input, evaluation returns $\mbf{\sigma}_C=C(\mathbf{x})\mathbf{s}+\mbf{\sfk}_C\PMod q$ for every circuit in the tuple, except with negligible probability.
		\item\label{itm:cyclic-ahmac-reuse} One set of transition data supports every polynomial-size circuit in the fixed tuple, and neither setup nor these data receive a depth bound.
		\item\label{itm:cyclic-ahmac-security} The public evaluation data is simulatable through the owner-bundle transition in \cref{thm:bundle-replacement}.
		\item\label{itm:cyclic-ahmac-size} The secret state and public data have size $\poly(\lambda,\PartyCount)$ independent of the evaluated circuit, while evaluation time is polynomial in the circuit size and the public parameters.
	\end{enumerate}
\end{theorem}

\begin{proof}
	We prove the integer invariant by induction in topological order and use independent shifts to make each prospective key representative uniform before testing for rounding errors and wraparound.

	For $\mathbf{a}\in\ZZ_q^{\SecretDim}$, we write $\mathbf{a}^{\mathbb Z}=\CenterLift{q}{\mathbf{a}}$ and claim that, with a truly random shift function, every wire $v$ satisfies
	\begin{align}
		\mbf{\sigma}_v^{\mathbb Z}
		 & =\beta_v\mathbf{s}+\mbf{\sfk}_v^{\mathbb Z}
		\quad\text{over }\ZZ^{\SecretDim}.
		\label{eq:cyclic-integer-invariant}
	\end{align}

	At an input wire $v$, we preserve the assumed congruence by adding $\Round{Q}{q}(\mbf{\delta}_{v,1})$ to the tag and key. This shift is uniform in $\ZZ_q^{\SecretDim}$ by~\cref{lem:exact-scaled-rounding}, so we obtain~\cref{eq:cyclic-integer-invariant} by~\cref{lem:cyclic-shared-shift} except with probability at most $\SecretDim B_s/q$. At $v=\neg i$, we combine the induction hypothesis with $\widehat{\mbf{\sigma}}=\mathbf{s}+\widehat{\mbf{\sfk}}$ to obtain
	\[
		\widehat{\mbf{\sigma}}-\mbf{\sigma}_i
		=(1-\beta_i)\mathbf{s}+\widehat{\mbf{\sfk}}-\mbf{\sfk}_i
		=\beta_v\mathbf{s}+\widehat{\mbf{\sfk}}-\mbf{\sfk}_i
		\PMod q.
	\]
	Since the branch-one shift is uniform and independent of earlier wires, we recover the integer invariant by~\cref{lem:cyclic-shared-shift} with the same failure bound.

	For an $\AND$ wire $v=i\wedge j$, we set
	\[
		\mathbf{x}^{\top}
		=((\mbf{\sfk}_j^{\mathbb Z})^{\top}\mathbf{A}_{\Lbl{t}}+\mbf{\delta}_{v,0}^{\top})\PMod Q.
	\]
	In the tag numerator, we substitute~\cref{eq:cyclic-integer-invariant} at $j$ and $\mathbf{t}$ from~\cref{eq:cyclic-refresh-record} to obtain
	\begin{align*}
		(\mbf{\sigma}_j^{\mathbb Z})^{\top}\mathbf{A}_{\Lbl{t}}-\beta_j\mathbf{t}^{\top}+\mbf{\delta}_{v,0}^{\top}
		 & =\mathbf{x}^{\top}+\alpha\beta_j\mathbf{u}^{\top}-\beta_j\mathbf{e}_{\Lbl{t}}^{\top}
		\PMod Q.
	\end{align*}
	The branch-zero shift makes $\mathbf{x}$ uniform and independent of $\mathbf{e}_{\Lbl{t}}$. A local rounding failure occurs whenever $\Round{Q}{q}(\mathbf{x}-\beta_j\mathbf{e}_{\Lbl{t}})\neq\Round{Q}{q}(\mathbf{x})$. By~\cref{lem:local-rounding} and a union bound over coordinates, we bound its probability by $\SecretDim\LocalRoundConsT B_t/\alpha$. Wraparound occurs if we translate $\Round{Q}{q}(\mathbf{x})$ by $\beta_j\mathbf{u}$ and its centred representative changes by a vector other than $\beta_j\mathbf{u}$. By~\cref{lem:exact-scaled-rounding,lem:cyclic-shared-shift}, we bound the unconditional probability of wraparound by $\SecretDim B_u/q$. Outside both events, we use exact scaled rounding to obtain
	\begin{align}
		\mbf{\tau}_{j,v}^{\mathbb Z}
		 & =\beta_j\mathbf{u}+\mbf{\rho}_{j,v}^{\mathbb Z}.
		\label{eq:cyclic-transport-invariant}
	\end{align}

	We substitute~\cref{eq:cyclic-integer-invariant,eq:cyclic-transport-invariant} into all four terms of $\mathbf{z}_v$ and expand before reducing modulo $Q$ to obtain
	\begin{align*}
		\mathbf{z}_v^{\top}
		={} & ((\mbf{\sfk}_i^{\mathbb Z})^{\top}\otimes(\mbf{\rho}_{j,v}^{\mathbb Z})^{\top})\mathbf{A}_{\Lbl{a}}
		+\alpha\beta_i\beta_j\mathbf{s}^{\top}+\mathbf{e}_v^{\top},                                                 \\
		\mathbf{e}_v^{\top}
		={} & \beta_i\beta_j\mathbf{e}_{\Lbl{b}}^{\top}
		-\beta_j(\mbf{\sigma}_i^{\mathbb Z})^{\top}\mathbf{E}_{\Lbl{L}}
		-\beta_i(\mbf{\tau}_{j,v}^{\mathbb Z})^{\top}\mathbf{E}_{\Lbl{R}}.
	\end{align*}
	The coefficient of $(\mathbf{s}^{\top}\otimes\mathbf{u}^{\top})\mathbf{A}_{\Lbl{a}}$ is $1-1-1+1=0$, and the terms containing $\mathbf{s}^{\top}\otimes(\mbf{\rho}_{j,v}^{\mathbb Z})^{\top}$ and $(\mbf{\sfk}_i^{\mathbb Z})^{\top}\otimes\mathbf{u}^{\top}$ each occur twice with opposite signs.

	Each centred tag coordinate has magnitude at most $q/2$, so by~\cref{eq:cyclic-hard-bounds} we have
	\[
		\norm{\mathbf{e}_v}_{\infty}
		\leq B_{\widetilde\chi}+\SecretDim qB_{\chi}
		=B_{\Lbl{mul}}.
	\]
	The branch-one shift makes the key numerator uniform in $\ZZ_Q^{\SecretDim}$ and independent of $\mathbf{e}_v$. As in the transport step, we bound the unconditional probability of rounding failure or wraparound by $\SecretDim\LocalRoundConsT B_{\Lbl{mul}}/\alpha+\SecretDim B_s/q$ using~\cref{lem:local-rounding,lem:exact-scaled-rounding,lem:cyclic-shared-shift}. Outside both events, local rounding removes $\mathbf{e}_v$, exact scaled rounding extracts $\alpha\beta_i\beta_j\mathbf{s}$. Thus, the centred representatives satisfy
	\[
		\mbf{\sigma}_v^{\mathbb Z}
		=\beta_i\beta_j\mathbf{s}+\mbf{\sfk}_v^{\mathbb Z},
	\]
	so we recover~\cref{eq:cyclic-integer-invariant} because $\beta_v=\beta_i\beta_j$.

	We count input, negation and $\AND$ wire occurrences across the fixed circuit tuple as $N_{\Lbl{in}}$, $N_{\Lbl{not}}$ and $N_{\Lbl{and}}$, respectively. By a union bound, the failure probability with a random function is at most
	\begin{align}
		 & (N_{\Lbl{in}}+N_{\Lbl{not}}+2N_{\Lbl{and}})
		\frac{\SecretDim\max\{B_s,B_u\}}{q}
		+N_{\Lbl{and}}\frac{\SecretDim\LocalRoundConsT B_t}{\alpha} \nonumber             \\
		 & \quad+N_{\Lbl{and}}\frac{\SecretDim\LocalRoundConsT B_{\Lbl{mul}}}{\alpha}.
		\label{eq:cyclic-failure-bound}
	\end{align}
	Since the labels are injective, distinct gate events use distinct random-function values. The bound in~\cref{eq:cyclic-failure-bound} is negligible since the counts are polynomial and the ratios are negligible. For a fixed polynomial tuple of vector invocations, let $\epsilon_{\Lbl{cyc,rf}}(\lambda)$ denote the maximum right-hand side of~\cref{eq:cyclic-failure-bound} counting all scalar circuits from~\cref{lem:cyclic-ahmac-vector}.

	For the $\PRF$ reduction, we answer domain-separated pair-function queries using the variable-input master oracle and cache answers for repeated labels. We run both evaluations and check~\cref{eq:cyclic-integer-invariant} with the retained real owner secret. Since the circuit tuple and input relations are seed-independent, a real oracle reproduces the construction. By contrast, a lazy random oracle gives independent uniform shifts for distinct cyclic labels. Disjoint mask labels let us include mask outputs in the auxiliary transcript. We add the $\PRF$ advantage to the random-function bound to obtain~\cref{itm:cyclic-ahmac-correctness,itm:cyclic-ahmac-reuse}. For~\cref{itm:cyclic-ahmac-security}, we project~\cref{thm:bundle-replacement} onto the transition data, and we obtain~\cref{itm:cyclic-ahmac-size} from the matrix dimensions.
\end{proof}

\begin{lemma}[Vector Evaluation]\label{lem:cyclic-ahmac-vector}
	Let $(F_d)_{d\in[D]}$ be a fixed polynomial tuple of functions, where each $F_d\colon\bits^{\ell}\to\ZZ_q^t$ is represented by a canonical tuple of polynomial-size Boolean circuits and $D$, $t$, and $\log q$ are polynomially bounded. Using the same cyclic transition data and shared seed as \cref{alg:cyclic-ahmac}, there are evaluation algorithms $\CyclicAhmacVectorEvalTag$ and $\CyclicAhmacVectorEvalKey$ whose outputs satisfy
	\[
		\mbf{\sigma}_{F_d}=F_d(\mathbf{x})\otimes\mathbf{s}+\mbf{\sfk}_{F_d}\PMod q
	\]
	for every $d\in[D]$, except with negligible probability. The tuple is fixed independently of the seed, and the public evaluation material remains independent of every $F_d$ and its circuit depth.
\end{lemma}

\begin{proof}
	We authenticate the binary expansion of each output coordinate and then recombine the resulting relations linearly over $\ZZ_q$. In this reduction, we use the scalar cyclic evaluator without changing its public data; the only additional correctness loss is a union bound over all Boolean output circuits in the fixed tuple.

	We fix $d\in[D]$ and put $b_q=\log_2q$, which is an integer because $q$ is a power of two. For every $a\in[t]$ and $r\in[b_q]$, let $C_{d,a,r}\colon\bits^{\ell}\to\bits$ compute the $r$th least significant bit of the canonical representative of $F_d(\mathbf{x})[a]$. We invoke the tag and key algorithms of \cref{alg:cyclic-ahmac} on each $C_{d,a,r}$, using injective labels that include the canonical description of $F_d$, the coordinate indices $a,r$, the wire index, and the branch. Calling the resulting outputs $\mbf{\sigma}_{d,a,r}$ and $\mbf{\sfk}_{d,a,r}$, we define
	\begin{align*}
		\mbf{\sigma}_{F_d,a}
		 & =\sum_{r=1}^{b_q}2^{r-1}\mbf{\sigma}_{d,a,r}, &
		\mbf{\sfk}_{F_d,a}
		 & =\sum_{r=1}^{b_q}2^{r-1}\mbf{\sfk}_{d,a,r}
		\PMod q.
	\end{align*}
	The vector algorithms output the vertical concatenations of these $t$ blocks.

	If every scalar invocation satisfies the property in \cref{itm:cyclic-ahmac-correctness} and $\beta_{d,a,r}=C_{d,a,r}(\mathbf{x})$, then for each $a\in[t]$ we have
	\begin{align*}
		\mbf{\sigma}_{F_d,a}
		 & =\sum_{r=1}^{b_q}2^{r-1}
		\left(\beta_{d,a,r}\mathbf{s}+\mbf{\sfk}_{d,a,r}\right)         \\
		 & =\left(\sum_{r=1}^{b_q}2^{r-1}\beta_{d,a,r}\right)\mathbf{s}
		+\mbf{\sfk}_{F_d,a}                                             \\
		 & =F_d(\mathbf{x})[a]\mathbf{s}+\mbf{\sfk}_{F_d,a}
		\PMod q.
	\end{align*}
	The first equality substitutes the scalar invariant, the second distributes the sum, and the third uses the binary expansion of the $a$th output coordinate. Stacking these identities gives the tensor relation for $F_d$; repeating the argument for each $d\in[D]$ proves the simultaneous tuple statement.

	Across the fixed tuple, the total number of scalar invocations is multiplied by at most $Dt\log_2q$. We include all their wire occurrences in the counts of \cref{eq:cyclic-failure-bound}; identical canonical functions reuse the same labels and need no separate event. The resulting union bound remains negligible because $D$, $t$, $\log q$, and every circuit size are polynomially bounded. Evaluation reuses the same transition data and only performs circuit-dependent computation, so neither its public size nor its setup depends on any $F_d$ or its depth.
\end{proof}

\subsection{Bootstrapped Multi-Key Encryption}

In our adaptation of expand-then-bootstrap~\cite{C:BraPer16,EC:MukWic16}, each client broadcasts the native self-encryption in~\cref{eq:native-self-encryption} before learning the other public keys. Once all keys are public, each party expands the ciphertexts locally in joint-secret order. This gives each party one joint $\GSW$ ciphertext for each bit the refresh circuit reads.

For setup and key generation in the bootstrapped scheme, we implement $\BootMkfheSetup$ and $\BootMkfheKeyGen$ with $\JointCircularSetup$ and $\JointCircularKeyGen$, respectively. The native encryption algorithm $\BootMkfheEnc$ returns a source ciphertext under one public key, and $\BootMkfheRateEnc$ uses this format to encrypt its stream key. Once we know the complete ordered key tuple, we apply $\MkfheExpand$ to obtain a joint ciphertext.

We evaluate gates only on expanded joint ciphertexts and use $\BootMkfheEval$ to refresh the output ciphertext after each gate. For native joint decryption, we use $\BootMkfheDec$, and $\BootMkfheRep$ computes the representation vector defined in~\cref{lem:mkfhe-evaluated-noise}.

\begin{lemma}[Self-Encryption, adapted~\cite{C:BraPer16,EC:MukWic16}]\label{lem:expanded-joint-self-encryption}
	Let $\mathbf{s}_{\Lbl{joint}}=(\mathbf{s}_1,\dots,\mathbf{s}_{\PartyCount})$ and let $\mathbf{G}_{\PartyCount}$ be the block-diagonal joint gadget. For every owner $i$ and secret-bit coordinate $a$, define
	\[
		\widehat{\ct}_{i,a}
		\gets\MkfheExpand\left((\pk_j)_{j\in[\PartyCount]},i,\ct_{i,a}^{\Lbl{sk}}\right).
	\]
	Then, except with the source-correctness error of the multi-key scheme,
	\begin{align}
		\mathbf{s}_{\Lbl{joint}}^{\top}\widehat{\ct}_{i,a}
		 & =\Bits(\mathbf{s}_i)[a]\cdot\mathbf{s}_{\Lbl{joint}}^{\top}\mathbf{G}_{\PartyCount}
		+\mathbf{e}_{i,a}^{\top}
		\PMod q,
		 & \norm{\mathbf{e}_{i,a}}_{\infty}
		 & \leq\beta_{\Lbl{sk}}.
		\label{eq:expanded-secret-bit}
	\end{align}
	Ordering the pairs $(i,a)$ as the coordinates of $\Bits(\mathbf{s}_{\Lbl{joint}})$ gives the batch
	\[
		\widehat{\BootKey}
		=\left(\widehat{\ct}_{i,a}\right)_{(i,a)}.
	\]
	Each element of this ordered batch is a joint $\GSW$ ciphertext under the same joint secret. The infinity norm of the batch error is at most $\beta_{\Lbl{sk}}$.
\end{lemma}

\begin{proof}
	We expand each native ciphertext with its auxiliary components and then permute the expanded batch into joint-secret order.

	For each owner $i$ and coordinate $a$, we know from~\cref{eq:native-self-encryption} that the native ciphertext $\ct_{i,a}^{\Lbl{sk}}$ encrypts $\Bits(\mathbf{s}_i)[a]$ under $\pk_i$. Given the complete ordered key tuple, we use~\cref{itm:mkfhe-expanded-invariant} to obtain an integer error row $\mathbf{e}_{i,a}$ such that
	\[
		\mathbf{s}_{\Lbl{joint}}^{\top}\widehat{\ct}_{i,a}
		=\Bits(\mathbf{s}_i)[a]\cdot\mathbf{s}_{\Lbl{joint}}^{\top}\mathbf{G}_{\PartyCount}
		+\mathbf{e}_{i,a}^{\top}\PMod q.
	\]
	By~\cref{itm:mkfhe-source-noise}, the bound $\norm{\mathbf{e}_{i,a}}_{\infty}\leq(h^4+h)E=\beta_{\Lbl{sk}}$ holds simultaneously for all polynomially many pairs $(i,a)$ except with the component scheme's source-correctness error. Our permutation preserves the maximum error norm and places each encrypted bit at its position in $\Bits(\mathbf{s}_{\Lbl{joint}})$.
\end{proof}

\begin{theorem}[Bootstrapped $\MKFHE$, adapted~\cite{STOC:Gentry09,C:BraPer16,EC:MukWic16}]\label{thm:bootstrapped-mkfhe}
	Under our variant of circular $\LWE$ in \cref{def:joint-circular-lwe}, there is a static scheme $\BootMkfhe$ for every polynomial owner bound with the following properties.
	\begin{enumerate}
		\item\label{itm:boot-mkfhe-setup} Setup fixes the owner bound and the internal augmented-decryption circuit, but it receives no depth bound for the evaluated circuit.
		\item\label{itm:boot-mkfhe-correctness} For every polynomial-size Boolean circuit $C$, input $\mathbf{x}$, and tuple $\ct_{\mathbf{x}}$ whose entries are either joint ciphertexts obtained by expanding honestly generated native ciphertexts relative to one complete ordered public-key tuple or trivial joint ciphertexts from $\MKFHETrivial$, let $\widehat{\BootKey}$ be the ordered batch of \cref{lem:expanded-joint-self-encryption} for the same tuple. If
		      \[
			      \mathbf{r}\gets\BootMkfheRep\left(\BootMkfheEval(\widehat{\BootKey},C,\ct_{\mathbf{x}})\right),
		      \]
		      then, except with negligible probability, $\mathbf{r}\in\ZZ_q^{\PartyCount\SecretDim}$ satisfies $\langle\mathbf{r},\mathbf{s}_{\Lbl{joint}}\rangle=C(\mathbf{x})q/2+e\PMod q$ with $\abs{e}\leq\BootErrorBound$. The bound depends on $(\lambda,\PartyCount)$ and not on the evaluated depth.
		\item\label{itm:boot-mkfhe-security} Polynomial ciphertext batches are semantically secure for static corruptions in the presence of the native circular public material. Expansion, ordered batch formation, bootstrapping, and representation extraction are deterministic public post-processing.
		\item\label{itm:boot-mkfhe-rate} The algorithm $\BootMkfheRateEnc$ returns a masked body and $\lambda$ native source ciphertexts. Its broadcast length is $\ShortDim+\poly(\lambda,\PartyCount)$ per client. Expanding these ciphertexts after all public keys become available is deterministic local computation and sends no message.
		\item\label{itm:boot-mkfhe-modulus} For every prescribed polynomial $r$, the parameters may be selected so that $q$ has polynomial bit length and $q/\max\{1,\BootErrorBound\}$ exceeds $2^{r(\lambda)}$, as required in \cref{def:joint-circular-lwe}.
	\end{enumerate}
\end{theorem}

\begin{proof}
	A bootstrapped gate treats its input ciphertexts as public constants and homomorphically evaluates their decryption and one $\NAND$ gate on the encrypted bits of the joint secret. The input errors decide whether the hardwired ciphertexts decrypt correctly, but they do not enter the new ciphertext's noise. The new noise begins with the expanded self-encryptions, so every gate returns to one setup-fixed error bound.

	The setup fixes a Boolean circuit that, on input $\Bits(\mathbf{s}_{\Lbl{joint}})$ and two hardwired ciphertexts $\ct_0,\ct_1$, computes
	\[
		\NAND\left(\MKFHEDec_{\mathbf{s}_{\Lbl{joint}}}(\ct_0),\MKFHEDec_{\mathbf{s}_{\Lbl{joint}}}(\ct_1)\right).
	\]
	The decryption circuit computes modular inner products, centred comparisons, and one Boolean gate. Carry-save reduction followed by parallel-prefix addition, as in \cref{lem:representation-depth}, gives a constant $c_{\Lbl{aug}}$ for which $D_{\Lbl{aug}},R_{\Lbl{aug}}\leq c_{\Lbl{aug}}\lceil\log_2(2+\PartyCount\SecretDim\log q)\rceil$ after conversion to the $\NAND$ basis. This depth depends on the ciphertext dimensions and not on the target circuit. The parameter tuple includes the resulting number $R_{\Lbl{aug}}$ of multiplication layers and sets
	\begin{align}
		\BootErrorBound
		 & \cqq\beta_{\Lbl{sk}}(\PartyCount h+1)^{R_{\Lbl{aug}}}.
		\label{eq:boot-error-bound}
	\end{align}
	The definition in \cref{eq:boot-error-bound} agrees with the value fixed in \cref{eq:joint-setup-margins}, and admissibility requires $\BootErrorBound<q/4$.

	We prove correctness by induction over the gates of the target circuit after compiling it to $\NAND$. Every honestly generated native input ciphertext, including every encrypted stream-key bit, is expanded relative to the complete ordered public-key tuple and then has an error at most $\beta_{\Lbl{sk}}$. Every trivial server ciphertext has zero error. A union bound over the polynomial number of source-correctness events makes these input relations and the self-encryption relations hold simultaneously except with negligible probability. Suppose the two inputs to the next gate each have an error smaller than $q/4$. Their hardwired decryption circuits therefore recover the two input bits. By \cref{lem:expanded-joint-self-encryption}, the encrypted inputs to the augmented circuit are the bits of $\mathbf{s}_{\Lbl{joint}}$ with error at most $\beta_{\Lbl{sk}}$. Applying the general recurrence in \cref{lem:mkfhe-evaluated-noise} across $R_{\Lbl{aug}}$ multiplication layers bounds the new ciphertext error by \cref{eq:boot-error-bound}. This completes the induction and proves that the error after every target gate is at most $\BootErrorBound$, regardless of the number of preceding gates.

	The representation procedure is the one in \cref{lem:mkfhe-evaluated-noise}, which multiplies the final matrix ciphertext by a gadget preimage of Hamming weight one, so the scalar representation error is one coordinate of the final error row and remains bounded by $\BootErrorBound$. This proves \cref{itm:boot-mkfhe-correctness}; the construction of $D_{\Lbl{aug}}$ proves \cref{itm:boot-mkfhe-setup}.

	For security, we order the honest owners and apply \cref{itm:jctlwe-encryption} to each owner's ordinary challenge-ciphertext batch while retaining that owner's complete real bundle. The multi-owner clause of \cref{def:joint-circular-lwe} lets the reduction include every other public bundle, every other ciphertext batch, and the complete secret states of the corrupted owners as auxiliary information. Each transition changes the selected honest owner's plaintext batch from its left messages to its right messages. After all transitions, every ordinary challenge ciphertext encrypts the right message tuple, while every circular bundle retains its real distribution.

	Expansion, ordered batch formation, gate refresh, and representation extraction apply the same efficient public map to the initial and final distributions. We apply the data-processing inequality to carry the preceding indistinguishability through all four procedures and prove \cref{itm:boot-mkfhe-security}. \Cref{lem:circular-semantic-security} then gives the rate-one wrapper and proves \cref{itm:boot-mkfhe-rate}; we use the tunable parameter clause in \cref{def:joint-circular-lwe} to obtain \cref{itm:boot-mkfhe-modulus}.
\end{proof}

Both depth-independent components use the same secret and moduli, so their shared parameter choice must satisfy cyclic correctness, bootstrapping correctness, and distributed flooding simultaneously.

\begin{corollary}[Circular Parameters]\label{cor:circular-parameters}
	Under \cref{def:joint-circular-lwe}, for every admissible family we may choose parameters of polynomial bit length in $\lambda$ such that
	\begin{enumerate}
		\item\label{itm:circular-parameters-margin} the cyclic ratios in \cref{eq:cyclic-parameter-ratios} are negligible, $\CircularFloodWidth\geq2^{\lambda+2}\BootErrorBound$, and $4(\BootErrorBound+(\PartyCount+1)\CircularFloodWidth)<q$; and
		\item\label{itm:circular-parameters-size} the secret dimension, $q$, $Q$, every public key, every native self-encryption batch, and every set of cyclic transition data have bit length $\poly(\lambda)$ for every admissible family, independently of the evaluated circuit.
	\end{enumerate}
\end{corollary}

\begin{proof}
	We fix both moduli and all bounds before sampling any owner bundle and check the arithmetic conditions in~\cref{def:joint-circular-lwe}. For $z=\lambda+\PartyCount+2$, we choose constants $a,c$ so that $z^a$ bounds the polynomial in~\cref{itm:boot-mkfhe-modulus} and $z^c$ bounds $E,B_s,B_u,B_\chi$. Next, we set $L=a+c+4$, $\SecretDim=z^{L+4}$, $\log_2q=z^{L+1}$, $h=\SecretDim\lceil\log_2q\rceil+2\lambda$, $B_t=2^\lambda B_s$ and $B_{\widetilde\chi}=2^\lambda\SecretDim B_sB_\chi$, rounding truncation bounds upwards as needed. We then take $\alpha=q\cdot2^{z^{L+2}}$ and $Q=\alpha q$. Since $\PartyCount=\poly(\lambda)$, all integers have polynomial bit length.

	The augmented circuit has $R_{\Lbl{aug}}=\bigO(\log z)$, and since $h,E$ are polynomial, we have $\log_2\beta_{\Lbl{sk}}=\bigO(\log z)$. Hence,
	\[
		\log_2\BootErrorBound
		=\log_2\beta_{\Lbl{sk}}+R_{\Lbl{aug}}\log_2(\PartyCount h+1)
		=\bigO((\log z)^2).
	\]
	Thus, $\log_2\CircularFloodWidth\leq\lambda+\bigO((\log z)^2)$. For sufficiently large $\lambda$, $\log_2q=z^{L+1}$ gives $\BootErrorBound<q/4$, $4(\BootErrorBound+(\PartyCount+1)\CircularFloodWidth)<q$ and $\log_2(q/\max\{1,\BootErrorBound\})>z^a$.

	We bound the first cyclic ratio by $z^{L+c+4}/2^{z^{L+1}}$, which is negligible, and then use $B_{\Lbl{mul}}=B_{\widetilde\chi}+\SecretDim qB_\chi$ to obtain
	\[
		\frac{\SecretDim\LocalRoundConsT B_t}{\alpha}
		\leq\frac{\poly(z)2^\lambda}{q2^{z^{L+2}}}
		\quad\text{and}\quad
		\frac{\SecretDim\LocalRoundConsT B_{\Lbl{mul}}}{\alpha}
		\leq\frac{\poly(z)}{2^{z^{L+2}}}+\frac{\poly(z)2^\lambda}{q2^{z^{L+2}}},
	\]
	so both ratios are negligible. The native modulus-to-error condition remains feasible because $\log(q/E)=\bigO(z^{L+1})=o(\SecretDim)$.

	By~\cref{eq:joint-setup-margins}, we have
	\[
		\CircularFloodWidth
			=2^{\lceil\log_2\max\{1,\BootErrorBound\}\rceil+\lambda+2}
		\geq2^{\lambda+2}\BootErrorBound.
	\]
	Hence, we obtain~\cref{itm:circular-parameters-margin}. Our schedule is independent of the target circuit, and the polynomially many native public matrices over $\ZZ_q$ or $\ZZ_Q$ have polynomial bit length. Thus, we establish~\cref{itm:circular-parameters-size} and arithmetic feasibility in~\cref{def:joint-circular-lwe}.
\end{proof}

%% file: sections/depth-unbounded-extension.tex
\section{The Depth-Unbounded Extension}\label{sec:arbitrary-depth}

In the bounded construction, the $\MKFHE$ modulus grows with the accumulated noise, and the $\AHMAC$ stores one transition per level. Under the circular-$\LWE$ variant of~\cref{sec:circular-lwe-tools}, we remove both dependencies on depth. We use each client's $\MKFHE$ secret block as both cyclic secrets of~\cref{thm:cyclic-ahmac}. After each gate, we bootstrap as in~\cref{thm:bootstrapped-mkfhe} to restore the setup noise bound. Tensor initialisation and output randomisation remain unchanged.

\subsection{The Depth-Independent Representation}

In the notation of~\cref{sec:construction}, we expand native ciphertexts locally once we know all public keys.

For public bodies $\mathbf{u}=(\RateBody{j})_{j\in[\PartyCount]}$ and output $o$, we let $C_{\mathbf{u},o}^{\Lbl{rate}}$ map $\mathbf{x}$ and $(\StreamKey_j)_j$ to
\[
	C_o\left(\mathbf{x},\left(\RateBody{j}\xor\left(\StreamPrfEval(\StreamKey_j,b)\right)_{b\in[\ShortDim]}\right)_{j\in[\PartyCount]}\right).
\]
In $\BootRepCompile$, we encode each formal server wire $X_a$ as
\[
	\MKFHETrivial(X_a)=X_a\cdot\mathbf{G}_{\PartyCount}
\]
and hardwire the expanded stream-key ciphertexts and the ordered bootstrapping batch. We use a fixed topological order and canonical binary operations for $\BootMkfheEval$, followed by $\BootMkfheRep$ and then client-block projection.

\begin{lemmaE}[Representation Compilation]\label{lem:boot-representation-compiler}
	The deterministic public procedure $\BootRepCompile$ returns $\RepFunction{C,j}$ and its canonical binary realisation $\RepCircuit{C,j}$ for every client $j$. For every $\mathbf{x}\in\bits^{\ServerDim}$ and output coordinate $o$, let
	\begin{align*}
		\ct_{\mathbf{x}}^{\Lbl{srv}}
		 & \cqq\left(\MKFHETrivial(\mathbf{x}[a])\right)_{a\in[\ServerDim]},                    \\
		\ct^{\Lbl{key}}
		 & \cqq\left(\widehat{\ct}^{\Lbl{k}}_{j,a}\right)_{j\in[\PartyCount],a\in[\lambda]}, \\
		\ct_o^{\Lbl{boot}}(\mathbf{x})
		 & \gets\BootMkfheEval\left(
		\widehat{\BootKey},C_{\mathbf{u},o}^{\Lbl{rate}},
		\left(\ct_{\mathbf{x}}^{\Lbl{srv}},\ct^{\Lbl{key}}\right)
		\right),                                                                                \\
		\mathbf{r}_o(\mathbf{x})
		 & \gets\BootMkfheRep\left(\ct_o^{\Lbl{boot}}(\mathbf{x})\right).
	\end{align*}
	Writing $\mathbf{r}_{o,j}(\mathbf{x})$ for block $j$ of this vector, the compiler satisfies
	\[
		\RepFunction{C,j}(\mathbf{x})
		=\left(\mathbf{r}_{o,j}(\mathbf{x})\right)_{o\in[\OutputDim]}.
	\]
	Each circuit has size polynomial in $\abs{C}$ and the public parameter lengths. The compiler reads no pair seed, $\OTE$ state, or cyclic transition data and sends no message.
\end{lemmaE}

\begin{deferproof}{lem:boot-representation-compiler}
	We prove by induction in topological order that substitution of $\mathbf{x}$ commutes with the deterministic public evaluator's matrix operations. Each matrix entry is a public constant or a Boolean circuit in the server wires.

	For each $X_a$, substitution gives $\MKFHETrivial(\mathbf{x}[a])$, while the expanded stream-key ciphertexts, rate bodies and bootstrapping ciphertexts remain fixed public constants. Now suppose that substitution gives the concrete input ciphertexts for a gate. In $\BootMkfheEval$, both evaluation and refresh use fixed deterministic matrix operations, so substitution commutes with both. Thus, we recover the concrete ciphertext at every rate-circuit output. The deterministic map $\BootMkfheRep$ and the fixed client-block projections preserve equality, so we obtain both identities.

	The rate-one circuit has size polynomial in $\abs{C}$ and the supported dimensions, and each gate adds one copy of the augmented decryption circuit fixed at setup. Each copy has size polynomial in the public parameter lengths, and the polynomial-size symbolic operations and projections preserve this polynomial bound. The depth may grow with $C$, but setup takes neither the depth nor any depth-dependent reusable public value. We compile deterministically from public inputs alone, without messages, cyclic transition data or $\OTE$ state, so the output is independent of the pair seed and $\OTE$ coins.
\end{deferproof}

By~\cref{lem:cyclic-ahmac-vector}, we evaluate $\RepFunction{C,j}$ at arbitrary depth using cyclic data whose size is independent of $C$, unlike in~\cref{lem:representation-depth}.

With the parameters of~\cref{cor:circular-parameters}, we keep the unpadded canonical context $\EvaluationContext{C}{o}\in\bits^{*}$ and the mask range $\ZZ_q$. To set the flooding interval, we replace $\MkfheEvalBound$ with $\BootErrorBound$ and obtain $[-\CircularFloodWidth,\CircularFloodWidth)\cap\ZZ$.

\subsection{The Construction}

\begin{constructionbox}[fontupper=\BoxTextSize]{Depth-Unbounded Reusable $(n+1)$-Party $\RSMS$}{circular-rsms}
	\subparhead{$\crs\sample\CircularRsmsSetup(\unary{\lambda},\unary{\familyparam})$}
	We use a common power-of-two modulus for all components without specifying a depth bound.
	\begin{itemize}
		\item We read $(\ServerDim,\ShortDim,\PartyCount,\OutputDim)$ from the circuit-family parameter $\familyparam$.
		\item We sample $\JointCircularParams\sample\JointCircularSetup(\unary{\lambda},\unary\PartyCount)$ with the circular parameters of \cref{cor:circular-parameters}, read $(\pp,\SecretDim,q,Q,\BootErrorBound,\CircularFloodWidth)$ from $\JointCircularParams$, and sample $\OteKey\sample\OteSetup(\unary{\lambda})$ using the specialisation to the common modulus $q$ from \cref{thm:tensor-initialization}.
		\item We set $L_{\Lbl{pair}}=\SecretDim\log_2Q$ and instantiate $\MaskPrf$ as a variable-input master family from $\bits^{*}$ to $\bits^{L_{\Lbl{pair}}}$ with a $\lambda$-bit key. Its mask branch queries the master family on the prefix-free label $\langle\Lbl{mask},\theta\rangle$, takes the first $\log_2q$ output bits, and reads them as an element of $\ZZ_q$. Its cyclic branch queries the same family on a prefix-free label beginning with $\Lbl{cyc}$ and reads the complete output as an element of $\ZZ_Q^{\SecretDim}$. The leading domain tags make the query sets disjoint. We instantiate $\FloodPrf$ independently as a variable-input family with output length $\log_2(2\CircularFloodWidth)$ and read its output as an element of $[-\CircularFloodWidth,\CircularFloodWidth)\cap\ZZ$. Since every range size is a power of two, these interpretations introduce no bias.
		\item We output $\crs\gets(\familyparam,\JointCircularParams,\pp,\OteKey,\ServerDim,\ShortDim,\PartyCount,\OutputDim,\SecretDim,q,Q,\BootErrorBound,\CircularFloodWidth,\StreamPrf,\MaskPrf,\FloodPrf)$.
	\end{itemize}

	\subparhead{$(\PublicEncoding{i},\PreState{i},(\ChannelMessage{i}{j})_{j>i})\sample\CircularRsmsEncode(\crs,i,\mathbf{x}_i)$}
	If party $i$ is a client, we derive bootstrapping and authentication data from one Gaussian secret.
	\begin{itemize}
		\item We read $\crs$, check the input domain, and sample $\FloodSeed{i}\sample\FloodPrfGen(\unary{\lambda})$.
		\item If $i=0$, we sample $(h_0,\psi_0)\sample\OTEHash(\OteKey,\mathbf{x}_0)$. For every $j\in[\PartyCount]$, we sample $\PairSeed{0}{j}\sample\MaskPrfGen(\unary{\lambda})$ and set $\ChannelMessage{0}{j}\gets\PairSeed{0}{j}$. We output $\PublicEncoding{0}\gets h_0$ and retain $\PreState{0}\gets(\mathbf{x}_0,\psi_0,\FloodSeed{0},(\PairSeed{0}{j})_{j\in[\PartyCount]})$.
		\item If $i\in[\PartyCount]$, we run $\JointCircularKeyGen(\JointCircularParams)$ and write its output as
		      \[
			      (\sk_i,\mathbf{s}_i,\MacSecret{i},\OwnerBundle{i}).
		      \]
		      We read $\OwnerBundle{i}=(\pk_i,\BootKey_i,\MacEvalKey{i})$ and have $\mathbf{s}_i=\MKFHESecretBlock(\sk_i)$. The native batch $\BootKey_i$ encrypts $\Bits(\mathbf{s}_i)$ under $\pk_i$ in the format accepted by $\MkfheExpand$; the cyclic transition data in $\MacEvalKey{i}$ uses the same short secret.
		\item If $i\in[\PartyCount]$, we sample $(\RateBody{i},\RateCipher{i})\sample\BootMkfheRateEnc(\pk_i,\mathbf{x}_i)$, where $\RateCipher{i}=(\ct^{\Lbl{k}}_{i,a})_{a\in[\lambda]}$ is a batch of native source ciphertexts under $\pk_i$. The batch stays unexpanded during encoding. We also sample $(E_i,\phi_i)\sample\OteEnc(\OteKey,\mathbf{s}_i)$ and publish $\PublicEncoding{i}\gets(\OwnerBundle{i},\RateBody{i},\RateCipher{i},E_i)$.
		\item If $i\in[\PartyCount]$, then for every $j>i$ we sample $\PairSeed{i}{j}\sample\MaskPrfGen(\unary{\lambda})$ and set $\ChannelMessage{i}{j}\gets\PairSeed{i}{j}$. We retain $\PreState{i}\gets(\sk_i,\MacSecret{i},\phi_i,\FloodSeed{i},(\PairSeed{i}{j})_{j>i})$.
	\end{itemize}

	\subparhead{$\OutputMessage{i}\gets\CircularRsmsEval(\crs,(\PublicEncoding{j})_{j=0}^{\PartyCount},C,i,\LocalState{i})$}
	We use cyclic $\AHMAC$ for authentication and randomise shares as in the bounded-depth protocol.
	\begin{itemize}
		\item We read $\LocalState{i}$ as $(\PreState{i},(\ChannelMessage{j}{i})_{j<i})$ and set $\PairSeed{j}{i}\gets\ChannelMessage{j}{i}$ for every $j<i$, and we also read each public owner bundle as $\OwnerBundle{j}=(\pk_j,\BootKey_j,\MacEvalKey{j})$.
		\item Once every public key is available, we locally compute
		      \begin{align*}
			      \widehat{\BootKey}
			       & \gets\left(
			              \MkfheExpand\left((\pk_{\ell})_{\ell\in[\PartyCount]},j,\ct_{j,a}^{\Lbl{sk}}\right)
			      \right)_{(j,a)},                                                                               \\
			      \widehat{\ct}^{\Lbl{k}}_{j,a}
			       & \gets\MkfheExpand\left((\pk_{\ell})_{\ell\in[\PartyCount]},j,\ct_{j,a}^{\Lbl{k}}\right)
			      \quad\text{for every }j\in[\PartyCount]\text{ and }a\in[\lambda],                              \\
			      \widehat{\RateCipher{j}}
			       & \gets\left(\widehat{\ct}^{\Lbl{k}}_{j,a}\right)_{a\in[\lambda]}
			      \quad\text{for every }j\in[\PartyCount].
		      \end{align*}
		      We write $\ct_{j,a}^{\Lbl{sk}}$ for coordinate $a$ of $\BootKey_j$ and order pairs $(j,a)$ as in the joint secret. Each element of the expanded batch jointly encrypts the corresponding bit of $\Bits(\JointSecret)$ by \cref{lem:expanded-joint-self-encryption}. We deterministically expand both families to joint ciphertexts under the same ordered keys and form the batch locally without communication.
		\item We compute
		      \[
			      \left(\RepFunction{C,j},\RepCircuit{C,j}\right)_{j\in[\PartyCount]}
			      \gets
			      \BootRepCompile\left(
			      \JointCircularParams,\widehat{\BootKey},
			      \left(\RateBody{j},\widehat{\RateCipher{j}}\right)_{j\in[\PartyCount]},C
			      \right).
		      \]
		\item If $i=0$, then for every $j\in[\PartyCount]$ we compute $\mathbf{v}_j\gets\OTEHashEval(\OteKey,E_j,\psi_0)$ and
		      \[
			      \EvaluatedTag{j}\gets\CyclicAhmacVectorEvalTag(\PairSeed{0}{j},\MacEvalKey{j},\RepFunction{C,j},\mathbf{x}_0,(\mathbf{v}_j[a])_{a\in[\ServerDim]}).
		      \]
		      We set $\RawShare{0}\gets\sum_{j=1}^{\PartyCount}\BlockContract{}{\EvaluatedTag{j}}$.
		\item If $i\in[\PartyCount]$, we compute $\mathbf{w}_i\gets\OTEEncEval(\OteKey,h_0,\phi_i)$ and set $\InitKey{i}{a}\gets-\mathbf{w}_i[a]$ for every $a\in[\ServerDim]$. We compute
		      \[
			      \EvaluatedKey{i}\gets\CyclicAhmacVectorEvalKey(\PairSeed{0}{i},\MacSecret{i},\MacEvalKey{i},\RepFunction{C,i},(\InitKey{i}{a})_{a\in[\ServerDim]})
		      \]
		      and set $\RawShare{i}\gets-\BlockContract{}{\EvaluatedKey{i}}$.
		\item For every $o\in[\OutputDim]$, we set $\theta\gets\EvaluationContext{C}{o}$ and output
		      \[
			      \OutputMessage{i}[o]\gets\RawShare{i}[o]+\FloodPrfEval(\FloodSeed{i},\theta)+\sum_{j>i}\MaskPrfEval(\PairSeed{i}{j},\theta)-\sum_{j<i}\MaskPrfEval(\PairSeed{j}{i},\theta)\PMod q.
		      \]
	\end{itemize}

	\subparhead{$\ReconstructedOutput\gets\CircularRsmsReconstruct(\crs,(\OutputMessage{i})_{i=0}^{\PartyCount})$}
	We check that every message lies in $\ZZ_q^{\OutputDim}$ and output $\ReconstructedOutput\gets\RoundBit(\sum_{i=0}^{\PartyCount}\OutputMessage{i})$.
\end{constructionbox}

After simultaneous delivery, we set $\LocalState{i}\gets(\PreState{i},(\ChannelMessage{j}{i})_{j<i})$ and then use one public round to evaluate each circuit.

\subsection{Correctness and Security}

\begin{lemmaE}[Unbounded-Depth Reconstruction]\label{lem:circular-raw-reconstruction}
	Fix a circuit $C$ in~\cref{alg:circular-rsms} and an output coordinate $o$. Suppose that tensor initialisation satisfies \cref{eq:tensor-initialization}, that for every client the cyclic vector evaluation of \cref{lem:cyclic-ahmac-vector} turns its input relations into its output relation, and that the bootstrapped relation of \cref{itm:boot-mkfhe-correctness} holds at $o$. Then
	\[
		\sum_{i=0}^{\PartyCount}\RawShare{i}[o]
		=C_o(\mathbf{x}_0,\mathbf{X})\cdot q/2+e_o\PMod q
		\quad\text{with}\quad
		\abs{e_o}\leq\BootErrorBound.
	\]
\end{lemmaE}

\begin{deferproof}{lem:circular-raw-reconstruction}
	From the tensor shares, we obtain the input relations of the cyclic $\AHMAC$ and then use cyclic evaluation to obtain the authenticated representation. Applying~\cref{lem:raw-reconstruction} to this representation, we recover the bootstrapped decryption inner product.

	For client $j$ and server coordinate $a$, we know from~\cref{eq:tensor-initialization} that $\mathbf{v}_j[a]+\mathbf{w}_j[a]=\mathbf{x}_0[a]\cdot\mathbf{s}_j\PMod q$. We set $\InitKey{j}{a}=-\mathbf{w}_j[a]$, so
	\[
		\mathbf{v}_j[a]
		=\mathbf{x}_0[a]\cdot\mathbf{s}_j+\InitKey{j}{a}
		\PMod q.
	\]
	These are the input relations of the cyclic $\AHMAC$ under the secret $\mathbf{s}_j$, which also authenticates the outputs. By vector evaluation, we obtain $\EvaluatedTag{j}[o,b]=\mathbf{r}_{o,j}(\mathbf{x}_0)[b]\cdot\mathbf{s}_j+\EvaluatedKey{j}[o,b]$ for every $b\in[\SecretDim]$, as in~\cref{eq:authenticated-representation}. The raw shares of~\cref{alg:circular-rsms} have the form required by \cref{lem:raw-reconstruction}, so their sum is $\langle\mathbf{r}_o(\mathbf{x}_0),\JointSecret\rangle$. By~\cref{lem:boot-representation-compiler}, at the server input $\mathbf{x}_0$ the vector $\mathbf{r}_o(\mathbf{x}_0)$ represents the bootstrapped evaluation of $C$ on the expanded stream-key ciphertexts and trivial server ciphertexts. The bootstrapped relation then implies that the inner product equals $C_o(\mathbf{x}_0,\mathbf{X})\cdot q/2+e_o$ for an integer $e_o$ with $\abs{e_o}\leq\BootErrorBound$. This bound does not depend on the depth because after each gate we restore the bound in \cref{eq:boot-error-bound}.
\end{deferproof}

\begin{theoremE}[Correctness]\label{thm:circular-rsms-correctness}
	For every polynomial tuple of polynomial-size Boolean circuits fixed independently of setup, the protocol in~\cref{alg:circular-rsms} correctly reconstructs all evaluations except with negligible probability. Setup receives no bound on the depths of these circuits.
\end{theoremE}

\begin{deferproof}{thm:circular-rsms-correctness}
	Unless one of three component failures occurs, we obtain from \cref{lem:circular-raw-reconstruction} the hypothesis of \cref{itm:output-layer-correctness} with $B=\BootErrorBound$ for every circuit and output coordinate. By \cref{eq:joint-setup-margins,itm:circular-parameters-margin}, $\CircularFloodWidth$ and $q$ satisfy the parameter hypotheses of \cref{lem:output-layer}. Every flood lies in $[-\CircularFloodWidth,\CircularFloodWidth)$, so we recover the prescribed bit. Both the bootstrapped evaluator of \cref{itm:boot-mkfhe-setup} and the cyclic transition data of \cref{itm:cyclic-ahmac-reuse} are independent of the depth.

	Let $t$ be the number of prescribed circuits and let $\mathcal{F}_{\Lbl{init}}$ be the failure of tensor initialisation. Let $\mathcal{F}_{\Lbl{cyc},j}$ be the event that some prescribed vector evaluation for client $j$ violates its output relation although its input relations hold. Next, let $\mathcal{F}_{\Lbl{boot},r,o}$ be the failure of the bootstrapped relation for circuit $r$ at coordinate $o$. By~\cref{itm:tensor-correctness}, $\Prob[\mathcal{F}_{\Lbl{init}}]$ is at most a negligible $\epsilon_{\Lbl{init}}(\lambda)$, and by~\cref{itm:boot-mkfhe-correctness}, each $\Prob[\mathcal{F}_{\Lbl{boot},r,o}]$ is at most a negligible $\epsilon_{\Lbl{boot}}(\lambda)$. In the compiler of \cref{lem:boot-representation-compiler}, we use only public parameters, rate bodies, expanded ciphertexts and the circuits. The input relations depend only on $\mathbf{x}_0$, $\mathbf{s}_j$ and the $\OTE$ coins. We sample $\PairSeed{0}{j}$ independently of all these values, so both the compiled circuits and the input relations are independent of $\PairSeed{0}{j}$. The $\PRF$ transfer in the proof of \cref{thm:cyclic-ahmac} is another reduction to the pair $\PRF$, so in this section we let $\epsilon_{\Lbl{prf,pair}}(\lambda)$ bound its advantage as well as those in~\cref{lem:output-layer}. With the bound $\epsilon_{\Lbl{cyc,rf}}$ defined after \cref{eq:cyclic-failure-bound}, we then obtain $\Prob[\mathcal{F}_{\Lbl{cyc},j}]\leq\epsilon_{\Lbl{cyc,rf}}(\lambda)+\epsilon_{\Lbl{prf,pair}}(\lambda)$. By a union bound, we obtain
	\[
		\Prob[\mathcal{F}_{\Lbl{corr}}^{\Lbl{circ}}]
		\leq\epsilon_{\Lbl{init}}(\lambda)
		+\PartyCount\left(\epsilon_{\Lbl{cyc,rf}}(\lambda)+\epsilon_{\Lbl{prf,pair}}(\lambda)\right)
		+t\OutputDim\cdot\epsilon_{\Lbl{boot}}(\lambda)
		=\negl(\lambda).
	\]
	For repeated circuits, we reuse the same $\PRF$ values without adding events.
\end{deferproof}

\begin{theoremE}[Static Security]\label{thm:circular-rsms-security}
	Assume our variant of circular $\LWE$ in~\cref{def:joint-circular-lwe} together with plain $\LWE$ with a subexponential modulus-to-noise ratio. For honestly generated keys and every polynomial tuple of polynomial-size Boolean circuits fixed independently of setup, the protocol in~\cref{alg:circular-rsms} has the following properties.
	\begin{enumerate}
		\item\label{itm:circular-security-simulation} It satisfies the static semi-honest simulation requirement of~\cref{def:depth-unbounded-rsms}.
		\item\label{itm:circular-security-input-hiding} It satisfies the marginal input-hiding requirement of~\cref{def:reusable-multiparty-sms}, adaptively in the challenge inputs and selectively in the challenge index and family parameter.
		\item\label{itm:circular-security-bound} For a static corruption set with honest complement $\calH$ and $\ContextCount$ distinct evaluation contexts, every transcript distinguisher has advantage at most
		      \begin{align*}
			       & \epsilon_{\Lbl{corr}}^{\Lbl{circ}}(\lambda)
			      +\abs{\calH}\epsilon_{\Lbl{prf,fl}}(\lambda)
			      +\binom{\abs{\calH}}{2}\epsilon_{\Lbl{prf,pair}}(\lambda)
			      +\ContextCount\frac{\BootErrorBound}{2\CircularFloodWidth} \\
			       & \quad+\epsilon_{\Lbl{ote,init}}(\lambda)
			      +\abs{\calH\cap[\PartyCount]}\epsilon_{\Lbl{owner}}(\lambda),
		      \end{align*}
		      where every named $\epsilon$ is negligible.
	\end{enumerate}
\end{theoremE}

\begin{deferproof}{thm:circular-rsms-security}
	As in the bounded case, we remove the output layer with \cref{lem:output-layer}, simulate the $\OTE$ values, and then replace each honest owner bundle together with its rate-one encoding. We simulate the $\OTE$ values first because $E_j=\OteEnc(\OteKey,\mathbf{s}_j)$ depends on the secret behind the bundle. Next, we replace the public key, the self-encryptions, the cyclic transition data and the rate-one encoding together because they all derive from one Gaussian secret.

	\subparhead{Input Hiding} For the server, the challenge encoding is the hash $h_0$. By adaptive hasher privacy in~\cref{itm:tensor-privacy}, the gap is at most $2\epsilon_{\Lbl{ote,h}}(\lambda)$. For client $i$, the encoding contains the real owner bundle, a rate-one encoding of the challenge input and $E_i=\OteEnc(\OteKey,\mathbf{s}_i)$. By adaptive encoder privacy, we replace $E_i$ by $E_i^{\Lbl{sim}}$ and keep the bundle and the rate-one encoding as the sampler's state. Since $E_i^{\Lbl{sim}}$ is independent of the secret, we apply~\cref{lem:circular-semantic-security} to change the rate-one encoding of $\mathbf{x}_i^0$ to one of $\mathbf{x}_i^1$ while keeping the real bundle. After we reverse the first step, the gap for the client is at most $2\epsilon_{\Lbl{ote,e}}(\lambda)+\epsilon_{\Lbl{rate}}^{\Lbl{circ}}(\lambda)$, which proves \cref{itm:circular-security-input-hiding}.

	\subparhead{Simulation} If $\calH$ is empty, the simulator receives every input and reproduces the execution, so we may assume that $\calH\neq\emptyset$. We define $\Theta$, $\ContextCount$ and $\mu_{\theta}$ as in the proof of \cref{thm:rsms-security} and let $t$ be the number of prescribed circuits. After each replacement, we recompute every deterministic evaluation. Let $\mathcal{G}_{\Lbl{circ}}$ be the complement of the union of the events $\mathcal{F}_{\Lbl{init}}$, $\mathcal{F}_{\Lbl{cyc},j}$ and $\mathcal{F}_{\Lbl{boot},r,o}$ from the proof of \cref{thm:circular-rsms-correctness}, and set
	\[
		\epsilon_{\Lbl{corr}}^{\Lbl{circ}}(\lambda)
		\cqq\epsilon_{\Lbl{init}}(\lambda)
		+\PartyCount\left(\epsilon_{\Lbl{cyc,rf}}(\lambda)+\epsilon_{\Lbl{prf,pair}}(\lambda)\right)
		+t\OutputDim\epsilon_{\Lbl{boot}}(\lambda).
	\]
	After the output-layer step, we use a random function on client $j$'s server edge if and only if $j$ lies in $\mathcal J_{\Lbl{rf}}=\{j\in[\PartyCount]\mid 0\in\calH\text{ and }j\in\calH\}$.

	\begin{figure}[!hbt]
		\centering
		\begin{hybridbox}
			\subparhead{$\Hyb^{\Lbl{circ}}_0$} We run the real experiment from \cref{def:reusable-multiparty-sms} with the arbitrary-depth construction in \cref{alg:circular-rsms}.

			\subparhead{$\Hyb^{\Lbl{circ}}_1$} We replace the pair function of every honest--honest edge by \hybchange{a lazy variable-input random function} with the same tagged projections. At every $\theta\in\Theta$, we sample \hybchange{the honest floods uniformly from $[-\CircularFloodWidth,\CircularFloodWidth)\cap\ZZ$ and the honest messages uniformly from the affine set \cref{eq:honest-affine-sum}}. Other values remain as in $\Hyb^{\Lbl{circ}}_0$.

			\subparhead{$\Hyb^{\Lbl{circ}}_2$} If the server is honest, we replace its hash by \hybchange{$h_0^{\Lbl{sim}}\sample\OteHashSim(\unary{\lambda},\OteKey)$}. For each honest client $j$, we replace its encoding by \hybchange{$E_j^{\Lbl{sim}}\sample\OteEncSim(\unary{\lambda},\OteKey)$}. Other values remain as in $\Hyb^{\Lbl{circ}}_1$.

			\subparhead{$\Hyb^{\Lbl{circ}}_3$} For each honest client $j$, we replace its owner bundle by \hybchange{$\JointCircularBundle_j^{\Lbl{sim}}\sample\JointCircularIdeal(\JointCircularParams)$} and its rate-one encoding by \hybchange{$\BootMkfheRateEnc(\pk_j,\mathbf{0}^{\ShortDim})$} under the new public key. Other values remain as in $\Hyb^{\Lbl{circ}}_2$.
		\end{hybridbox}
		\caption{Hybrids for the depth-unbounded $\RSMS$ security proof.}
		\label{fig:circular-rsms-hybrids}
	\end{figure}

	\begin{claim}
		\label{clm:circular-transitions}
		The event $\mathcal{G}_{\Lbl{circ}}$ and the hybrids in \cref{fig:circular-rsms-hybrids} satisfy the following.
		\begin{enumerate}
			\item\label{itm:circular-step-correctness} When the oracles of $\LayerSampler$ are independent lazy random functions, as in $\Hyb^{\Lbl{circ}}_1$, we have
			      \[
				      \Prob[\neg\mathcal G_{\Lbl{circ}}]
				      \leq\epsilon_{\Lbl{init}}(\lambda)
				      +\PartyCount\epsilon_{\Lbl{cyc,rf}}(\lambda)
				      +\left(\PartyCount-\abs{\mathcal J_{\Lbl{rf}}}\right)\epsilon_{\Lbl{prf,pair}}(\lambda)
				      +t\OutputDim\epsilon_{\Lbl{boot}}(\lambda)
				      \leq\epsilon_{\Lbl{corr}}^{\Lbl{circ}}(\lambda).
			      \]
			\item\label{itm:circular-step-output} $\Hyb^{\Lbl{circ}}_0$ and $\Hyb^{\Lbl{circ}}_1$ differ by at most $\epsilon_{\Lbl{corr}}^{\Lbl{circ}}(\lambda)+\abs{\calH}\epsilon_{\Lbl{prf,fl}}(\lambda)+\binom{\abs{\calH}}{2}\epsilon_{\Lbl{prf,pair}}(\lambda)+\ContextCount\BootErrorBound/(2\CircularFloodWidth)$.
			\item\label{itm:circular-step-ote} $\Hyb^{\Lbl{circ}}_1$ and $\Hyb^{\Lbl{circ}}_2$ differ by at most $\epsilon_{\Lbl{ote,init}}(\lambda)=\epsilon_{\Lbl{ote,h}}(\lambda)+\abs{\calH\cap[\PartyCount]}\cdot\epsilon_{\Lbl{ote,e}}(\lambda)$.
			\item\label{itm:circular-step-owner} $\Hyb^{\Lbl{circ}}_2$ and $\Hyb^{\Lbl{circ}}_3$ differ by at most $\abs{\calH\cap[\PartyCount]}\cdot\epsilon_{\Lbl{owner}}(\lambda)$.
			\item\label{itm:circular-step-ideal} $\Hyb^{\Lbl{circ}}_3$ is the output of a $\PPT$ simulator that receives only the corrupted inputs and the prescribed outputs.
		\end{enumerate}
	\end{claim}

	\begin{proof}
		The output-layer step needs the probability of $\neg\mathcal{G}_{\Lbl{circ}}$, so we bound it first. Each of the four transitions then follows the bounded proof, with the reduction computing everything outside the replaced values itself.

		\subparhead{Failure Event} The cyclic branch on client $j$'s server edge is a random function if and only if $j\in\mathcal J_{\Lbl{rf}}$. As in the proof of \cref{thm:circular-rsms-correctness}, client $j$'s representation circuits and tensor relations are independent of its server edge. For $j\in\mathcal J_{\Lbl{rf}}$, every cyclic label is a distinct tagged query to a lazy random function, so by~\cref{eq:cyclic-failure-bound} we bound the failure probability for the whole tuple, including the scalar circuits of~\cref{lem:cyclic-ahmac-vector}, by $\epsilon_{\Lbl{cyc,rf}}(\lambda)$. By contrast, for $j\notin\mathcal J_{\Lbl{rf}}$, we retain the real function on the edge. With the $\PRF$ transfer in the proof of \cref{thm:cyclic-ahmac}, we bound the failure probability by $\epsilon_{\Lbl{cyc,rf}}(\lambda)+\epsilon_{\Lbl{prf,pair}}(\lambda)$. We take this probability over the independently sampled seed. In particular, we never treat a seed revealed on a boundary edge as auxiliary input to $\PRF$ security. Tensor initialisation and bootstrapped evaluation use no pair function, so we add their unchanged failure bounds by a union bound.

		\subparhead{Output Layer} We apply \cref{lem:output-layer} with $B=\BootErrorBound$ and $W=\CircularFloodWidth$ since the hypotheses hold by \cref{eq:joint-setup-margins,itm:circular-parameters-margin}. For the pair functions, we use the master family $\MaskPrf$. The mask branch uses the injective map $m(\theta)=\langle\Lbl{mask},\theta\rangle$. In addition, the first $\log_2q$ bits of a uniform output are uniform in $\ZZ_q$ since $q$ is a power of two. The sampler $\LayerSampler$ runs the experiment without the honest flooding keys and the honest--honest seeds. For each client in $\mathcal J_{\Lbl{rf}}$, the sampler queries its oracle on the server edge's cyclic branch at labels beginning with $\Lbl{cyc}$. The domain tags keep these labels outside the image of $m$. A corrupted party computes its raw share from its local state and the public encodings, so the share is a function of the view. The event $\mathcal{G}=\mathcal{G}_{\Lbl{circ}}$ is determined by the coins of $\LayerSampler$ and its oracle answers. On this event, the relation in \cref{itm:output-layer-correctness} holds by \cref{lem:circular-raw-reconstruction}. By the first item, $\epsilon_{\mathcal{G}}=\epsilon_{\Lbl{corr}}^{\Lbl{circ}}(\lambda)$. The real layer is $\Hyb^{\Lbl{circ}}_0$ and the affine layer is $\Hyb^{\Lbl{circ}}_1$.

		\subparhead{Tensor Values} In $\Hyb^{\Lbl{circ}}_1$, no honest message uses a raw share, so the honest $\OTE$ states appear in the view only through $h_0$ and the encodings $E_j$. We replace only these $\OTE$ values here because we must replace the correlated bundle components together.

		If the server is honest, we use adaptive hasher privacy in~\cref{itm:tensor-privacy} to replace $h_0$, with a gap of at most $\epsilon_{\Lbl{ote,h}}(\lambda)$. The sampler keeps the client bundles and encodings, the visible channel messages, the circuits and outputs, the random-function tables and the affine coins as state. In both branches, we use the same polynomial-time completion. For the clients, we apply \cref{lem:hybrid-argument} with $k=\abs{\calH\cap[\PartyCount]}$ and the adaptive encoder-privacy game, and let $\epsilon_{\Lbl{ote,e}}$ be the advantage of the resulting reduction. At step $u\in[k]$, the sampler generates the real bundle and rate-one encoding of the $u$th honest client $j_u$ and the rest of the transcript. It submits $\mathbf{s}_{j_u}$ and keeps everything else as state. For earlier honest clients it uses simulated encodings, and for later clients it uses real ones. The $\OTE$ coins are independent of the bundle coins. From the current encodings, a corrupted server can compute its hasher shares and cyclic tags by public postprocessing.

		\subparhead{Owner Bundles} In $\Hyb^{\Lbl{circ}}_2$, every public value derived from the Gaussian secret of an honest client lies in its bundle or its rate-one encoding, so we apply~\cref{lem:joint-circular-product-extension}. Our reduction embeds the challenge of \cref{thm:bundle-replacement} for one honest client, keeps the simulated $\OTE$ encodings, and generates every other pair, every corrupted key and every visible channel value. To complete the transcript, we repeat the expansion and representation compilation, recompute the contexts and the corrupted parties' values, and then run the affine sampler. In the proof of~\cref{thm:bundle-replacement}, we change the rate-one encoding while the bundle is still real, so we never pair a real secret-dependent value with an independently replaced bundle.

		\subparhead{Simulator} The simulator needs only its inputs to execute $\Hyb^{\Lbl{circ}}_3$. It samples the public parameters as $\CircularRsmsSetup$ does and runs $\CircularRsmsEncode$ on each corrupted input with fresh random coins. For an honest client, it samples an ideal bundle, publishes a rate-one encoding of $\mathbf{0}^{\ShortDim}$ under the bundle's public key, and samples $E_j^{\Lbl{sim}}$. If the server is honest, the simulator publishes $h_0^{\Lbl{sim}}$. On an edge $i<j$ with $i$ corrupted, the seed depends only on the random coins of $i$. The simulator delivers this seed to $j$ if $j$ is corrupted. If $i$ is honest and $j$ is corrupted, the simulator samples a fresh seed and delivers it to $j$. Seeds on honest--honest edges stay outside the view. Next, the simulator evaluates the corrupted floods and draws the honest floods from $[-\CircularFloodWidth,\CircularFloodWidth)\cap\ZZ$. It computes every corrupted message from the corrupted state and samples the honest messages from \cref{eq:honest-affine-sum} with $\mu_{\theta}=\mathbf{y}_r[o]$.
	\end{proof}

	We apply the triangle inequality to the last four items of \cref{clm:circular-transitions} to bound every distinguisher's advantage by the expression in \cref{itm:circular-security-bound}. By \cref{lem:output-layer}, $\BootErrorBound/(2\CircularFloodWidth)\leq2^{-\lambda-3}$. Every other term is negligible and every factor is polynomial, so we obtain \cref{itm:circular-security-simulation}.
\end{deferproof}

\subsection{Communication and the Main Theorem}

\begin{theoremE}[Unbounded-Depth Reusable $\SMS$]\label{thm:circular-main}
	Assume our variant of circular $\LWE$ in~\cref{def:joint-circular-lwe} and plain $\LWE$ with a subexponential modulus-to-noise ratio. For every admissible parameter family with $\PartyCount\geq1$, there is a depth-unbounded reusable $(\PartyCount+1)$-party $\SMS$ with public reconstruction in the ideal authenticated-private-channel model. It has the following properties.
	\begin{enumerate}
		\item\label{itm:circular-main-correctness} One reusable input transcript correctly supports every polynomial tuple of polynomial-size Boolean circuits fixed independently of setup, except with negligible probability. Setup receives no circuit-depth bound.
		\item\label{itm:circular-main-security} For the same fixed circuit tuple, the protocol is simulation secure against static semi-honest corruptions under honestly generated keys.
		\item\label{itm:circular-main-input-hiding} Every public encoding is marginally input hiding, adaptively in the challenge inputs and selectively in the challenge index and family parameter, in the experiment of~\cref{def:reusable-multiparty-sms}.
		\item\label{itm:circular-main-communication} The reusable input round communicates
		      \[
			      \sum_{j=1}^{\PartyCount}\abs{\mathbf{x}_j}
			      +\sfq_{\Lbl{in}}^{\Lbl{circ}}(\lambda,\PartyCount,\log\abs{\mathbf{x}_0})
			      +\binom{\PartyCount+1}{2}\lambda
		      \]
		      bits, and each output-reconstruction round communicates exactly
		      \[
			      (\PartyCount+1)\abs{C(\mathbf{x}_0,\dots,\mathbf{x}_{\PartyCount})}\lceil\log_2q\rceil
		      \]
		      bits, where $\log q=\poly(\lambda)$ for every admissible family.
		\item\label{itm:circular-main-parameters} Every cryptographic parameter and reusable public value has polynomial bit length in $\lambda$ for every admissible family and is independent of the evaluated circuit depth.
	\end{enumerate}
\end{theoremE}

\begin{deferproof}{thm:circular-main}
	We use \cref{alg:circular-rsms}, which has the syntax of \cref{def:depth-unbounded-rsms}, and we obtain \cref{itm:circular-main-correctness} from \cref{thm:circular-rsms-correctness}. For \cref{itm:circular-main-security,itm:circular-main-input-hiding}, we apply \cref{itm:circular-security-simulation,itm:circular-security-input-hiding} of \cref{thm:circular-rsms-security}. The simulated transcript in~\cref{itm:circular-security-simulation} includes every private message incident to a corrupted party, so it contains the complete static semi-honest view.

	For~\cref{itm:circular-main-communication}, we first count the rate-one bodies, which contribute $\sum_{j=1}^{\PartyCount}\abs{\mathbf{x}_j}$ bits. The $\OTE$ values, public keys, self-encryption batches, encrypted stream keys and cyclic transition data contribute $\sfq_{\Lbl{in}}^{\Lbl{circ}}(\lambda,\PartyCount,\log\abs{\mathbf{x}_0})$ bits by \cref{thm:tensor-initialization,thm:cyclic-ahmac,thm:bootstrapped-mkfhe,cor:circular-parameters}. Each of the $\binom{\PartyCount+1}{2}$ channel edges carries one $\lambda$-bit seed. At each evaluation, every party publishes one element of $\ZZ_q$ per output bit. By admissibility, $\PartyCount=\poly(\lambda)$, so $\log q=\poly(\lambda)$ by \cref{cor:circular-parameters}.

	For \cref{itm:circular-main-parameters}, the setups in \cref{thm:cyclic-ahmac,thm:bootstrapped-mkfhe} take no depth parameter, and neither the tensor initialiser nor the output layer depends on depth. By~\cref{itm:circular-parameters-size}, every parameter and public value has size at most $\poly(\lambda)$, independently of the circuit.
\end{deferproof}

%% file: sections/ai-disclosure.tex
\begin{aidisclosure}
	We used commercial AI tools, including ChatGPT (OpenAI) and Claude (Anthropic), to help with grammar, proofreading, exposition, and \LaTeX{} typesetting. We developed all of the scientific content, including the mathematical arguments, constructions, results, proofs, analyses, and conclusions, independently of these tools, and we take full responsibility for the manuscript and all its claims. Any remaining errors are our own.

	\begin{center}
		\begin{publicationtable}
			\begin{tabular}{lc}
				\toprule
				\TableAlternateRow \TableHead{Activity}                  & \TableHead{AI Used} \\
				\midrule
				\TableAlternateRow Posing the original research question & No                  \\
				\TableAlternateRow Coming up with the central approach   & No                  \\
				\TableAlternateRow Writing the full formal proofs        & No                  \\
				\TableAlternateRow Writing and exposition                & Yes                 \\
				\TableAlternateRow Checking for errors                   & Yes                 \\
				\TableAlternateRow Other supporting tasks                & Yes                 \\
				\bottomrule
			\end{tabular}
		\end{publicationtable}
	\end{center}
\end{aidisclosure}

%% file: sections/acknowledgments.tex
\begin{acknowledgements}
    A.\ Datta and D.\ Abram were supported by Input Output (iog.io) through their funding of the Edinburgh Blockchain Technology Lab. We are grateful to the anonymous reviewers of PKC 2027 for their valuable comments and suggestions, which have been incorporated into the full version of this work.
\end{acknowledgements}